\let\LaTeXKernelLabel\label
\AddToHook{package/amsmath/before}{\let\label\LaTeXKernelLabel}
\documentclass[aip,cha,reprint,onecolumn,notitlepage,superscriptaddress,amsmath,amssymb,nofootinbib]{revtex4-2}
\usepackage[T1]{fontenc}
\usepackage[utf8]{inputenc}
\usepackage{lmodern,microtype,bm,graphicx,booktabs,xcolor,hyperref}
\usepackage{bookmark}
\hypersetup{colorlinks=true,linkcolor=black,citecolor=black,urlcolor=black,
pdftitle={Electronic topology and transport in CP2K: From topological quantum chemistry to spectral localizers},
pdfauthor={Thomas D. K\"uhne; Alexander Cerjan; Vladislav Efremkin; Hermann Schulz-Baldes; Emil Prodan}}
\newcommand{\CPtwoK}{\textsc{CP2K}}
\newcommand{\Quickstep}{\textsc{Quickstep}}
\newcommand{\ii}{\mathrm{i}}
\newcommand{\dd}{\mathrm{d}}
\newcommand{\bk}{\bm{k}}
\newcommand{\br}{\bm{r}}
\newcommand{\bR}{\bm{R}}
\newcommand{\bG}{\bm{G}}
\newcommand{\bb}{\bm{b}}
\newcommand{\Tr}{\operatorname{Tr}}
\newcommand{\Pf}{\operatorname{Pf}}
\newcommand{\Sig}{\operatorname{Sig}}

\newcommand{\tdkprev}[1]{{#1}}
\newcommand{\tdk}[1]{{#1}}
\begin{document}
\title{\texorpdfstring{\tdkprev{Electronic topology and transport in CP2K:\\
From topological quantum chemistry to spectral localizers}}{Electronic topology and transport in CP2K: From topological quantum chemistry to spectral localizers}}
\author{Thomas D. K\"uhne}
\email[Corresponding author: ]{tkuehne@cp2k.org}
\affiliation{Center for Advanced Systems Understanding (CASUS), Untermarkt 20,
D-02826 G\"orlitz, Germany}
\affiliation{Helmholtz-Zentrum Dresden-Rossendorf (HZDR),
Bautzner Landstrasse 400, D-01328 Dresden, Germany}
\affiliation{Chair of Computational Systems Science, Institute of Artificial
Intelligence, Technische Universit\"at Dresden, D-01069 Dresden, Germany}
\author{Alexander Cerjan}
\affiliation{Center for Integrated Nanotechnologies, Sandia National Laboratories,
Albuquerque, New Mexico 87185, USA}
\author{Vladislav Efremkin}
\affiliation{Center for Advanced Systems Understanding (CASUS), Untermarkt 20,
D-02826 G\"orlitz, Germany}
\affiliation{Helmholtz-Zentrum Dresden-Rossendorf (HZDR),
Bautzner Landstrasse 400, D-01328 Dresden, Germany}
\author{Hermann Schulz-Baldes}
\affiliation{Department Mathematik, Friedrich-Alexander-Universit\"at
Erlangen-N\"urnberg, Cauerstrasse 11, D-91058 Erlangen, Germany}
\author{Emil Prodan}
\affiliation{Department of Physics, Yeshiva University, New York, USA}

\begin{abstract}
\tdk{We extend \CPtwoK{} to calculate electronic transport and topology
from the same first-principles Hamiltonian, without fitting a
tight-binding model. Accounting for the overlap of Gaussian atomic
orbitals in operator products and spectral problems lets us combine
finite-temperature Kubo transport, Wilson loops and real-space Chern
markers. Our implementation of topological quantum chemistry tests
whether the symmetry representations of the calculated bands admit a
nonnegative integer decomposition into atomic contributions. Analytic
matrix elements of position and periodic phase factors allow us to
construct spectral localizers and the quadratic pseudospectrum in
finite and periodic systems. Distributed block-sparse factorizations
yield local indices and bounds on their stability without full
diagonalization. In stanene, the periodic localizer recovers the
nontrivial Wilson-loop index after spectral flattening on sufficiently
large tori. On small tori, a large localizer gap can protect a
different index. In a 96-atom bismuth flake, the local index changes
near each edge along a line through the center. The localizer gap
must close at both transitions even though the electronic spectrum
remains fixed.}
\end{abstract}
\maketitle

\section{Introduction}
\tdk{Can the occupied bands of an insulator be represented by localized
orbitals that respect the crystal symmetries? Where does a
topologically nontrivial region end in a finite sample? An electronic
gap alone answers neither question. We address both by relating the
symmetry and geometry of Bloch states to local probes of the same
electronic Hamiltonian.}

\tdkprev{We implement this approach in the \Quickstep{} module of
\CPtwoK{}~\cite{Kuehne2020CP2K,Iannuzzi2026}. The Gaussian and plane-wave
(GPW) and Gaussian and augmented-plane-wave (GAPW) formulations of
density-functional theory (DFT) represent the Kohn--Sham (KS) orbitals
in a nonorthogonal basis of Gaussian atomic orbitals (AOs) and use
plane waves and real-space grids for the density and electrostatic
potential~\cite{Lippert1997,Lippert1999}. Where specified, we include
spin--orbit coupling (SOC) from Goedecker--Teter--Hutter (GTH)
pseudopotentials after the self-consistent-field (SCF) calculation.}

\tdk{In this basis, the matrix of a product of projected operators is
not in general the product of their AO matrices. The inverse overlap matrix
must enter between them. We use the same metric for symmetry
transformations and spectral problems, and evaluate position and
periodic phase factors by analytic Gaussian integration. This lets
us compare transport and topology without introducing a separate
model Hamiltonian.}

\tdkprev{For transport we use the finite-temperature Kubo formula to
relate current matrix elements to the electrical response at a given
dissipation rate~\cite{Wilhelm2026}. Following
K\"uhne, Heske and Prodan~\cite{KuehneTransport2020}, we treat thermally
disordered configurations as members of a covariant family of
Hamiltonians. Bellissard's operator-algebraic formulation connects
transport and topology in this setting without requiring each
configuration to be translation invariant~\cite{Bellissard1994,SBB,ProdanSchulzBaldes2016}.}

\tdk{In our previous study, we used crystal symmetry to reduce
Brillouin-zone sampling and reconstruct Bloch states~\cite{KpointCompanion2026}.
Here we ask whether the bands are compatible with an atomic limit.
Our implementation of topological quantum chemistry
(TQC)~\cite{Bradlyn2017,Po2017} compares the little-group
representations of the calculated bands with band representations
induced from localized orbitals at crystallographic sites. We also
test whether the representations at neighboring wave vectors are
compatible along the lines joining them.}

\tdk{An atomic limit requires a decomposition with nonnegative integer
coefficients, since each coefficient counts copies of an orbital.
We distinguish this condition from the weaker requirement that a
decomposition exists if negative coefficients are allowed. Even a
nonnegative solution can miss topology invisible to symmetry
eigenvalues. Wilson loops probe the geometry of the band subspace
independently~\cite{Soluyanov2011}.}

\tdk{In real space, Chern markers~\cite{BiancoResta2011,BauMarrazzo2024}
and spectral localizers~\cite{CSB,Doll2025} reveal how topology varies
across a sample. The localizer gives an index and a gap that measures
its stability at a chosen position, energy and scale. Its eigenvectors
near zero can also identify localized states. The quadratic
pseudospectrum~\cite{Cerjan2023} minimizes the sum of squared energy
and scaled position residuals, without the commutator terms in the
squared localizer.}

\begin{figure}[!htbp]
 \centering
 \includegraphics[width=6.68in]{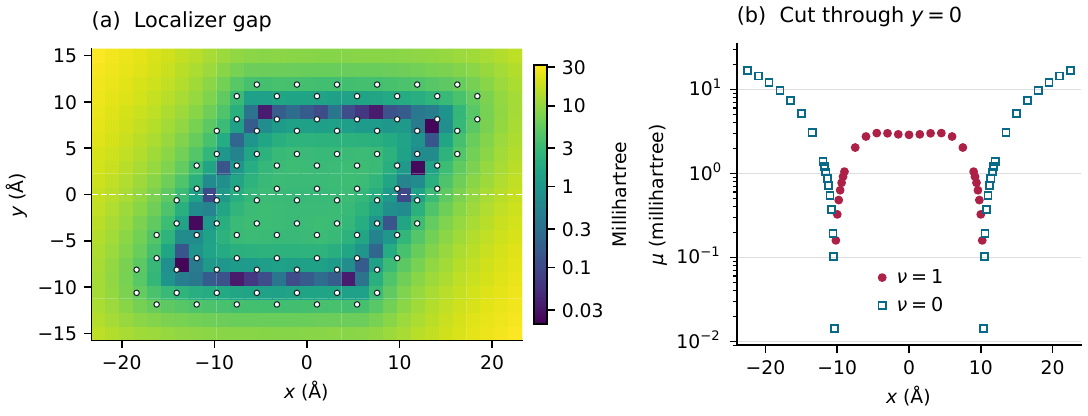}
 \caption{\tdkprev{Topological boundary in a 96-atom bismuth flake.
 (a) Localizer gap $\mu$ at each probe position. White circles mark
 the projected atomic positions. The gap decreases from 78.4~meV
 at the centroid to less than 1~meV near the boundary.
 (b) Along the dashed line through the centroid, filled circles and
 open squares denote the independently determined local indices
 $\nu=1$ and $\nu=0$, respectively. The probe positions are more
 closely spaced near the two changes of index. Both gap scales are
 logarithmic. The probe energy lies halfway between the highest
 occupied and lowest unoccupied levels. The position scale is
 $\kappa=0.001$ hartree/bohr.}}
 \label{fig:bi-map}
\end{figure}

\tdk{Figure~\ref{fig:bi-map} illustrates the distinction between the
localizer gap and the electronic gap. Moving the probe across a
bismuth flake changes the local index twice while the electronic
spectrum stays fixed. In periodic stanene we examine when a finite
torus is large enough for the localizer to recover the bulk invariant.}

\section{Hamiltonians and operators in a nonorthogonal basis}
\label{sec:operators}
\subsection{\texorpdfstring{\tdkprev{AO representation and the overlap metric}}{AO representation and the overlap metric}}
\tdkprev{For a finite system, let $|\phi_\mu\rangle$, $1\leq\mu\leq N_{\rm AO}$,
be linearly independent Gaussian AOs. They form a basis of a subspace
$\mathcal V$ of the electronic Hilbert space $\mathcal H$. The map
$\Phi:\mathbb C^{N_{\rm AO}}\to\mathcal H$ sends a coefficient vector
$c$ to $|\psi\rangle=\Phi c=\sum_\mu c_\mu|\phi_\mu\rangle$.
For an operator $\widehat A$ on $\mathcal H$, the AO matrix
$A=\Phi^\dagger\widehat A\Phi$ contains the matrix elements
$A_{\mu\nu}=\langle\phi_\mu|\widehat A|\phi_\nu\rangle$.}
For the overlap, Hamiltonian and Cartesian
position components ($a=x,y,z$), we obtain
\begin{equation}
 S=\Phi^\dagger\Phi,\qquad
 H=\Phi^\dagger\widehat H\Phi,\qquad
 X_a=\Phi^\dagger\widehat X_a\Phi .
 \label{eq:ao-data}
\end{equation}
\tdkprev{Linear independence makes $S$ positive definite. A normalized state satisfies} $c^\dagger Sc=1$. Throughout, $\dagger$ denotes the
Hermitian adjoint and $I$ an identity of the required dimension.
\tdkprev{The orthogonal projector onto $\mathcal V$ is
$\mathcal P_{\rm AO}=\Phi S^{-1}\Phi^\dagger$. Applying it after
$\widehat A$ gives
\begin{equation}
 \mathcal P_{\rm AO}\widehat A\Phi c=\Phi A^{\rm mix}c,\qquad
 A^{\rm mix}=S^{-1}A .
\end{equation}
The superscript $\mathrm{mix}$ denotes a mixed index. Multiplication by
$S^{-1}$ raises the first AO index, so that $A^{\rm mix}$ maps
coefficients to coefficients. In contrast, $A$ gives matrix elements.
The AO matrix of a product of projected operators is
$\Phi^\dagger\widehat A\mathcal P_{\rm AO}\widehat B\Phi=AS^{-1}B$.
Their commutator has AO matrix $AS^{-1}B-BS^{-1}A$.

Let the columns of the $N_{\rm AO}\times N_{\rm AO}$ matrix $C$ be
the molecular-orbital (MO) coefficient vectors. With the orbital
energies on the diagonal of $\varepsilon$, the generalized eigenproblem
and its normalization give
\begin{equation}
 HC=SC\varepsilon,\qquad C^\dagger SC=I,\qquad
 C^\dagger HC=\varepsilon .
 \label{eq:generalized}
\end{equation}}

\tdkprev{Let $T$ be an invertible linear map on $\mathbb C^{N_{\rm AO}}$.
Changing the AO basis to $\Phi'=\Phi T$ gives}
\begin{equation}
 S'=T^\dagger ST,\quad A'=T^\dagger AT,\quad c'=T^{-1}c .
 \label{eq:basis-change}
\end{equation}
The expectation $c^\dagger Ac$ and the generalized spectrum are unchanged.
The orthonormal representation
$\widetilde A=S^{-1/2}AS^{-1/2}$ is useful for proofs and dense reference
calculations. It need not be formed in a sparse implementation. Products
can be evaluated by solving linear systems with $S$.

\tdkprev{Projecting a product of continuum operators generally differs from
multiplying their projections. The difference comes from the component outside $\mathcal V$,
\begin{equation}
 \Phi^\dagger\widehat A\widehat B\Phi-AS^{-1}B
 =\Phi^\dagger\widehat A(I-\mathcal P_{\rm AO})\widehat B\Phi .
\end{equation}}
Thus a commutator or a variance of projected positions is an observable
of the projected model, not automatically its complete-basis continuum
counterpart. This distinction is monitored through basis convergence
rather than hidden in a numerical tolerance.

\subsection{Finite positions and AO export}
\tdkprev{For an isolated system, analytic Gaussian first moments give $X_a$
in the same AO ordering as $H$ and $S$. Shifting the origin by $x_a$
replaces $\widehat X_a$ by $\widehat X_a-x_a I$ in $\mathcal H$ and
$X_a$ by $X_a-x_a S$ in the AO representation.}
Likewise an energy query uses $H-ES$. These two simple identities are
essential for origin and energy-shift invariance.

\tdk{For independent calculations, \CPtwoK{} exports the overlap, the
scalar KS Hamiltonian and all three position matrices. The scalar
export does not include SOC terms added in a subsequent property
calculation.}

\subsection{Bloch operators and directed overlaps}
\tdkprev{For a periodic system, we take the simulation cell as the reference
cell and denote its Bravais lattice by $\Lambda$. The indices $\mu$ and
$\nu$ each run over the same $N_{\rm AO}$ Gaussian AOs per cell.
The centers of the reference orbitals lie in the simulation cell,
but the orbitals themselves extend beyond its boundaries.
The pair $(\nu,\bR)$ labels the translated orbital
$\phi_{\nu\bR}(\br)=\phi_\nu(\br-\bR)$ with $\bR\in\Lambda$.
For fixed $\mu$ and $\nu$, translational invariance makes the matrix
elements depend only on the relative displacement of the two cells.
We therefore choose $(\mu,\mathbf{0})$ for the bra and $(\nu,\bR)$ for the ket.
The real-space blocks are
\begin{equation}
 H_{\mu\nu}(\bR)=\langle\phi_{\mu0}|\widehat H|\phi_{\nu\bR}\rangle,
 \qquad S_{\mu\nu}(\bR)=\langle\phi_{\mu0}|\phi_{\nu\bR}\rangle .
\end{equation}
Their Fourier transforms in the cell convention are}
\begin{equation}
 H_{\mu\nu}(\bk)=\sum_{\bR}e^{\ii\bk\cdot\bR}H_{\mu\nu}(\bR),
 \qquad
 S_{\mu\nu}(\bk)=\sum_{\bR}e^{\ii\bk\cdot\bR}S_{\mu\nu}(\bR).
 \label{eq:bloch-matrices}
\end{equation}
\tdkprev{The sums run over $\Lambda$ and $\bk$ is a Cartesian wave vector in
inverse units of length.} Fractional
reciprocal coordinates instead require $2\pi$ in the phase.
Image-cell labels cannot be discarded before forming derivatives or
inter-k-point connections.

The corresponding cell-periodic Gaussian functions are
\begin{equation}
 \phi^{\mathrm{per}}_{\mu\bk}(\br)
 =e^{-\ii\bk\cdot\br}\sum_{\bR}e^{\ii\bk\cdot\bR}
                         \phi_\mu(\br-\bR).
 \label{eq:cell-periodic-basis}
\end{equation}
\tdkprev{These functions are periodic under translations in $\Lambda$.
Let $\Phi_{\bk}$ collect them, with inner products over one cell.
Their Gram matrix $\Phi_{\bk}^\dagger\Phi_{\bk}$ equals $S(\bk)$ in
Eq.~\eqref{eq:bloch-matrices}. The cell-periodic parts
$|u_{n\bk}\rangle=\Phi_{\bk}c_{n\bk}$ of the Bloch eigenstates solve
the projected eigenproblem for
$\widehat H_{\bk}=e^{-\ii\bk\cdot\br}\widehat H e^{\ii\bk\cdot\br}$,
\begin{equation}
 H(\bk)c_{n\bk}=\varepsilon_{n\bk} S(\bk)c_{n\bk} .
\end{equation}
The columns of $C(\bk)$ are all $N_{\rm AO}$ eigenvectors
$c_{n\bk}$. For an isolated occupied subspace of rank $N_{\rm occ}$,
let $C_{\rm occ}(\bk)$ contain the $N_{\rm occ}$ occupied columns.
This $N_{\rm AO}\times N_{\rm occ}$ matrix satisfies
$C_{\rm occ}^\dagger(\bk)S(\bk)C_{\rm occ}(\bk)=I_{N_{\rm occ}}$.
For a directed step $\bb$ from $\bk$ to $\bk+\bb$, the AO overlap
$O$ has dimension $N_{\rm AO}\times N_{\rm AO}$ and the occupied-state
overlap $M$ has dimension $N_{\rm occ}\times N_{\rm occ}$. They are
related by
\begin{equation}
 \begin{aligned}
 M(\bk,\bb)&=C_{\rm occ}^\dagger(\bk)O(\bk+\bb;\bb)C_{\rm occ}(\bk+\bb),\\
 O_{\mu\nu}(\bk+\bb;\bb)&=\sum_{\bR}e^{\ii(\bk+\bb)\cdot\bR}
 \langle\phi_{\mu0}|e^{-\ii\bb\cdot\br}|\phi_{\nu\bR}\rangle .
 \end{aligned}
 \label{eq:wannier90-mmn-definition}
\end{equation}}
Here $O(\bk+\bb;\bb)=\Phi_{\bk}^\dagger\Phi_{\bk+\bb}$.
At zero step, $O(\bk;\bm 0)=S(\bk)$ and $M(\bk,\bm 0)=I$.
At finite step, neither $S(\bk)$ nor the identity can replace $O$.
Neighbor lists, reciprocal-boundary phases, and the selected band rank
are part of the observable. Wannier90 can consume such data through
its file interface \cite{Pizzi2020}. Native Wilson calculations need no
Wannier localization or interpolation.

\subsection{Spin--orbit coupling and symmetry}
The implementations considered here start from a converged scalar
restricted SCF potential and add GTH spin--orbit matrix elements.
The localizer and Bloch-Kubo paths use the complete AO spinor space,
whereas a second-variational band-topology calculation uses a selected
scalar-state space whose size must be converged separately.
Neither construction is self-consistent noncollinear SOC DFT.

In spin-major ordering, the overlap is
$\mathbb S=\operatorname{diag}(S,S)$ and physical time reversal is
$\Theta=JK$, where
\begin{equation}
 J=\begin{pmatrix}0&I\\-I&0\end{pmatrix},\qquad
 \Theta^2=-I .
\end{equation}
Here $K$ is complex conjugation. Time-reversal relations must be checked
for the Hamiltonian, metric and relevant operators. An SOC pseudopotential alone
does not establish them.
A Cartesian spatial rotation $R$ acts on spin through a lift to the
special unitary group SU(2) of
$\det(R)R$, with inversion acting trivially on spin and separately on
orbital parity. The sign ambiguity of this lift is retained in the
double-group multiplication law.

\section{Noncommutative geometry and physical interpretation}
\label{sec:ncg}
\subsection{Covariance rather than exact order}
\tdkprev{Let $\omega$ be a configuration in the configuration space $\Omega$.
A translation by $\mathbf a$ acts on configurations through
$\tau_{\mathbf a}$ and on the physical Hilbert space $\mathcal H$
through the unitary $\widehat U_{\mathbf a}$. Before any AO projection,
translation covariance of the Hamiltonian family means
\begin{equation}
 \widehat U_{\mathbf a}\widehat H_\omega\widehat U_{\mathbf a}^{-1}
 =\widehat H_{\tau_{\mathbf a}\omega} .
 \label{eq:covariance}
\end{equation}
This relation connects two configurations. It does not require the
Hamiltonian of a single thermal configuration to commute with every
translation. This use of covariance concerns translations of the
system, whereas Eq.~\eqref{eq:basis-change} concerns changes of basis.}
Bellissard's formulation replaces the Brillouin-zone description by
an algebra of such covariant observables with a trace per physical
volume \cite{Bellissard1994,ProdanSchulzBaldes2016}. The operator-algebraic viewpoint therefore
remains meaningful when a single Bloch momentum is not a good quantum
number.

\tdkprev{For a sufficiently local family $\widehat A$ with locally trace-class
members, consider a sequence of expanding boxes of volume $V$. If
$\chi_V$ projects onto a box in real space, the trace per volume is
\begin{equation}
 \mathcal T(\widehat A)=
 \lim_{V\rightarrow\infty}\frac{1}{V}
 \Tr(\chi_V\widehat A_\omega\chi_V),
 \label{eq:trace-volume}
\end{equation}
where the trace includes all internal degrees of freedom. Locality
requires the off-diagonal matrix elements in a localized basis to
decay with distance fast enough for the products and commutators
in the trace to be summable.}
Ergodicity supplies the conditions under which a typical large
configuration and an ensemble average agree. It does not guarantee
that a particular small simulation cell has self-averaged.

\tdkprev{Translation covariance concerns the family of configurations.
To evaluate the trace in a finite AO space, we instead need the
basis transformation in Eq.~\eqref{eq:basis-change}~\cite{KuehneTransport2020}.
One projected operator has trace $\Tr(S^{-1}A)$ and a product of two
has trace $\Tr(S^{-1}A S^{-1}B)$. For a box of physical volume $V$,
let $W_V=\Phi^\dagger\chi_V\Phi$. The finite-space estimate of the
trace per volume is $V^{-1}\Tr(S^{-1}W_V S^{-1}A)$, with area in
place of volume in two dimensions. This expression weights the
projected operator by the physical window, not by a count of AOs.}

\subsection{Derivations, Fermi projections, and Chern pairings}
\tdkprev{On the physical Hilbert space, define the spatial derivations
$\nabla_a\widehat A=-\ii[\widehat X_a,\widehat A]$ and the Fermi
projection $\widehat P=\mathbf 1_{(-\infty,E_F)}(\widehat H)$ at Fermi
energy $E_F$. With $\mathcal T$ now the trace per unit area, the
two-dimensional Chern pairing for oriented axes $(1,2)$ is
\begin{equation}
 \begin{aligned}
 \operatorname{Ch}(\widehat P)
 &=2\pi\ii\,\mathcal T\!\left(\widehat P
 [\nabla_1\widehat P,\nabla_2\widehat P]\right)\\
 &=-2\pi\ii\,\mathcal T\!\left(\widehat P
 [[\widehat X_1,\widehat P],[\widehat X_2,\widehat P]]\right).
 \end{aligned}
 \label{eq:nc-chern}
\end{equation}
The orientation agrees with the Berry-curvature convention below.
Exchanging the axes reverses the sign of $\operatorname{Ch}(\widehat P)$.}
Index theory relates such pairings to stable integers under the
required locality and gap or localization assumptions
\cite{Bellissard1994,ProdanSchulzBaldes2016}. Equation~\eqref{eq:nc-chern} is a theoretical
connection, not a claim that the current implementation evaluates a
general thermodynamic-limit noncommutative Chern formula.

\tdkprev{To approximate the pairing in a finite sample, take the $N_{\rm occ}$
columns of $C$ in Eq.~\eqref{eq:generalized} with energies below $E_F$.
They form an $N_{\rm AO}\times N_{\rm occ}$ matrix $C_{\rm occ}$ with
$C_{\rm occ}^\dagger S C_{\rm occ}=I_{N_{\rm occ}}$. The columns of
$\Phi C_{\rm occ}$ span the occupied subspace of the projected
Hamiltonian. Its projector acts on the full coefficient space through
the square matrix $\Pi$ of rank $N_{\rm occ}$,
\begin{equation}
 \Pi=C_{\rm occ}C_{\rm occ}^\dagger S,\qquad
 \Pi^2=\Pi,\qquad X_a^{\rm mix}=S^{-1}X_a .
 \label{eq:mixed-fermi-projector}
\end{equation}
The projected model thus uses $-\ii[X_a^{\rm mix},\Pi]$ in place of
the continuum derivation. For a spatial window $w(\br)$ in the bulk,
let $W=\Phi^\dagger w(\br)\Phi$, $W^{\rm mix}=S^{-1}W$ and
$A_w=\int w(\br)\,\dd^2r>0$. Our finite-window approximation is
\begin{equation}
 C_w=-\frac{2\pi\ii}{A_w}\,
 \Tr\!\left(W^{\rm mix}\Pi
 [[X_1^{\rm mix},\Pi],[X_2^{\rm mix},\Pi]]\right).
 \label{eq:finite-window-chern}
\end{equation}}
\tdkprev{All mixed-index matrices transform by similarity under a nonsingular
AO basis change. The trace is therefore basis invariant within a fixed
subspace. We reserve $\operatorname{Ch}$ for the bulk pairing
and use $C_w$ for its generally noninteger window average.

Enlarging the basis changes the subspace. Suppose the resolvents of
the projected Hamiltonians, embedded in $\mathcal H$, converge in
operator norm uniformly on a common contour enclosing only the
occupied spectrum and separating it from the unoccupied spectrum.
Contour integration then gives norm convergence of the embedded
Fermi projections $\widehat P_n$ to $\widehat P$, where $n$ labels
the basis refinement. If both projections belong to the same local
operator algebra on which the Chern pairing is defined, then
$\|\widehat P_n-\widehat P\|<1$ puts them in the same $K_0$ class.
Hence $\operatorname{Ch}(\widehat P_n)=\operatorname{Ch}(\widehat P)$.
Cornean, Garde and Jensen~\cite{CorneanGardeJensen2021} establish
norm resolvent estimates for lattice discretizations using biorthogonal
Riesz sequences. Schulz-Baldes~\cite{SchulzBaldesWavelets} applies this
argument to wavelet discretizations. For Gaussian basis sequences these
hypotheses require separate verification. Convergence of $C_w$ also
requires control of the position commutators and the windowed traces.}
The area is a spatial measure, not a count of occupied states or AOs.
In an open finite model with commuting position matrices the trace
over the entire sample cancels between bulk and boundary contributions.
\tdkprev{The local Chern marker of Bianco and Resta~\cite{BiancoResta2011}
resolves the trace density in Eq.~\eqref{eq:nc-chern} in position
space~\cite{Bellissard1994}. A bulk window averages this density away
from the boundary. The resulting finite average need not be an integer.}
Projected AO positions need not commute, so the lattice cancellation
identity must not be imposed on an incomplete continuum basis.

The complex finite-window evaluator uses metric solves and checks
occupied-state orthonormality and $0\leq W\leq S$. Its finite-system
Quickstep interface integrates two-dimensional Gaussian windows
analytically over the AOs, with widths $\sigma_1,\sigma_2$ and area
$A_w=2\pi\sigma_1\sigma_2$. The projector is defined by an explicit
energy in a resolved gap, not by smeared SCF occupations.
Open-boundary model and GPW/GAPW controls are provided in the
supplementary material. This spatial diagnostic complements rather
than duplicates Wilson-loop or $\mathbb Z_2$ analysis.

\subsection{Periodic marker from metric-dual states}
Periodic boundaries require bounded position-dependent operators rather
than an unbounded Cartesian position. We use the symmetric dual-state
marker of Ba\`u and Marrazzo \cite{BauMarrazzo2024}, expressed in the
nonorthogonal AO metric. Let $\mathbf a_1,\mathbf a_2$ span the oriented
\tdkprev{simulation torus in real space}, with area $A_{\mathrm{tor}}=|\mathbf a_1\times
\mathbf a_2|$. Their in-plane reciprocal vectors satisfy
$\mathbf b_j\cdot\mathbf a_l=2\pi\delta_{jl}$ for $j,l\in\{1,2\}$.
\tdkprev{With $\Phi$ the AO frame on this torus, the two phase matrices for
each direction have size $N_{\rm AO}\times N_{\rm AO}$,
\begin{equation}
 E_j^\pm=\Phi^\dagger\exp(\mp\ii\mathbf b_j\cdot\br)\Phi,
 \qquad E_j^-=(E_j^+)^\dagger .
\end{equation}
The occupied frame $C_{\rm occ}$ defines the $N_{\rm occ}\times N_{\rm occ}$
overlap matrices $M_j^\pm$ and the $N_{\rm AO}\times N_{\rm occ}$
dual frames $\widetilde C_{\mathrm{occ},j}^{\pm}$ through
\begin{equation}
 \begin{aligned}
 M_j^\pm&=C_{\rm occ}^\dagger E_j^\pm C_{\rm occ},\\
 \widetilde C_{\mathrm{occ},j}^{\pm}&=S^{-1}E_j^\pm C_{\rm occ}(M_j^\pm)^{-1}.
 \end{aligned}
 \label{eq:periodic-chern-dual}
\end{equation}
We apply the inverse on the right by solving a linear system.
The duality condition
$C_{\rm occ}^\dagger S\widetilde C_{\mathrm{occ},j}^{\pm}=I_{N_{\rm occ}}$
requires nonsingular $M_j^\pm$. We check their smallest singular values
and form the mixed-index differences
\begin{equation}
 Q_j=\widetilde C_{\mathrm{occ},j}^+(\widetilde C_{\mathrm{occ},j}^+)^\dagger S
     -\widetilde C_{\mathrm{occ},j}^-(\widetilde C_{\mathrm{occ},j}^-)^\dagger S.
\end{equation}}
These dual-state outer products are not orthogonal projectors.
Reorthonormalizing their columns or replacing $M_j^\pm$ by its polar
unitary factor would change the marker. For a physical periodic window
with $0\leq w\leq1$, \tdkprev{AO matrix $W$} and
$A_w=\int_{\mathrm{tor}}w(\mathbf r)\,\mathrm d^2r$, \tdkprev{we define
\begin{equation}
 C_w^{\mathrm{per}}=-\frac{A_{\mathrm{tor}}}{8\pi A_w}
 \operatorname{Im}\Tr\!\left(W^{\rm mix}[Q_1,Q_2]\Pi\right).
 \label{eq:periodic-window-chern}
\end{equation}
The shifts $\pm\mathbf b_j$ implement centered differences in
reciprocal space. Expanding $[Q_1,Q_2]$ gives the four commutators
in the symmetric periodic marker of Ba\`u and Marrazzo~\cite{BauMarrazzo2024}.
The ratio $A_{\rm tor}/A_w$ converts the normalization per torus into
a window average. For $w=1$ the ratio is unity and we recover the
whole-torus estimate. For the same insulating bulk, Fermi energy,
orientation and area normalization, we expect the open and periodic
markers in Eqs.~\eqref{eq:finite-window-chern} and~\eqref{eq:periodic-window-chern}
to approach the same bulk average. This comparison requires a
sufficiently local Fermi projector. As both systems grow, the open
window must recede from the boundary and the overlaps $M_j^\pm$ must
remain well conditioned. For ergodic disorder we average over a growing
representative bulk region or over configurations. The two estimates
need not agree at finite size. By contrast, the spectral localizer
of Cerjan and Schulz-Baldes~\cite{CSB} tests local topology through
a signature and can apply under a local spectral gap condition even
when a global gap is absent.} All
mixed-index factors transform by similarity under AO basis changes,
while occupied-state unitary rotations cancel from the trace.

The Quickstep calculation uses analytic AO phase integrals and a
periodized Gaussian window on a complete two-dimensional property
torus. Its frozen potential may originate from a symmetry-reduced SCF
calculation, but the marker itself is not an irreducible-point weighted
sum. Scalar and post-SCF GTH-SOC Hamiltonians use the same metric
construction. The result is a finite-size estimate, not a rounded
integer or an additional $\mathbb Z_2$ classifier.

Finite-torus derivations also underlie noncommutative transport
approximations \cite{Prodan2013}. At finite size these derivations need
not obey an exact Leibniz rule. Differentiating the Fermi matrix and
replacing that derivative by a Fermi divided difference times a
Hamiltonian derivative are distinct approximations. Hall and Chern
comparisons therefore retain the derivative prescription, tensor-index
order and relative orientation of the Berry and Clifford constructions.

\subsection{Thermal disorder and convergence}
An ab initio molecular-dynamics trajectory can supply configurations
for a disorder average.
The nuclear sampling temperature, the electronic Fermi temperature,
and the dissipative relaxation scale are conceptually distinct.
A calculation should record all three rather than infer them from a
single input temperature. Configuration correlations determine how
many effectively independent samples have been obtained. A small
standard error computed from strongly correlated snapshots is not a
substitute for a correlation analysis.

\tdkprev{For the zero-temperature direct-current (DC) response of a disordered
system, we average over configurations at fixed positive electronic
temperature $T$ and dissipation energy $\Gamma$.
We take the thermodynamic limit first, followed by the zero-temperature
limit. The vanishing-dissipation limit $\Gamma\to0^+$ is always taken
last. No interchangeability of these limits is assumed. At finite volume,
removing dissipation first would resolve the discrete spectrum rather
than the bulk response.} For a material
prediction we therefore require size and sampling convergence at a
specified positive dissipation, followed by a physically justified
study of its dependence. The present validation examples establish
numerical identities at fixed inputs, not a microscopic scattering
model or a disorder-converged transport prediction.

\section{Finite-temperature Kubo transport}
\label{sec:kubo}
\subsection{Liouvillian formulation and dissipation}
\tdkprev{We first write the response on the physical Hilbert space.
For chemical potential $\mu$, electronic temperature $T>0$ and
Boltzmann constant $k_B$, let $f(E)=[1+\exp((E-\mu)/(k_BT))]^{-1}$.
The energy-valued Liouvillian acts on observables as
$\mathcal L_{\widehat H}(\widehat A)=\ii[\widehat H,\widehat A]$.
In the relaxation-time approximation a positive energy broadening
$\Gamma$ replaces the dissipative superoperator. With
$\nabla_a\widehat A=-\ii[\widehat X_a,\widehat A]$, the DC conductivity is
\begin{equation}
 \sigma_{ab}=-\frac{e^2}{\hbar}
 \mathcal T\!\left[(\nabla_a\widehat H)
 (\Gamma+\mathcal L_{\widehat H})^{-1}\nabla_b f(\widehat H)\right].
 \label{eq:kubo-liouville}
\end{equation}
The first index denotes the current direction and the second the
applied field direction. Only the symmetric part of the real DC tensor
contributes to Joule heating. The antisymmetric Hall part is therefore
nondissipative even at finite $\Gamma$. In a two-dimensional insulator
with $E_F$ in a spectral gap, we first take the thermodynamic limit
at fixed $T,\Gamma>0$, then let $T\to0$ at fixed $\Gamma$, and finally
let $\Gamma\to0^+$ to obtain the dissipationless Hall response.
For a mobility gap the corresponding argument requires localization
at the Fermi energy~\cite{Bellissard1994}. This order of limits does
not imply a finite longitudinal conductivity in general.}
The factor $e>0$ is the magnitude of the electron charge, and
$\hbar=h/(2\pi)$ is the reduced Planck constant.
This expression states the operator structure behind the
finite-volume calculation, including the role of dissipation
\cite{KuehneTransport2020,SBB}. A constant $\Gamma$ is an approximation to
scattering. It is not obtained from the SCF convergence tolerance or
from a plotted density-of-states width.

\tdkprev{For the finite calculation, let $|n\rangle$ denote normalized
eigenstates of the projected Hamiltonian, with energies $\varepsilon_n$.
Write $a^b_{nm}=\hbar v^b_{nm}$ for the matrix elements of the spatial
derivation $\nabla_b\widehat H$ in the chosen model. Define the
nonnegative Fermi divided difference}
\begin{equation}
 F_{nm}=
 \begin{cases}
 \displaystyle-\frac{f(\varepsilon_n)-f(\varepsilon_m)}
 {\varepsilon_n-\varepsilon_m},&\varepsilon_n\ne\varepsilon_m,\\[0.7em]
 \displaystyle-f'(\varepsilon_n)
 =\frac{f(\varepsilon_n)[1-f(\varepsilon_n)]}{k_BT},
 &\varepsilon_n=\varepsilon_m .
 \end{cases}
 \label{eq:fermi-divided}
\end{equation}
\tdkprev{The symmetric part of Eq.~\eqref{eq:kubo-liouville} is the
dissipative response, including its symmetric off-diagonal components.
Its spectral expansion gives}
\begin{equation}
 \sigma^{\mathrm{diss}}_{ab}
 =\frac{e^2}{\hbar V_d}
 \sum_{\bk,s}w_{\bk}\,g_s
 \sum_{nm}F_{nm\bk s}
 \frac{\Gamma}{\Gamma^2+(\varepsilon_{n\bk s}-\varepsilon_{m\bk s})^2}
 \Re\!\left[a^a_{nm\bk s}a^b_{mn\bk s}\right].
 \label{eq:kubo-spectral}
\end{equation}
Here $n,m$ label eigenstates, $s$ labels independently treated spin
channels, $\sum_{\bk} w_{\bk}=1$, and $V_d$ is the periodic length, area, or
volume, and $g_s$ accounts for spin occupancy without double counting.
For explicit SOC spinors, each state has unit maximum occupation.
The tensor is projected onto the periodic Cartesian subspace before
reporting a reduced-dimensional conductivity.

Equation~\eqref{eq:kubo-spectral} is positive semidefinite for
$T,\Gamma>0$. In particular, its diagonal elements are nonnegative.
The units are conductance times length$^{2-d}$: S\,m in one dimension,
S in two dimensions, and S/m in three dimensions, with the latter
optionally printed as S/cm. Vacuum padding must not change a
two-dimensional sheet conductivity through an arbitrary three-dimensional
volume factor. An isolated finite-system response is not automatically
a measurable bulk conductivity.

\subsection{Antisymmetric charge response and its sign}
Write $\Delta_{nm}=\varepsilon_n-\varepsilon_m$ and
$q^{ab}_{nm}=a^a_{nm}a^b_{mn}$. The resolvent acting on the
$mn$ element of the drive has denominator $\Gamma-\ii\Delta_{nm}$.
Consequently,
\begin{equation}
 \Re\frac{q^{ab}_{nm}}{\Gamma-\ii\Delta_{nm}}
 =\frac{\Gamma\Re q^{ab}_{nm}-\Delta_{nm}\Im q^{ab}_{nm}}
 {\Gamma^2+\Delta_{nm}^2}.
 \label{eq:kubo-complex-weight}
\end{equation}
The first term gives Eq.~\eqref{eq:kubo-spectral}, while the second yields
\begin{equation}
 \sigma^A_{ab}=-\frac{e^2}{\hbar V_d}
 \sum_{\bk,s}w_{\bk}g_s\sum_{nm}
 F_{nm\bk s}\frac{\Delta_{nm\bk s}}
 {\Gamma^2+\Delta_{nm\bk s}^2}\Im q^{ab}_{nm\bk s}.
 \label{eq:kubo-hall}
\end{equation}
Hermiticity gives $q^{ba}_{nm}=(q^{ab}_{nm})^*$, hence
$\sigma^A_{ba}=-\sigma^A_{ab}$ and $\sigma^A_{aa}=0$.
This contribution does not enter the isotropic trace or Joule heating.

The implementation stores $J_a=-\ii a^a$, not the Hermitian velocity.
Pairing $n,m$ therefore gives the equivalent kernel
$2f[\varepsilon_n,\varepsilon_m]\Delta_{nm}
\Im[(J_a)_{mn}(J_b)_{nm}]/(\Gamma^2+\Delta_{nm}^2)$ for $n<m$,
where $f[\varepsilon_n,\varepsilon_m]=-F_{nm}$.
Retaining both this minus sign and the tensor-index convention is
essential. The kernel is checked against an independently assembled
complex Liouvillian in a nondiagonal Hamiltonian frame.

For $T,\Gamma>0$ the finite-temperature divided difference remains
bounded at a degeneracy. Exactly degenerate pairs contribute zero to
Eq.~\eqref{eq:kubo-hall}. Nearly degenerate pairs approach this limit
continuously. Unitary rotations within either degenerate eigenspace
preserve the summed contraction. No inverse band splitting is needed
in the implemented kernel.

\tdkprev{For a gapped two-dimensional orthogonal model, choose distinct
Cartesian directions $a=x$ and $b=y$. We resolve the Brillouin-zone
integral before taking $T\to0$ and finally $\Gamma\to0^+$.}
With Berry connection $\mathcal A_n=\ii\langle u_n|\nabla_{\bk}u_n\rangle$
and curvature
$\Omega_{n,xy}=-2\Im\sum_{m\ne n}q^{xy}_{nm}/\Delta_{nm}^2$,
\tdkprev{the antisymmetric response in Eq.~\eqref{eq:kubo-hall} becomes}
\begin{equation}
 \sigma^A_{xy}=-\frac{e^2}{\hbar}
 \sum_{n\,\mathrm{occupied}}\int_{\text{Brillouin zone}}
 \frac{d^2k}{(2\pi)^2}\,\Omega_{n,xy}
 =-\frac{e^2}{h}\tdkprev{C_1} .
 \label{eq:kubo-chern-limit}
\end{equation}
\tdkprev{Here $C_1$ is the first Chern number of the occupied bands,
equal to $\operatorname{Ch}(\widehat P)$ in Eq.~\eqref{eq:nc-chern}
for this periodic insulator with the same orientation.}
The sign follows from the current and field convention above.
A finite relaxation scale, partial occupation or an unconverged mesh
does not in general give an integer conductance.

\tdk{The charge Hall tensor changes sign under time reversal. Its net
contribution therefore vanishes for a time-reversal-invariant
Hamiltonian, including a restricted SCF reference with GTH SOC.}

\subsection{Degenerate levels and intraband response}
The equal-energy branch of Eq.~\eqref{eq:fermi-divided} applies to all
matrix elements within a degenerate subspace, not just $n=m$.
In a periodic system, the diagonal band velocity can be nonzero and
provides an intraband term proportional to $-f'/\Gamma$.
Discarding diagonal terms would remove this contribution.
Likewise, dividing current matrix elements by
$\varepsilon_n-\varepsilon_m$ cannot be used to define a stable
position operator in a degenerate block.

A unitary change of basis inside an exactly degenerate subspace rotates
the complete current block. Because the scalar kernel is constant on
that block, the summed contraction is unchanged.
This is why comparisons should involve block traces or projectors
rather than phases of individual eigenvectors.
Near equal energies, the implementation evaluates the divided
difference with a smooth finite-temperature expansion instead of
subtracting nearly identical Fermi functions.

\subsection{Three current-operator choices}
The historical atom-embedding approximation associates each AO with
its nuclear center. It provides an economical representation but
does not contain all intra-atomic Gaussian position matrix elements.
It remains a distinct, explicitly selected approximation.

For isolated systems, the projected-AO alternative uses
\begin{equation}
 J_a=HS^{-1}X_a-X_aS^{-1}H,\qquad
 \hbar v_a=\ii J_a .
 \label{eq:projected-current}
\end{equation}
\tdkprev{The anti-Hermitian matrix $J_a$ takes a simple form in the MO basis
of Eq.~\eqref{eq:generalized}. Writing $A^{\rm MO}=C^\dagger A C$
for any AO matrix $A$, we obtain
$(J_a^{\rm MO})_{nm}=(\varepsilon_n-\varepsilon_m)(X_a^{\rm MO})_{nm}$.
The superscript $\mathrm{MO}$ denotes a change of basis, whereas
$X_a^{\rm mix}=S^{-1}X_a$ acts on AO coefficients.}
The complex conjugation in a conductivity contraction must be retained
when SOC is present. This construction is exact for the projected
finite AO model. The difference between projected and continuum
commutators remains a basis-convergence question.

For periodic calculations, a bounded Cartesian position in one
simulation cell is not a valid replacement for the periodic current.
The Bloch formulation uses derivatives of the image Hamiltonian and overlap
together with analytic first-moment integrals. \tdkprev{Writing $c_n=c_{n\bk}$ and
$\varepsilon_n=\varepsilon_{n\bk}$, we obtain
\begin{equation}
 \hbar v^a_{nm}(\bk)=c_n^\dagger\!\left[
 \partial_a H-\varepsilon_n\partial_a S
 +\ii(\varepsilon_n-\varepsilon_m)D_a\right]c_m ,
 \label{eq:bloch-velocity}
\end{equation}
where $\partial_a$ denotes differentiation with respect to the Cartesian
component $k_a$.} With the
cell-periodic basis of Eq.~\eqref{eq:cell-periodic-basis}, the
cell-gauge connection is
$D_a=-\ii(\partial_a\Phi_{\bk}^\dagger)\Phi_{\bk}$.
It is evaluated from analytic Gaussian first moments and obeys
\begin{equation}
 D_a-D_a^\dagger=-\ii\,\partial_a S .
 \label{eq:connection-identity}
\end{equation}
These identities make explicit why the derivative of $H$ alone,
the canonical momentum, and the full velocity are not interchangeable
in a local-orbital calculation
\cite{EsteveParedes2023}.

Hermiticity can be checked directly: the anti-Hermitian part from
the energy-weighted overlap derivative is cancelled by
Eq.~\eqref{eq:connection-identity}.
\tdkprev{For an isolated band, the diagonal element of Eq.~\eqref{eq:bloch-velocity}
obeys the generalized Hellmann--Feynman relation
$\hbar v^a_{nn}=\partial_a\varepsilon_n=
 c_n^\dagger(\partial_aH-\varepsilon_n\partial_a S)c_n$.
No eigenvector derivative or division by a band splitting is required.}

For distinct band energies, the same operator determines the interband
\tdkprev{position matrix elements,
\begin{equation}
 d^a_{nm}(\bk)
 =-\frac{\ii\hbar v^a_{nm}(\bk)}
 {\varepsilon_{n\bk}-\varepsilon_{m\bk}},
 \qquad \varepsilon_{n\bk}\ne\varepsilon_{m\bk}.
 \label{eq:interband-dipole}
\end{equation}}
Here $d^a_{nm}$ has units of length and does not include the electron
charge. Substitution of Eq.~\eqref{eq:bloch-velocity} gives the
Hamiltonian-derivative term, the energy-weighted overlap-derivative term,
and $[C^\dagger D_a C]_{nm}$. All three are required in a general
nonorthogonal local-orbital basis~\cite{EsteveParedes2023}.
\tdk{We evaluate these terms from image-cell integrals on the SCF mesh
or at independently chosen wave vectors. Equation~\eqref{eq:interband-dipole}
applies only between distinct energies. Degenerate and intraband
transport require the velocity blocks themselves.}

\subsection{Gauge covariance and nonlocal operators}
Under a differentiable, nonsingular AO basis change $T(\bk)$,
$H'=T^\dagger HT$, $S'=T^\dagger ST$, and $C'=T^{-1}C$.
The connection must transform as
\begin{equation}
 D'_a=T^\dagger D_aT-\ii(\partial_aT)^\dagger ST .
 \label{eq:connection-transform}
\end{equation}
Substitution into Eq.~\eqref{eq:bloch-velocity} cancels all derivatives
of $T$ by using $HC=SC\varepsilon$.
The physical velocity is therefore unchanged even under a
k-dependent nonunitary AO transformation.
This is a stronger test than comparing band energies.

The Hamiltonian derivatives include all retained image contributions,
including nonlocal pseudopotential and GTH-SOC terms.
The connection term is still required. Including a derivative of the
SOC Hamiltonian does not make the bare Peierls derivative complete.
SCF-potential convergence, scalar or spinor basis convergence, and
analysis-mesh convergence must be checked independently.

\subsection{Property symmetry and practical scope}
\tdk{We can diagonalize the Bloch Hamiltonian at representatives of the
transport mesh and reconstruct the remaining eigenframes using atom
permutations, AO and spin rotations, lattice phases and antiunitary
conjugation. We check $C^\dagger SC=I$, $C^\dagger HC=\varepsilon$
and the transformation of the current at each target point. Velocities transform as
polar vectors under spatial operations and reverse under time reversal,
which also conjugates the factor $\ii$ in the anti-Hermitian current.
The tensor sum therefore requires the transformed currents at every
point, not just the weights of the representatives.}

\tdk{We calculate the dissipative DC charge response and, optionally,
its antisymmetric counterpart at a prescribed scalar relaxation rate. We test the Hall sign
in lattice models and the cancellation under time reversal in GPW
and GAPW calculations with SOC. The dense eigenproblems are
distributed over Message Passing Interface (MPI) ranks.}

\section{Band topology: Wilson loops, Chern numbers, and time reversal}
\label{sec:topology}

The overlap matrices used for Wannier construction also contain the geometry
of an isolated band subspace. Following established hybrid-Wannier and
Wilson-loop formulations~\cite{Soluyanov2011,Gresch2017}, the native analysis
in \CPtwoK{} evaluates Berry phases, hybrid Wannier charge centers, the
$\mathbb Z_2$ invariant of a time-reversal-invariant plane, and the first
\tdkprev{Chern number $C_1$ of Eq.~\eqref{eq:kubo-chern-limit}.}
The same Gaussian overlaps can be supplied to Z2Pack for
independent analysis with its own line and surface sampling. Neither
calculation requires a fitted tight-binding Hamiltonian.

\subsection{Interband geometry and Berry curvature}
The velocity and dipole matrix elements in
Eqs.~\eqref{eq:bloch-velocity} and \eqref{eq:interband-dipole} also connect
the local-orbital representation to band geometry. For a nondegenerate
band, the moment implementation evaluates the interband expression
\begin{equation}
 \begin{split}
 \Omega^{\mathrm{mom},\gamma}_n(\bk)
 &=2\,\operatorname{Im}\sum_{m\ne n}
 d^\alpha_{nm}(\bk)d^\beta_{mn}(\bk)\\
 &=2\,\operatorname{Im}\sum_{m\ne n}
 \frac{\hbar^2 v^\alpha_{nm}(\bk)v^\beta_{mn}(\bk)}
 {(\varepsilon_{n\bk}-\varepsilon_{m\bk})^2},
 \end{split}
 \label{eq:berry-curvature-dipoles}
\end{equation}
where $(\alpha,\beta,\gamma)$ is a cyclic permutation of $(x,y,z)$.
This equation uses the sign convention of the moment output:
at identical orientation, $\Omega^{\mathrm{mom},z}_n=-\Omega_{n,xy}$
for the Berry connection $\mathcal A_n=\ii\langle u_n|\nabla_{\bk}u_n\rangle$
used in Eq.~\eqref{eq:kubo-chern-limit}. This conversion must also be
applied when comparing Hall signs. Overlap-based phases additionally
require matching the surface orientation. With Cartesian reciprocal
coordinates, $\Omega^{\mathrm{mom},\gamma}_n$ has units of length squared. The formula reveals why
small avoided crossings can produce sharply localized curvature and why
band-energy convergence alone does not establish convergence of this
observable. The band sum, AO basis, and reciprocal-space sampling require
separate convergence checks.

The product in Eq.~\eqref{eq:berry-curvature-dipoles} is invariant under
independent phase changes of nondegenerate eigenstates. At an exact
degeneracy, however, the individual-band assignment is not invariant
under rotations within the degenerate subspace, and division by the
vanishing energy difference is not defined. An isolated group of bands
must instead be treated through its projector or matrix-valued
connection. The Wilson construction below implements this subspace
viewpoint without resolving arbitrary eigenvectors within the group.
The interband expression describes the implemented finite-basis moment
representation and is not by itself a proof of complete-basis curvature
or an integer Chern number. Nor does this geometric quantity constitute
an implementation of Hall transport: Section~\ref{sec:kubo} separately
defines the occupation-, relaxation- and current-dependent DC tensor.

\subsection{Directed overlaps and Wilson loops}
Consider a directed loop $\bk_0,\ldots,\bk_{L}$ with
$\bk_L=\bk_0+\bG$, where $\bG$ is a reciprocal lattice vector.
For $N_{\mathrm{occ}}$ occupied states, Eq.~\eqref{eq:wannier90-mmn-definition}
assigns a square matrix $M_j=M(\bk_j,\bb_j)$ to each step
$\bb_j=\bk_{j+1}-\bk_j$, $0\leq j<L$. Reversing the step gives
\begin{equation}
 O(\bk;-\bb)=O(\bk+\bb;\bb)^\dagger,\qquad
 M(\bk+\bb,-\bb)=M(\bk,\bb)^\dagger .
 \label{eq:topology-ao-operator}
\end{equation}
The two ends of a link therefore enter in a definite order. The
construction retains ordered atom pairs, image-cell phases and the
same periodic atomic images as the Hamiltonian. Links across the
reciprocal boundary retain the shift $\bG$, implementing
$u_{n,\bk+\bG}(\br)=e^{-\ii\bG\cdot\br}u_{n\bk}(\br)$ in a consistent
boundary gauge.

At finite sampling the occupied-subspace overlap need not be unitary. Each
link is factorized and replaced by its unitary polar factor,
\begin{equation}
 M_j=U_j\Sigma_j V_j^\dagger,\qquad
 Q_j=U_jV_j^\dagger,\qquad
 \mathcal W=Q_0Q_1\cdots Q_{L-1}.
 \label{eq:topology-wilson}
\end{equation}
The smallest singular value of $M_j$ diagnoses loss of continuity or an
inadequately resolved subspace. A rank-deficient link is rejected. \tdkprev{Let $G_j$ be an $N_{\rm occ}\times N_{\rm occ}$ unitary matrix
acting on the occupied states at $\bk_j$. Under the gauge change
$C_{\rm occ}(\bk_j)\mapsto C_{\rm occ}(\bk_j)G_j$, with $G_L=G_0$
after boundary identification, the link and closed product transform as}
\begin{equation}
 Q_j\mapsto G_j^\dagger Q_jG_{j+1},\qquad
 \mathcal W\mapsto G_0^\dagger\mathcal W G_0 .
 \label{eq:topology-gauge}
\end{equation}
Thus the Wilson spectrum is gauge invariant although individual overlaps
are not. With the path and phase convention used here,
\begin{equation}
 \lambda_n(\mathcal W)=e^{2\pi\ii\bar x_n},\qquad
 \bar x_n=\frac{\arg\lambda_n\tdkprev{(\mathcal W)}}{2\pi}\pmod 1,\qquad
 \gamma=\arg\det\mathcal W .
 \label{eq:topology-centers}
\end{equation}
The $\bar x_n$ are the hybrid Wannier charge centers in reduced units,
and $\gamma$ is the total loop phase in this convention. Reversing the loop
reverses the eigenphases. The absolute center origin follows the atomic and
cell-origin convention, whereas the topological classification does not.

For spinful time-reversal symmetry, loops spanning half a reciprocal plane
connect two time-reversal-invariant boundaries. \tdkprev{The parity of Kramers-partner
exchange in the center spectrum gives the two-dimensional
$\mathbb Z_2$ invariant~\cite{Soluyanov2011}.}
The largest-gap construction tracks the center $z_\ell$ of the largest
gap between adjacent centers on each sampled loop and counts crossings
between successive loops~\cite{Soluyanov2011,Gresch2017}, giving
\begin{equation}
 \nu=N_{\mathrm{cross}}\pmod 2 .
 \label{eq:topology-z2}
\end{equation}
Loop resolution and transverse sampling are refined together. Acceptance
uses center displacements, neighboring-loop gap separation, boundary
Kramers pairing, and stable parity. The occupied rank is fixed and separated
from conduction states throughout the sampled surface.

\tdkprev{On a reciprocal torus, the first Chern number $C_1$ is the winding
of the determinant phase of the Wilson loop~\cite{Gresch2017}.
For loops along $k_x$, for example, $j$ labels steps along a loop
and $\ell$ labels the $N_\perp$ distinct values of $k_y$ over one
transverse period. Let $\gamma_\ell=\arg\det\mathcal W_\ell$.
In the chosen orientation, the discrete estimate is
\begin{equation}
 C_1^{\mathrm{mesh}}=\frac{1}{2\pi}\sum_{\ell=0}^{N_\perp-1}
 \operatorname{Arg}\exp\!\left[\ii(\gamma_{\ell+1}-\gamma_\ell)\right].
 \label{eq:topology-c1}
\end{equation}
The sum includes the step from the last loop back to the first,
with $\gamma_{N_\perp}=\gamma_0\pmod{2\pi}$ after boundary sewing.
The transverse mesh must resolve each phase increment.} Unlike the
time-reversal half-plane construction, this calculation covers a full
closed surface and does not require time-reversal symmetry. The native
implementation checks closure and stable winding under refinement and
retains the unrounded winding alongside the integer candidate.

\tdk{We obtain directed links from a Wannier90 neighbor list or generate
them for the chosen Wilson surface. The ordered points need not
coincide with the integration mesh used to converge the SCF potential,
which we hold fixed.}

SOC enters through a second-variational spinor
Hamiltonian built from the scalar states and pseudopotential SOC matrix
elements. \tdkprev{Let $C_{\mathrm{occ},\sigma}(\bk_j)$ be the block of rows of the
occupied spinor matrix with spin $\sigma$, and let
$O_j=O(\bk_{j+1};\bb_j)$. The link is
\begin{equation}
 M_j=\sum_{\sigma=\uparrow,\downarrow}
 C_{\mathrm{occ},\sigma}^\dagger(\bk_j) O_j C_{\mathrm{occ},\sigma}(\bk_{j+1}).
 \label{eq:topology-spinors}
\end{equation}
The occupied columns are selected from the spinor spectrum.}

\tdk{Scalar integration weights cannot replace an ordered product of
links. Whether we diagonalize at every point or reconstruct symmetry
equivalents, we retain the entire directed graph, including the
phases at reciprocal boundaries.}

\subsection{Independent property eigenframe reconstruction}
\label{sec:property-symmetry}
\tdk{A Wilson half-plane need not contain complete symmetry stars.
We relate only points present on the surface. Equivalent boundary
points share a diagonalization but keep their distinct link labels.}

For an operation taking a representative $\bk_r$ to $\bk_t$, let
$A_g(\bk_t)$ denote the cell-gauge AO action, including atom permutation,
real-spherical-orbital rotation and the image phase
$\exp[-2\pi\ii\,\bk_t\cdot\mathbf L_A]$. Here $\bk_t$ and
$\mathbf L_A$ have fractional reciprocal and integer direct-lattice
coordinates. The reconstructed scalar frame is
\begin{equation}
 \widetilde C_t=A_g(\bk_t)\mathcal K^{a_g}C_r,
 \qquad a_g\in\{0,1\},
\end{equation}
where $\mathcal K$ is complex conjugation. Before using it, the code
checks $\widetilde C_t^\dagger S_t\widetilde C_t-I$, the full residual
$R_t=H_t\widetilde C_t-S_t\widetilde C_t\varepsilon_r$, and
$\widetilde C_t^\dagger R_t$. The last check detects projected energy
errors that an AO-scaled residual can underestimate in an ill-conditioned
basis. The actual frozen target Hamiltonian is used, not an operator
symmetrized to force agreement. Inconsistent orbits are rejected without
an unreported target diagonalization.

The scalar target gauge is then known, allowing second-variational SOC
eigenvectors to be transported with the corresponding spin rotation and,
when appropriate, physical time reversal. The implementation uses the
conjugate SU(2) representation consistent with its
$(\sigma_x,-\sigma_y,\sigma_z)$ SOC convention. The complete reconstructed
SOC frame is checked for normalization and its target Hamiltonian
residual before band selection. A truncated scalar window that cuts a
degenerate group is rejected. Convergence of a complete window remains
a separate physical requirement.

\tdk{With either K290~\cite{Worlton1972} or spglib~\cite{Togo2024Spglib},
we reconstruct states at time-reversal-invariant momenta (TRIM) and
on neighbor graphs, Wilson surfaces and symmetry-generated point
sets, independently of any reduction of the restricted SCF mesh.
MPI groups share the orbits and evaluate directed overlaps in batches.
Cross-$\bk$ overlaps need not be Hermitian. We retain ordered atom
pairs, reciprocal-image phases and the original order of all links.}

\tdkprev{We compare the occupied frames obtained by direct diagonalization
($C_{\rm occ}^{\rm full}$) and symmetry reconstruction ($C_{\rm occ}^{\rm rec}$).
Here the superscript $\mathrm{full}$ refers to the mesh, not the band count.
At each $\bk_i$ we evaluate
$G_i=[C_{\rm occ}^{\rm full}(\bk_i)]^\dagger S_i C_{\rm occ}^{\rm rec}(\bk_i)$
using independently integrated Gaussian overlaps and test the link law
$M^{\rm rec}_{ij}=G_i^\dagger M^{\rm full}_{ij}G_j$.} Thus a degenerate gauge
rotation is permitted, but a missing subspace component is not.
\tdk{For stanene, both symmetry implementations reduce the number of
diagonalizations from 37,056 to 12,481 and reproduce the Wilson
spectra and $\nu=1$. In this small basis the checks cost more than
the saved diagonalizations. They matter when the sampling of the
SCF potential breaks a nominal crystal symmetry. A reconstructed
frame can then remain orthonormal yet fail the Hamiltonian test
(Supplementary Material, Sec.~S11).}

\begin{figure}[tbp]
 \centering
 \includegraphics[width=6.68in]{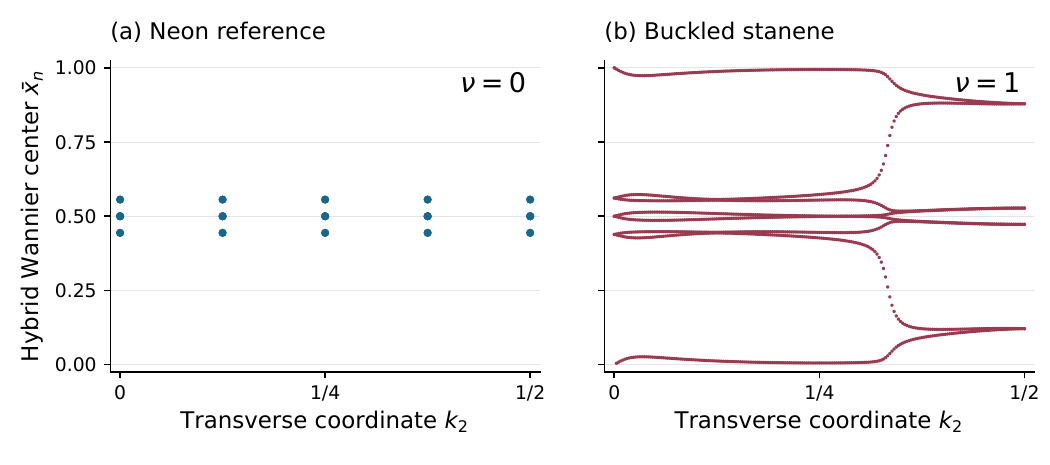}
 \caption{Hybrid Wannier centers for
 (a) a periodic neon reference and
 (b) buckled stanene. Points give the centers in reduced units. Degenerate centers coincide. Each loop winds once along
 the first reciprocal coordinate, while the transverse coordinate spans
 $0\leq k_2\leq 1/2$ at $k_3=0$. The neon and stanene surfaces contain
 five and 193 loops, respectively, and yield $\nu=0$ and $\nu=1$.
 All eight occupied spinor centers are shown.}
 \label{fig:topology}
\end{figure}

Figure~\ref{fig:topology} contrasts periodic neon ($\nu=0$) and
buckled stanene ($\nu=1$), a quantum spin Hall system~\cite{Xu2013}.
The parity of the Wilson-center crossings distinguishes the two
systems. The neon calculation truncates the scalar space within a
degenerate multiplet. Restoring complete multiplets preserves the
index, although the detailed spectrum is sensitive to truncation
(see the supplementary material).

\subsection{From Wilson winding to a local Chern marker}
The integer winding has a useful real-space counterpart. Consider
the two-orbital lattice model of Qi, Wu and Zhang~\cite{Qi2006}
\begin{equation}
 H(\bk)=\sin k_x\,\sigma_x+\sin k_y\,\sigma_y+
 (m+\cos k_x+\cos k_y)\sigma_z ,
 \label{eq:chern-lattice}
\end{equation}
where the Pauli matrices act on the two orbitals. We use unit lattice
spacing, unit energy scale, dimensionless mass $m$ and half filling.
For $m=-1,+1,+3$ the lower band has Wilson winding $C_1=+1,-1,0$,
respectively. The Hall response approaches $-C_1$ in units of $e^2/h$
in the limit of Eq.~\eqref{eq:kubo-chern-limit}. At $m=1$ and
$k_{\rm B}T=0.05$, increasing $\Gamma$ from 0.1 to 0.5 reduces the
response from 0.998 to 0.945 in these units (Fig.~S3).

\begin{figure}[tbp]
 \centering
 \includegraphics[width=6.68in]{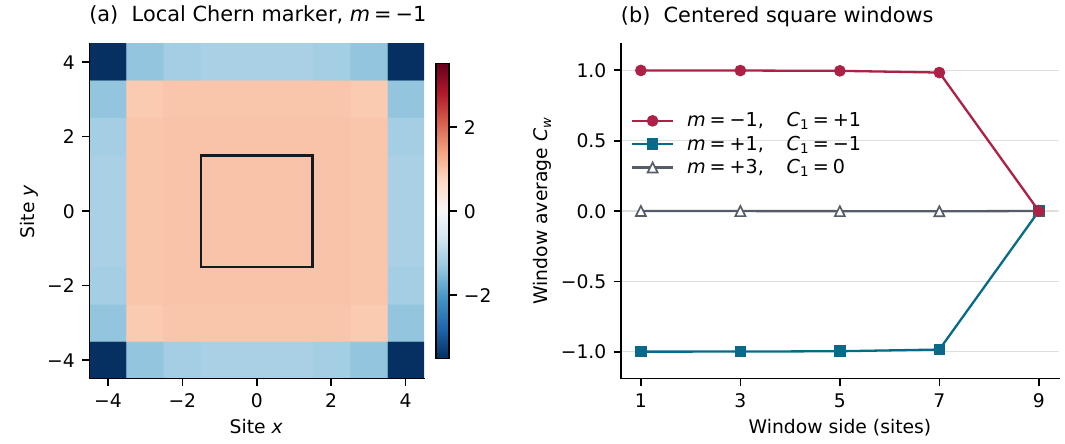}
 \caption{Chern marker on an open $9\times9$ lattice.
 (a) Site contributions for $m=-1$, summed over the two orbitals.
 The square marks the central $3\times3$ window.
 (b) Mean marker in concentric windows of increasing side length.
 The legend gives the Wilson winding of the corresponding periodic
 system. Lines connect sampled windows.}
 \label{fig:chern-windows}
\end{figure}

Opening the boundaries changes how the topology can be observed.
In Fig.~\ref{fig:chern-windows}(a), the outermost sites compensate
the positive contribution of the interior. \tdkprev{For a square window $w$ of side $\ell$ in lattice units,
we sum the two orbital contributions at each site and divide the
sum over the window by its area $A_w=\ell^2$. This gives the mean
marker $C_w$ of Eq.~\eqref{eq:finite-window-chern}. For $m=-1$,
$C_w$ is 0.999} in the central $3\times3$ window and still 0.984 in the
$7\times7$ window. Including the last shell drives the mean to zero
in all three phases. The spatial window in
Eq.~\eqref{eq:finite-window-chern} thus determines whether the
measurement distinguishes the phases.

\section{Crystalline representations and topological quantum chemistry}
\label{sec:tqc}
\subsection{Inversion representations and parity indices}
The native inversion analysis evaluates
representations at TRIM. This analysis
requires spatial inversion of the crystal, unlike the time-reversal
pairing used to reduce a scalar SCF mesh. The TRIM states are obtained at
the converged SCF potential independently of the integration mesh,
by direct diagonalization or the optional validated reconstruction of
Section~\ref{sec:property-symmetry}, without a Wannier90 execution or
a Wannier fit. If
$T_{\mathcal I}(\bk)$ is the coefficient-space action of inversion,
including atom permutations, orbital parities and lattice phases, its
\tdkprev{representation on the occupied subspace is
\begin{equation}
 D_{\mathcal I}(\bk)=C_{\rm occ}^\dagger(\bk)S(\bk)
                   T_{\mathcal I}(\bk)C_{\rm occ}(\bk).
 \label{eq:topology-inversion}
\end{equation}
The parity indices require all occupied states. For a parity analysis
of another isolated band group, we replace $C_{\rm occ}$ by the matrix
$C_{\rm sel}$ of selected columns of $C$.}
The overlap metric distinguishes the coefficient transformation
$T_{\mathcal I}$ from \tdkprev{the AO matrix of the inversion operator}.
Decomposition into irreducible representations (irreps) gives even and odd multiplicities without
assigning gauge-dependent labels to individual vectors within a mixed
degenerate eigenspace. For spinful time-reversal symmetry, the number of
odd occupied Kramers pairs yields the two-dimensional plane index or
the three-dimensional strong and weak Fu--Kane
indices~\cite{FuKane2007}, together with an inversion $z_4$ indicator
in three dimensions. An exact integer comparison with the analytic
inversion-subgroup elementary-band-representation (EBR) signatures also
tests membership in their integer lattice and the existence of a
nonnegative decomposition~\cite{Bradlyn2017,Po2017}. The implementation
uses inversion rather than a complete space-group EBR catalogue, and an
atomic-compatible signature does not establish trivial topology.
Metric, subspace, energy-commutator and time-reversal checks precede
classification. Additional parity calculations recover $\nu=0$ for
neon and $\nu=1$ for stanene. The corresponding tests are described
in the supplementary material and leave the retained Wilson spectra
unchanged.

\subsection{Little groups, nonsymmorphic phases, and spin}
The extension from inversion to general crystalline symmetry needs more
than a list of point rotations. Write a space-group operation as
$g=\{W_g|\tau_g\}$ in fractional direct coordinates, so that
$x\mapsto W_gx+\tau_g$. For cell matrix $A$, the Cartesian operation is
$R_g=AW_gA^{-1}$. Reciprocal fractional vectors transform with
$W_g^{-T}$, not in general with $W_g$. An antiunitary operation
$g\Theta$ additionally reverses $\bk$.

At a fixed fractional $\bk$, the little group contains operations
mapping $\bk$ to itself modulo a reciprocal vector. Choose one
representative per coset modulo integer translations of the cell.
Composition gives
\begin{equation}
 W_{gh}=W_gW_h,\qquad
 L(g,h)=\tau_g+W_g\tau_h-\tau_{gh}\in\mathbb Z^3 .
 \label{eq:coset-products}
\end{equation}
For spinors, the SU(2) lifts additionally give a sign $z(g,h)$.
The matrices acting in a fixed Bloch subspace must satisfy
\begin{equation}
 D_g\,{}^{a_g}\!D_h=\omega(g,h)D_{gh},\qquad
 \omega(g,h)=e^{-2\pi\ii\bk\cdot L(g,h)}z(g,h),
 \label{eq:projective-group}
\end{equation}
where $a_g=0$ denotes a unitary operation, $a_g=1$ denotes antiunitarity and
\({}^{1}\!D_h=\overline{D_h}\).
Physical $\Theta^2=-1$ contributes to the spin factor.
Associativity requires the twisted cocycle identity
\begin{equation}
 \omega(g,h)\omega(gh,j)
 ={}^{a_g}\!\omega(h,j)\,\omega(g,hj).
 \label{eq:cocycle}
\end{equation}
This distinguishes screw/glide operations from a point-group
approximation and double-valued representations from scalar ones
\cite{SpglibDefinitions,SpgrepFormulation}.

A conventional centered cell has distinct cosets with the same rotation
and different translations. Collapsing them by rotation alone loses
folded translation sectors. Conversely, character data calculated in
that conventional quotient cannot be matched blindly to a primitive-cell
EBR table. Both the cell transformation and representation convention
must be recorded.

\subsection{Metric sewing and degeneracies}
Let $T_g$ contain the atom/AO action, Bloch-image phases and spin action.
\tdkprev{The sewing matrix between the selected frames at $\bk$ and $g\bk$ is
\begin{equation}
 B_g(\bk)=C_{\rm sel}^\dagger(g\bk)S(g\bk)
 T_g(\bk)\,{}^{a_g}\!C_{\rm sel}(\bk).
 \label{eq:sewing}
\end{equation}}
For a closed selected subspace it is unitary and reconstructs the
transformed frame. Metric normalization, closure, and energy
compatibility must be checked before extracting characters.
Degeneracy is not resolved by labeling individual eigenvectors:
unitary rotations within a degenerate block are physically arbitrary.

For a unitary little group and a complete character table with the
same factor system, multiplicities follow from
\begin{equation}
 n_\alpha=\frac{1}{|G_{\bk}|}
 \sum_{g\in G_{\bk}}\overline{\chi_\alpha(g)}\,\chi(g).
 \label{eq:character-decomposition}
\end{equation}
The result must be a nonnegative integer, with consistent reconstructed
character and total dimension. Antiunitary operations require
corepresentation theory, not unmodified use of this character formula.
Characters alone also do not determine the sewing of directed Wilson
links between different k-points.

The native implementation constructs a complete projective character
table for the supplied unitary little group, rather than importing
standard-label tables. Actual GPW/GAPW Gaussian coefficient actions
include the atom permutation, AO rotation, cell-image phase and,
where requested, the post-SCF GTH spinor action. The selected band
sewing matrices are checked against Eq.~\eqref{eq:projective-group}
before characters are decomposed. Failed covariance or noninteger
multiplicities are rejected, not repaired by rotating eigenvectors
or rounding a defective representation.

\subsection{Antiunitary corepresentations}
Let the little group be $M=H\cup aH$, where $H$ is its unitary
subgroup. An irreducible projective character $\chi_\alpha$ of $H$
has antiunitary partner
\begin{equation}
 \chi_\alpha^a(h)=
 \frac{\omega(h,a)}{\omega(a,a^{-1}ha)}
 \overline{\chi_\alpha(a^{-1}ha)} .
 \label{eq:corep-partner}
\end{equation}
The Wigner indicator is~\cite{SpgrepCorepresentations}
\begin{equation}
 w_\alpha=\frac{1}{|H|}\sum_{b\in aH}
                  \omega(b,b)\chi_\alpha(b^2)\in\{+1,-1,0\}.
 \label{eq:wigner-corep}
\end{equation}
Type $+1$ retains one copy of the unitary irrep, type $-1$ requires
two copies, and type $0$ pairs two inequivalent partner irreps.
The native implementation determines these types and their integer
unitary restriction matrix. Odd type-$-1$ multiplicities or unequal
type-$0$ partner counts invalidate a selected band space.
Spin and nonsymmorphic phases enter the same factor system and cannot
be tested separately after those phases have been discarded.

These signs are neither topological indices nor antiunitary
eigenvalues. Type $+1$ does not exclude Kramers degeneracy: an
already multidimensional spin irrep can contain the required doublet
without additional doubling. At a generic centrosymmetric SOC point,
in contrast, the identity-only unitary subgroup may be doubled by
the combined inversion--time-reversal operation.
No canonical antiunitary eigenvector basis is assigned.
The electronic-structure calculation constructs the nonmagnetic
gray extension, which adjoins time reversal and its products with
every spatial operation to the spatial group. The underlying algebra also
accepts supplied magnetic factor systems, but this is not a magnetic
space-group search or self-consistent noncollinear SOC calculation.

\subsection{Character correspondence and explicit lift conventions}
Equal dimensions do not identify irreducible representations.
To compare a generated table with named reference characters, let
$p(g)$ be a supplied operation isomorphism and let $\eta_g$ relate
the two representation lifts. With $z^{[a_g]}=z$ for a unitary
operation and $z^{[a_g]}=\bar z$ for an antiunitary operation, consistency
requires
\begin{align}
 \omega_{\mathrm{t}}(g,h)
 &=\eta_g\eta_h^{[a_g]}\bar\eta_{gh}
       \omega_{\mathrm{r}}(p(g),p(h)), \\
 \chi_{\mathrm{t}}(g)&=\eta_g\chi_{\mathrm{r}}(p(g)),\qquad g\in H.
 \label{eq:character-reference-map}
\end{align}
The operation map must preserve products and antiunitary flags.
The phases must be supplied from the actual spatial, Bloch and spin
conventions: solving a factor-system coboundary alone cannot fix
names, since an additional one-dimensional character can preserve
the factors while permuting equal-dimensional irreps. In particular,
the spin lifts returned by the factor construction are reused.
Independently recomputing a lift at a quaternion branch tie can choose
the other SU(2) representative through rounding. This includes some
cubic rotations as well as $\pi$ rotations. The Gaussian SOC sewing
path uses these same stored lifts, not a second Cartesian-to-spin
conversion. For an antiunitary operation the stored spin factor
already contains $J=i\sigma_y$. This factor is removed before the
frame transformation applies $JK$, so that physical time reversal
is included exactly once. The conjugate spin convention of the
CP2K SOC Hamiltonian is retained.

Orthogonality alone is also insufficient to certify a reference
table. Let $L_g$ denote the left regular action of the twisted
unitary group algebra, $d_\alpha=\chi_\alpha(e)$, and
$\nu_\alpha=|H|^{-1}\sum_{g\in H}|\chi_\alpha(g)|^2$.
The native matcher constructs
\begin{equation}
 P_\alpha=\frac{d_\alpha}{\nu_\alpha|H|}
               \sum_{g\in H}\overline{\chi_\alpha(g)}L_g
 \label{eq:character-central-projector}
\end{equation}
and checks Hermiticity, idempotence and commutation with every $L_g$,
in addition to character orthogonality and
$\sum_\alpha d_\alpha^2/\nu_\alpha=|H|$.
For ordinary unitary irreps $\nu_\alpha=1$. Paired and doubled Wigner
restrictions have norms 2 and 4, respectively. These tests certify
the unitary restrictions, not their extension to antiunitary
corepresentations, which is checked separately as described above.
Only a unique bijection of the complete character columns is accepted.
The reference interface does not by itself standardize an arbitrary
input cell, name a complete EBR catalogue, or establish global band
connectivity.

\subsection{Nonsymmorphic band compatibility on explicit segments}
For a directed connection from $\bk_a$ to $\bk_b+\bG$, define
$\mathbf d=\bk_b+\bG-\bk_a$. A segment symmetry must satisfy
\begin{equation}
 \sigma_g W_g^T\mathbf d=\mathbf d,\qquad
 \sigma_g=(-1)^{a_g},
 \label{eq:line-stabilizer}
\end{equation}
within the fractional-coordinate tolerance, not merely modulo a
reciprocal vector. Intersection of the endpoint little groups is
insufficient: ordinary time reversal can fix two TRIM endpoints
without preserving any interior point of their connecting segment.

To compare representations at the endpoints, remove the continuously
varying translational part using
\begin{equation}
 \eta_g(\bk)=e^{2\pi\ii\bk\cdot\tau_g},\qquad
 \bar\omega(g,h)=\eta_g\,{}^{a_g}\!\eta_h\,
                         \eta_{gh}^*\omega(g,h).
 \label{eq:line-rephasing}
\end{equation}
The conjugation for an antiunitary first factor is essential.
Both endpoints must produce the same rephased factor on the segment
subgroup. Its unitary projective characters provide a common basis
for integer endpoint-to-line branching matrices $B_a,B_b$.
With selected endpoint multiplicities $m_a,m_b$, compatibility requires
\begin{equation}
 B_a m_a=B_b m_b .
 \label{eq:line-compatibility}
\end{equation}
The destination rephasing uses $\bk_b+\bG$, not just $\bk_b$.
For example, a screw eigenvalue branch may exchange with another after
one reciprocal period. Ignoring $\bG$ would erase this monodromy.
Integer changes of coset representatives cancel between the
characters and the rephasing.

Endpoint corepresentations are restricted as whole representations.
If $R_a$ and $R_\ell$ give the unitary restrictions of endpoint and
line corepresentations, their branching $C_a$ satisfies
\begin{equation}
 R_\ell C_a=B_a R_a .
 \label{eq:corep-subduction}
\end{equation}
If the line has no antiunitary stabilizer, $B_aR_a$ instead describes
the branching into unitary line irreps. This retains endpoint partner
constraints even when time reversal is absent on the interior.
A spinful glide model illustrates the distinction: opposite glide
partners at Gamma become same-branch pairs at the boundary, preventing
an isolated two-band connection but allowing a four-band one.
For valid corepresentations, unitary and corepresentation line-count
compatibility are equivalent. The latter resolves the partner
structure rather than introducing a new invariant.

\tdk{We evaluate compatibility along directed segments of a Wannier90
neighbor list or a Wilson loop, including reciprocal-image phases
and, where appropriate, antiunitary endpoint data. MPI ranks share
the sewing and restriction calculations but retain copies of the AO
metrics and selected frames. Compatibility at the endpoints alone
cannot establish a gap along the segment or global band connectivity.}

\subsection{Site-induced atomic band representations}
The native induction kernel starts from a supplied fractional site $q$
and constructs its orbit $q_j=t_jq$ modulo integer translations.
Representatives $t_j$ are adjusted by lattice translations to reach the
chosen positions exactly. Localized orbitals carry irreps of the site
stabilizer. An antiunitary stabilizer instead requires the complete
corepresentations described above. Their unitary restriction characters
are denoted by $\chi_\alpha$.

For a unitary little-group operation $g$ that fixes site $j$ modulo
translations, set
\begin{equation}
 L_{gj}=W_gq_j+\tau_g-q_j\in\mathbb Z^3,\qquad
 h_j=t_j^{-1}\{I|-L_{gj}\}g t_j .
\end{equation}
The induced character is
\begin{equation}
 \chi^{\uparrow}_\alpha(g;\bk)=
 \sum_{j:\,gq_j=q_j\bmod\mathbb Z^3}
 e^{-2\pi\ii\bk\cdot L_{gj}}
 \frac{z(g,t_j)}{z(t_j,h_j)}\,
 {}^{a_{t_j}}\!\chi_\alpha(h_j).
 \label{eq:atomic-induction}
\end{equation}
This is the Bloch form of site induction~\cite{CanoBradlyn2021}, with
the spin factor in the same convention as Eq.~\eqref{eq:projective-group}.
Antiunitary orbit representatives conjugate the onsite character even
though $g$ itself is unitary. Omitting this conjugation loses complex
orbital partners.

The implementation retains conventional-cell centering cosets and keeps
each local representation column fixed across k points. Its band rank
is the orbit multiplicity times the local dimension. No full band
diagonalization or orbital gauge choice is needed to generate these
atomic reference characters. Validation compares their little-group
decompositions and segment restrictions with independent Cartesian
s/p/d orbital and spin traces. Site induction alone neither enumerates
all Wyckoff positions nor establishes that an induced representation
is elementary.

\subsection{Generating site-symmetry families}
The possible atomic reference positions need not be occupied by atoms
in the input structure. A separate geometric kernel obtains them from
the complete supplied space group. For each operation it solves
\begin{equation}
 (W_g-I)q=-\tau_g\pmod{\mathbb Z^3}
\end{equation}
and closes the resulting connected fixed sets under nonempty
intersection. Saturating the integer row lattice yields primitive
normals $B$ for each connected affine torus,
\begin{equation}
 Bq=c\pmod{\mathbb Z^r},\qquad d=3-r.
\end{equation}
Distinct components are retained: for example, $2q_x=0\pmod1$
contains both $q_x=0$ and $q_x=1/2$. Integer right-hand sides are
enumerated from the bounds of the unit cube rather than by sampling
a coordinate mesh. Subsequent space-group equivalence identifies the
families, and a generic representative is checked against its entire
site stabilizer.

Closure containment supplies specialization relations between families.
A site group is maximal when its family has no higher-symmetry
specialization. This provides the geometric input to site induction,
but does not replace the representation-level elementarity tests needed
for an EBR catalogue. The construction retains the supplied cell and
origin conventions and does not assign standard Wyckoff letters.

A separate native matching layer can attach an independently supplied
affine reference catalogue to these families. For a reference
$q=q_0+D\alpha$ in the same cell and origin convention, a group
operation must satisfy
\begin{equation}
 BW_gD=0,\qquad B(W_gq_0+\tau_g)-c\in\mathbb Z^r,
 \qquad \operatorname{rank}D=3-r.
 \label{eq:affine-reference-match}
\end{equation}
The tangent identity uses bounded integer arithmetic. Orbit
multiplicities must also agree, and the complete correspondence must
be bijective. Checking the whole affine family avoids treating a
nongeneric reference origin as a generic site. Independent generators
and Wyckoff coordinates provide a convention-aware validation of this
layer. Standard letters remain supplied metadata rather than labels
inferred by the Gaussian analysis. This geometric correspondence does
not identify onsite irreps with equal dimension.

\subsection{Real-space specialization and composite witnesses}
Matching little-group labels at sampled momenta is weaker than
equivalence of band representations. A stronger constructive test
uses a symmetry-preserving displacement of Wannier centers and
transitivity of induction~\cite{Cano2018}. Let $q$ lie in a generic
site family with stabilizer $H$, and let $q'$ be a higher-symmetry
endpoint with stabilizer $H'$. If the lifted path from $q$ to $q'$
is fixed by $H$, then induction of an onsite representation $\sigma$
gives
\begin{equation}
 \sigma\uparrow H'=\bigoplus_\beta B_{\beta\sigma}\rho_\beta,
 \qquad
 \operatorname{BR}_{q,\sigma}\simeq
 \bigoplus_\beta B_{\beta\sigma}\operatorname{BR}_{q',\beta}.
 \label{eq:site-specialization-induction}
\end{equation}
Unlike a fit of reciprocal signatures, this supplies a real-space
equivalence witness. A maximal-site representation can still be
composite if it is equivalent through such paths to a direct sum at
another site. Maximal site symmetry alone is insufficient.

The native implementation solves for an original operation $g$ and
integer lift $L$ such that $y=W_gq'+\tau_g+L$ lies in the source's
lifted affine closure. Every source stabilizer is checked against
\begin{equation}
 (W_h-I)(q-y)=0,\qquad h\in H,
 \label{eq:site-path-stabilizer}
\end{equation}
without reduction modulo lattice vectors. The destination stabilizer
is represented as a finite group fixing $y$ exactly, using translations
$y-W_hy$. Its orbit of $q$ gives the finite induced representation.
Physical spin factors and antiunitary operations are retained.
Transport to a different destination orbit image preserves the
original seed's representation-column labels.

Decomposition uses complete onsite irreps or corepresentations.
For the latter, unitary restrictions are orthogonal but need not
have unit character norm. The implementation therefore divides each
character inner product by the reference norm and checks the full
reconstructed character, integer multiplicities and band dimension.
Singleton inductions define equivalence classes. Multi-summand
inductions provide explicit composite witnesses. Recursive expansion
terminates because every summand has strictly smaller positive
whole-band dimension. For the resulting nonnegative matrix $E$,
independently generated reciprocal signatures and ranks obey
\begin{equation}
 AE=A,\qquad N^TE=N^T.
 \label{eq:site-expansion-check}
\end{equation}
\tdkprev{For each decomposition we record the summands, lifted endpoints,
branching matrices and equivalent representatives. Identical columns
of $A$ alone do not establish equivalence.} An unreduced generator is not,
by itself, a certificate of canonical EBR identity or a verdict on
the topology of the actual electronic bands.

\subsection{Reciprocal fixed families and primitive cycles}
The same affine-torus machinery also constructs reciprocal-space
symmetry families, consistent with the relation between wave-vector
types and reciprocal-space Wyckoff geometry~\cite{BilbaoReciprocal}.
For an original operation with antiunitary flag $a_g$, the effective
fractional reciprocal action is
\begin{equation}
 K_g=(-1)^{a_g}W_g^{-T},\qquad
 (K_g-I)\bk=0\pmod{\mathbb Z^3}.
\end{equation}
Identical $K_g$ are identified only for geometric enumeration. The
full original stabilizer is restored at each generic seed. Centering
cosets, nonsymmorphic translations and, where present, inversion
combined with time reversal still enter the representation factors. Translation-free
reciprocal geometry does not justify discarding those operations.

Each connected closure has saturated normals $N$ and equation
$N\bk=c\pmod{\mathbb Z^r}$. A Smith certificate $UNV=D$ gives a
primitive basis $V_{:,r+1:3}$ of its integer tangent lattice. These
integer vectors generate torus cycles. An arbitrary floating-point
nullspace need not generate the full lattice. For each specialization,
an original operation $g$ and integer shift $G$ place its seed in the
parent's lifted closure,
\begin{equation}
 N_{\rm parent}(K_g\bk_{\rm child}+G-\bk_{\rm parent})=0.
\end{equation}
The code checks closure containment for every child tangent direction
and solves the lift as an exact integer equation. It returns explicit
points and directed segments, including self-edges with nonzero
reciprocal shifts for primitive cycles. Symmetry-related child images
are evaluated as additional points rather than matched through
assumed irrep labels.

\tdk{At the generated points we diagonalize the frozen Hamiltonian or
reconstruct symmetry-equivalent frames. We retain all directed
segments and sample each uniformly, including both endpoints.}

If successive lifted samples are $\bk_j+G_j$, the stored subedge
uses $G_{j+1}-G_j$, not just the target offset. Thus wrapping and
deduplicating the sampled points preserve the full directed path and
its reciprocal winding, including nonsymmorphic monodromy.

\tdk{At each sample we require separation from the computed excluded
bands and check the metric, subspace, Hamiltonian and sewing law.
For a group of lowest bands we can also require a positive indirect
gap over the sampled set. Neither test establishes isolation between
samples.}

Removing higher-symmetry subsets
can disconnect a fixed torus, so connected closures are not a complete
decomposition into open cells. Their incidence graph and primitive
cycles do not by themselves establish complete equivariant band
connectivity, primitive-cell equivalence or EBR elementarity.

\subsection{Atomic signature matrices on explicit reciprocal sets}
Combining the generated sites with the induction kernel gives a native
integer signature matrix for a supplied reciprocal set $\mathcal K$,
\begin{equation}
 A_{(\bk,\beta),(q,\alpha)}
 =n_{\beta}\!\left[\chi^{\uparrow}_{q,\alpha}(\cdot;\bk)\right],
 \qquad \bk\in\mathcal K .
\end{equation}
The column $(q,\alpha)$ retains one Wyckoff-family representative and
one onsite irrep or corepresentation at every point. Rows use unitary
irreps unless the little group has an antiunitary coset. In that case
they count complete corepresentations after checking the required
unitary partner multiplicities. Consequently,
\begin{equation}
 \sum_\beta d_{\bk\beta} A_{(\bk,\beta),(q,\alpha)}
 =N_{q\alpha}
\end{equation}
is the same physical band rank for every $\bk$. Counts are not generally
numbers of Kramers pairs: corepresentation dimensions and pairing types
are retained explicitly.

The implementation preserves all sites, including nonmaximal ones,
and does not identify columns merely because their sampled signatures
coincide. An incoming unitary character vector can be decomposed in
the same row basis after matching its operation indices, provided it
uses the same spin/Bloch convention. This algebraic check does not replace
Hamiltonian covariance or selected-subspace closure for actual Gaussian
states. The matrix remains a redundant atomic reference for the
explicit set $\mathcal K$, not an automatically complete EBR matrix:
reciprocal-stratum completeness and representation elementarity remain
separate from the integer decomposition of this supplied matrix.

\subsection{Exact signed and nonnegative signature decompositions}
For an integer signature matrix $A\in\mathbb Z^{m\times n}$, the native
integer kernel constructs a Smith form~\cite{CanoBradlyn2021},
\begin{equation}
 UAV=D,\qquad
 D=\operatorname{diag}(d_1,\ldots,d_r,0,\ldots),\qquad
 d_i>0,\quad d_i\mid d_{i+1},
\end{equation}
where $U$ and $V$ are unimodular integer matrices. With $c=Ub$,
the equation $Ax=b$ has an integer solution precisely when
\begin{equation}
 c_i=0\quad(i>r),\qquad c_i\equiv0\pmod{d_i}\quad(i\leq r).
\end{equation}
A witness is obtained as $x=Vy$, with $y_i=c_i/d_i$ for $i\leq r$
and zero free components. The implementation checks both $UAV=D$
and $Ax=b$ using bounded 64-bit integer arithmetic. Rank decisions
do not use floating-point thresholds. Growth beyond the arithmetic
bound or exhaustion of the factorization work limit returns an
unresolved status, not a negative membership decision.

For the nonnegative signature matrices used here, the stronger condition
$Ax=b$, $x\in\mathbb Z_{\geq0}^n$, is tested separately. At a search
node with residual $b'\geq0$, a nonzero column $j$ has the finite bound
\begin{equation}
 0\leq x_j\leq
 \min_{i:A_{ij}>0}\left\lfloor\frac{b'_i}{A_{ij}}\right\rfloor.
\end{equation}
Row-wise gcds of the remaining columns and their zero supports prune
the complete enumeration. Zero columns can be set to zero. Every
accepted witness is checked exactly. A caller-specified node budget
bounds the potentially exponential search. An exhausted budget is
explicitly undecided and must not be interpreted as absence of an
atomic decomposition.

These are decisions about the supplied columns and sampled rows.
The Smith divisors of an incomplete reciprocal sample are not, by
themselves, the space group's symmetry-indicator group. Nonnegative
membership likewise does not prove triviality of a Bloch bundle.
The integer routines do not add an automatic general-classification
input mode or replace spectral isolation and compatibility checks.

\subsection{Joint compatibility lattice and atomic quotient}
The separate edge tests can be assembled into one integer system.
Let $n\in\mathbb Z^N$ contain the point-specific irrep or full
corepresentation multiplicities, and let $P_a$ select the block at
point $a$. For an edge $e:a\to b+G_e$, the unitary line restrictions
give a block row
\begin{equation}
 C_e=B_aR_aP_a-B_bR_bP_b,\qquad Cn=0,
 \label{eq:joint-compatibility}
\end{equation}
where $R_a$ is the endpoint corepresentation restriction, or the
identity at a purely unitary point. The line corepresentation
restriction is injective: its disjoint unitary supports and prescribed
pairing or doubling uniquely determine valid line counts. Thus these
unitary equations also enforce equality of the full line
corepresentations. When $a=b$, both terms act on the same block,
but their rephasing still uses $G_e$. A screw-loop relation must not
be discarded as an edge connecting a point to itself.

Symmetry-equivalent points must not carry independent labels. Let
$s$ map $k_a$ to $k_b+G$, and for a destination little-group operation
$h$ set $h_a=s^{-1}hs$. The actual coset representatives obey
$hs=\{I|L\}sh_a$, with
\begin{equation}
 L=\tau_h+W_h\tau_s-\tau_s-W_s\tau_{h_a}\in\mathbb Z^3.
\end{equation}
Writing $z$ for the spin factor at Gamma, including physical
time-reversal squaring, the transported unitary character is
\begin{equation}
 \chi_b(h)=\frac{z(h,s)}{z(s,h_a)}e^{-2\pi i k_b\cdot L}
 \begin{cases}
 \chi_a(h_a),&s\text{ unitary},\\
 \chi_a(h_a)^*,&s\text{ antiunitary}.
 \end{cases}
 \label{eq:star-character-transport}
\end{equation}
Independent integer changes of endpoint representatives therefore
retain the necessary Bloch phase. We check conjugation of the
complete product table and the twisted factor law, including
antiunitary little-group operations. Character decomposition must
give a bijective unitary-irrep map. Restriction to the unitary
subgroup then determines the full corepresentation map $M_s$,
which must preserve dimensions. A spanning set of star relations
adds $M_sP_a-P_b$ to $C$. Edge winding and star identification
remain distinct constraints.

For the supplied graph $\mathcal G$, define
\begin{equation}
 \mathcal B_{\mathcal G}=\ker_{\mathbb Z} C,\qquad
 \mathcal X_{\mathcal G}
 =\mathcal B_{\mathcal G}/\operatorname{im}_{\mathbb Z}A.
 \label{eq:graph-quotient}
\end{equation}
This follows the compatible-representation/atomic-lattice construction
of symmetry indicators~\cite{Po2017}, but explicitly retains the scope
of the supplied graph. A Smith factorization $U_CCV_C=D_C$ of rank
$s$ supplies the saturated integer kernel
$K=(V_C)_{:,s+1:N}$. Saturation matters: rescaling rational nullspace
vectors separately need not produce the entire integer kernel.
Every atomic column must admit an exact solution $A=KY$. Failure
invalidates the reference/compatibility construction.

Writing $q=N-s$, the Smith form $U_YYV_Y=D_Y$ of rank $r$ gives
\begin{equation}
 \mathcal X_{\mathcal G}\simeq
 \mathbb Z^{q-r}\oplus\bigoplus_{i=1}^{r}\mathbb Z_{d_i}.
 \label{eq:graph-quotient-factors}
\end{equation}
Factors with $d_i=1$ are trivial. For a compatible Gaussian signature
$b=Kz$, its class is $U_Yz$ modulo the nonzero divisors, with the
remaining integer coordinates retained. The class vanishes precisely
when a signed atomic decomposition exists. Nonnegative decomposition
is a stronger, separate question. An incompatible signature has no
quotient class. It is not assigned a nonzero topological index.

The native implementation checks $CK=0$ and $KY=A$ and exports
the matrices, Smith row map, factors and target residues for
independent verification. It removes duplicate homogeneous equations
without replacing the integer kernel by a floating-point nullspace.
Resource or coefficient-growth limits remain unresolved outcomes.
These calculations are replicated on MPI ranks, not distributed
sparse integer factorizations.

Star relations between supplied points are now included. Missing
points or global compatibility relations
can leave free factors in Eq.~\eqref{eq:graph-quotient-factors}.
They are diagnostics of the supplied lattices, not additional physical
topological invariants. Conversely, vanishing free rank only means
that the atomic columns span the compatible space rationally at this
sample. It does not certify omitted congruence constraints, complete
reciprocal coverage, EBR completeness or spectral isolation throughout
the Brillouin zone.

\subsection{Connecting atomic references to Gaussian bands}
\tdk{We compare the symmetry data of an isolated group of Gaussian bands
with the atomic signatures on the same reciprocal set. This comparison
applies to scalar GPW and GAPW calculations and to post-SCF GTH SOC.
For physical time reversal we use a restricted SCF reference.}

The band and reference operation lists are matched bijectively by
their fractional rotations, antiunitary flags and translations modulo
the input lattice, not by their numerical list indices. If the
reference representative is $g'=\{I|L_g\}g$, its character changes by
\begin{equation}
 p_g=\exp(-2\pi\ii\bk\cdot L_g),\qquad
 \chi'(g')=p_g\chi(g).
\end{equation}
The corresponding factor transformation must also agree,
\begin{equation}
 \omega'(g,h)=\frac{p_g\,{}^{a_g}p_h}{p_{gh}}\,\omega(g,h),
\end{equation}
with conjugation when $g$ is antiunitary. After this exact convention
conversion, characters are decomposed into the reference row basis.
Reordered local irrep labels do not affect the result. Different band
ranks, missing operations or inconsistent factors are rejected rather
than repaired by fitted gauges.

\tdk{Each column identifies a site and a local representation, so a
solution specifies the multiplicity of each atomic contribution.
If the search for a nonnegative solution reaches its limit, the
result remains unresolved. The directed connections used to test
compatibility also define the joint lattice in
Eq.~\eqref{eq:graph-quotient}.}

\subsection{Band representations and limits of indicators}
EBRs provide the indecomposable
building blocks of atomic band representations. Restricting them to
little groups yields a vector of irrep multiplicities. Compatibility
relations constrain the vectors that can connect along high-symmetry
lines. A candidate symmetry vector $n$ can be compared with an integer
matrix of EBR signatures,
\begin{equation}
 E q=n .
 \label{eq:ebr-system}
\end{equation}
Integer solvability, nonnegative solvability, and compatibility
constraints are different questions. A symmetry indicator is a
quotient of compatible representation data by atomic data. It can
miss topology invisible to those symmetry eigenvalues
\cite{Bradlyn2017,Po2017}.
An atomic-compatible signature is not proof of a trivial Bloch bundle.
A signed-only decomposition is not, without additional information,
a complete diagnosis of fragile topology.

\tdk{For inversion we use analytic signatures and named indicators.
For a general space group we compare the calculated representations
with those induced from the specified sites. Agreement of characters
alone need not identify a unique site representation.}

\newpage
\section{Parameter-space topology and phasons}
\label{sec:phasons}
\tdk{We extend the overlap construction to closed two- and four-parameter
families that can combine periodic atomic displacements (phasons)
with reciprocal coordinates. The overlap between two geometries is}
\tdkprev{$M_{ab}=C_{\rm sel}^\dagger(a)O_{ab}C_{\rm sel}(b)$ for the selected
band group at parameter points $a$ and $b$. For the occupied bands,
$C_{\rm sel}=C_{\rm occ}$.} Here $O_{ab}$ includes the Gaussian
centers of both geometries, periodic images, and Bloch and boundary-sewing
phases. Polar-unitary links give $C_1$ from determinant plaquette
phases~\cite{Fukui2005} and a four-parameter $C_2$ estimate from full
non-Abelian plaquette logarithms~\cite{MocholGrzelak2019}. Here $C_2$
denotes the second Chern character pairing, not generally the second
Chern class. \tdk{We keep the cell fixed and identify physically equivalent endpoints
explicitly (Supplementary Material, Sec.~S3).}

For a discrete parameter family, let $Q_\mu(x)$ denote the polar link
from $x$ to $x+\hat\mu$. An oriented plaquette is
\begin{equation}
 P_{\mu\nu}(x)=Q_\mu(x)Q_\nu(x+\hat\mu)
 Q_\mu^\dagger(x+\hat\nu)Q_\nu^\dagger(x).
\end{equation}
With the implemented directed-overlap convention,
$C_1^{\mathrm{mesh}}=-(2\pi)^{-1}\sum_x\arg\det P_{12}(x)$.
For four parameters write $F_{\mu\nu}(x)=\log P_{\mu\nu}(x)$
using the principal matrix logarithm. The non-Abelian estimator is
\begin{equation}
 C_2^{\mathrm{mesh}}=-\frac{1}{4\pi^2}\sum_x
 \Re\Tr\!\left[F_{12}F_{34}-F_{13}F_{24}+F_{14}F_{23}\right](x).
 \label{eq:phason-c2}
\end{equation}
The logarithms already include the discrete plaquette area.
Mesh refinement, physical endpoint identifications, and a fixed isolated
rank are essential. Coefficient arrays from different geometries
cannot be contracted without cross-geometry AO overlaps.
The numerical value is retained before rounding, and a sampled gap
does not certify isolation between sampled geometries. \tdkprev{For a gapped local Hamiltonian in four spatial dimensions,
the even spectral localizer offers an alternative. Under the
finite-volume bounds of Ref.~\cite{LoringSchulzBaldes2020}, a single
half-signature gives the second Chern pairing without constructing
occupied frames throughout the Brillouin zone. For a family that
includes structural parameters, this shortcut requires a suitable
four-dimensional operator representation. A list of snapshots alone
does not supply one.}

\section{Spectral localizers in finite and periodic systems}
\label{sec:localizer}
\subsection{Energy-position tuples and Clifford structure}
A spectral localizer combines operators associated with several
observables into one self-adjoint matrix. For two positions and a
Hamiltonian, Pauli matrices provide a Clifford representation.
\tdkprev{A hat denotes an operator $\widehat A$ on the physical Hilbert space.
A tilde denotes its matrix $\widetilde A=S^{-1/2}AS^{-1/2}$ in the
orthonormalized AO basis, where $A=\Phi^\dagger\widehat A\Phi$.
Following Refs.~\cite{CSB,Doll2025}, we define the localizer at
energy $E$ and position $(x,y)$ by
\begin{equation}
 \widetilde L=
 (EI-\widetilde H)\otimes\sigma_z+
 \kappa(\widetilde X-xI)\otimes\sigma_x+
 \kappa(\widetilde Y-yI)\otimes\sigma_y .
 \label{eq:clifford-localizer}
\end{equation}}
The parameter $\kappa>0$ has units of energy/length.
It balances energy and position resolution rather than correcting
the Hamiltonian. The connection between a localizer signature and
an even index pairing holds under appropriate locality, gap, and
finite-volume bounds \cite{LoringSchulzBaldes2020}.
\tdkprev{For odd index pairings, the corresponding construction relates
the signature to winding numbers~\cite{LoringSchulzBaldes2017}.}
Those hypotheses remain relevant when interpreting a finite Gaussian model.

\tdkprev{Placing the auxiliary index first and returning to the original
AO basis gives the localizer $L$ and its metric $B$
\begin{equation}
 L=
 \begin{pmatrix}
 ES-H & \kappa[(X-xS)-\ii(Y-yS)]\\
 \kappa[(X-xS)+\ii(Y-yS)] & H-ES
 \end{pmatrix},\qquad
 B=\begin{pmatrix}S&0\\0&S\end{pmatrix}.
 \label{eq:covariant-localizer}
\end{equation}
In this ordering, the orthonormalized localizer in
Eq.~\eqref{eq:clifford-localizer} is $B^{-1/2}LB^{-1/2}$.
\CPtwoK{} assembles $L$ in this ordering.}
For SOC, $H$ and $S$ here denote the physical spinor matrices.
Auxiliary doubling is separate from spin, so the localizer dimension
is four times the scalar AO count. All AO directions are retained.
There is no hidden occupied-space projection or automatic removal
of nearly dependent basis functions.

\subsection{Index, metric gap, and stability}
Class A denotes systems without an imposed antiunitary symmetry.
For a nonsingular localizer in this class, define
\begin{equation}
 \nu_A=\frac12\Sig(L)=\frac12(n_+-n_-),\qquad
 \mu=\min_j|\lambda_j|,\quad Lv_j=\lambda_j Bv_j .
 \label{eq:index-gap}
\end{equation}
Here $n_+$ and $n_-$ count positive and negative eigenvalues,
$\Sig$ denotes their difference, and $\|\cdot\|$ below is the
operator norm in the orthonormalized space.
Signature is invariant under nonsingular congruence, whereas ordinary
eigenvalues \tdkprev{of an AO matrix} are not.
Inertia can therefore be evaluated directly from $L$, but the
protection gap must retain $B$. Equivalently, $\mu$ is the smallest
absolute eigenvalue of $B^{-1/2}LB^{-1/2}$. This identity does not
require forming that dense matrix.

\tdkprev{The three notions of a gap refer to different operators or properties.
A spectral gap is an interval disjoint from the spectrum of the
Hamiltonian. A mobility gap permits localized states in that interval
but excludes bulk transport by extended states. The localizer gap
$\mu$ instead measures the distance of the orthonormalized localizer
from singularity at the chosen position, energy and scale. It can
therefore resolve spatial variations even when a bulk band
classification is unavailable~\cite{LSS,Dixon2023}. A positive $\mu$
alone does not establish a mobility gap.}

At fixed metric, the index cannot change under a perturbation satisfying
\begin{equation}
 \|B^{-1/2}\delta L B^{-1/2}\|<\mu .
 \label{eq:localizer-stability}
\end{equation}
This finite-matrix statement gives local protection an operational
meaning. If the metric changes, the corresponding orthonormalized
problems must be compared, including the effect of $\delta B$.
An unresolved near-zero gap yields an \emph{unresolved} index,
not evidence for trivial topology.

Moving the query and coordinate operators together, shifting the
Hamiltonian and query energy together, or changing AO basis must
leave the generalized gap unchanged. Reversing the oriented plane
reverses the class A sign. Model comparisons establish the sign
convention before applying it to a material.

\tdkprev{Equation~\eqref{eq:localizer-stability} establishes stability of
the index. The even index theorem identifies its value in the bulk.
Let $E$ lie in a spectral gap of a spatially homogeneous
two-dimensional Hamiltonian $\widehat H$ and let
$\widehat P_E=\mathbf 1_{(-\infty,E)}(\widehat H)$ be its Fermi
projection. Under the locality assumptions of
Loring and Schulz-Baldes~\cite{LoringSchulzBaldes2020}, choosing
$\kappa>0$ sufficiently small and then the radius of the finite
restriction sufficiently large gives
\[
 \mu>0,\qquad
 \nu_A=\tfrac12\Sig(L)=\operatorname{Ch}(\widehat P_E).
\]
The orientation is that of Eq.~\eqref{eq:nc-chern}.}

\tdkprev{A positive lower bound on $\mu$ can also hold without a global
spectral gap. Cerjan and Schulz-Baldes~\cite{CSB} require a local gap,
meaning that $(\widehat H-EI)^2$ is bounded below by a positive constant
on states supported in a neighborhood of the probe. Under their bounds
on the neighborhood size, $\kappa$ and the position commutators,
a nonzero $\nu_A$ then detects nontrivial local topology. It need not
represent a global Chern number. Figure~\ref{fig:bi-map} illustrates the
spatial variation of $\mu$ in a time-reversal-invariant Bi flake, where
the corresponding local invariant is the $\mathbb Z_2$ index discussed below.}

\subsection{Inertia and gap require different calculations}
A pivoted Hermitian factorization has the form
\begin{equation}
 P^\dagger LP=\mathcal L D\mathcal L^\dagger .
 \label{eq:ldl}
\end{equation}
Here $P$ is a pivot permutation, $\mathcal L$ is unit lower triangular and $D$ contains
$1\times1$ and $2\times2$ blocks.
Sylvester's law transfers the inertia from $L$ to $D$.
For a Hermitian block,
\[
 D_b=\begin{pmatrix}a&b\\\overline b&d\end{pmatrix},\qquad
 \lambda_\pm=\frac{a+d}{2}
 \pm\sqrt{\left(\frac{a-d}{2}\right)^2+|b|^2}.
\]
Stable evaluation must retain scaling and both signs.
A zero-diagonal block with $b\ne0$ has one positive and one negative
direction. Counting its diagonal entries is wrong.
The dense reference uses \texttt{ZHETRF} from the Linear Algebra
Package (LAPACK), with \texttt{DSYTRF} for exactly real
matrices \cite{LapackLDL}. A small imaginary part is
not discarded to select real arithmetic.

Pivot magnitudes are not generalized gaps. For $\sigma>0$,
shifted inertia counts satisfy, away from singular endpoints,
\begin{equation}
 \begin{split}
 n_-(L-\sigma B)-n_-(L)&=\#\{j:0<\lambda_j<\sigma\},\\
 n_-(L)-n_-(L+\sigma B)&=\#\{j:-\sigma<\lambda_j<0\}.
 \end{split}
 \label{eq:gap-inertia}
\end{equation}
These counts bracket the nearest positive or negative generalized
eigenvalue. Factorization failure or an ambiguous endpoint must not
be treated as a successful certificate. The reported bounds are
finite-precision numerical brackets, not interval-arithmetic guarantees.

\subsection{Pfaffian orientation and physical time reversal}
For a real skew-symmetric matrix $A$ of even order,
$\det A=\Pf(A)^2$: the determinant loses the Pfaffian sign.
Moreover, $\Pf(P^TAP)=\det(P)\Pf(A)$.
An odd simultaneous row/column permutation reverses that sign
without changing the determinant.
Ordinary inertia cannot replace a skew factorization with explicit
permutation bookkeeping.

For spinful time reversal with $\Theta^2=-1$, defining class AII,
the localizer has
a real skew representation \cite{DollSchulzBaldes2021,Wong2026}.
\tdkprev{In auxiliary/spin/AO ordering, let $\mathcal J=J_{\mathrm{aux}}\otimes J$
and $Q=(I-\ii\mathcal J)/\sqrt2$, where}
$J_{\mathrm{aux}}=\left(\begin{smallmatrix}0&1\\-1&0\end{smallmatrix}\right)$
acts on the auxiliary index and $J$ on physical spin and AOs.
\tdkprev{The symmetry relations imply that}
\begin{equation}
 \tdkprev{A=\ii Q^\dagger L Q}
 \label{eq:aii-skew}
\end{equation}
is real and skew-symmetric. Both properties are checked numerically,
with residuals small relative to the independently resolved metric
gap. An arbitrary complex AO basis change also transforms time
reversal. Keeping $J$ fixed would generally be inconsistent.

Let $A_0$ be the corresponding transform of
\tdkprev{the atomic reference $L_0=\operatorname{diag}(-S,S)$.} \tdkprev{We label the class-AII local index $\nu_d$ by the spatial
dimension $d$. In two dimensions the reference fixes the orientation
through
\begin{equation}
 (-1)^{\nu_2}=\operatorname{sgn}\Pf(A)\,\operatorname{sgn}\Pf(A_0).
 \label{eq:pfaffian-index}
\end{equation}
We use the same ordering for both Pfaffians and accumulate only
their signs. For a homogeneous, local, spectrally gapped bulk,
$\nu_2$ gives the Kane--Mele index for sufficiently small $\kappa$
and sufficiently large volume~\cite{DollSchulzBaldes2021}.
In an inhomogeneous system with spinful time-reversal symmetry,
$\nu_2$ defines a local $\mathbb Z_2$ marker wherever the localizer
gap is open~\cite{CSB}. It does not require inversion symmetry.}

The native sparse skew factorization implements a separate numerical
task from symmetric inertia. It retains a distributed Schur complement
and oriented $2\times2$ pivots, accumulating the pivot signs and the
parity of their permutations. The transformation in
Eq.~\eqref{eq:aii-skew} is assembled by distributed addition of
coordinate entries rather than by gathering a dense matrix.
Independent right-hand sides test the retained factors against the
assembled matrix. The discarded symmetric and imaginary parts are
bounded relative to the independently resolved metric gap before
an index is accepted.
The motivating photonic and aperiodic examples
\cite{Dixon2023,Wong2026} provide methodological context, not
first-principles material validation for the CP2K implementation.

\subsection{Finite three-dimensional class AII}
For three Cartesian positions, the finite AII construction uses
a real determinant rather than the two-dimensional Pfaffian
\cite{DollSchulzBaldes2021,Loring2015}. In auxiliary-index-first ordering, define
\begin{equation}
 \begin{split}
 A_3&=I_2\otimes(H-ES)
       -\ii\kappa\sum_{j=1}^{3}\sigma_j\otimes(X_j-x_jS),\\
 B_3&=I_2\otimes S,\qquad
 L_3=\begin{pmatrix}0&A_3\\A_3^\dagger&0\end{pmatrix},\qquad
 \mathcal B_3=\operatorname{diag}(B_3,B_3).
 \end{split}
 \label{eq:finite-three-dimensional-localizer}
\end{equation}
Here $X_j$ are \tdkprev{the AO matrices of the Cartesian positions}, $x_j$ are the
query coordinates, and the Pauli matrices $\sigma_j$ act only
in the auxiliary space. The physical-spin Hamiltonian, metric
and all three positions must obey the fixed fermionic
time-reversal representation. \tdkprev{With $\mathcal J$ and $Q$ as in Eq.~\eqref{eq:aii-skew}, the chiral block}
$R_3=Q^\dagger A_3Q$ is real but need not be symmetric.
For a resolved gap, the local index is
\begin{equation}
 \nu_3=\frac{1-\operatorname{sgn}\det R_3}{2},\qquad
 \mu_3=\min_\ell|\lambda_\ell|,\qquad
 L_3v_\ell=\lambda_\ell\mathcal B_3v_\ell .
 \label{eq:finite-three-dimensional-index}
\end{equation}
Equivalently, $\mu_3$ is the smallest singular value of
$B_3^{-1/2}A_3B_3^{-1/2}$. Nonsingular AO congruences
multiply the determinant by a positive factor and preserve
the metric gap. A basis change must also preserve or
\tdkprev{transform the time-reversal representation consistently.}

The dense implementation accumulates triangular-pivot and
permutation signs without forming a determinant product.
The factor reconstruction residual and a rounding allowance
are compared with the independently calculated metric gap.
If excessive pivot growth prevents acceptance of the triangular
factorization, a Householder factorization supplies orthogonal
and upper triangular factors instead. The determinant sign
includes every nonidentity reflection. The discarded imaginary
part of $R_3$ is included in the perturbation budget, and an
unresolved calculation returns no topological label.

The Hermitian pencil has order eight times the scalar AO count.
Its current solver is a dense reference, including
GPW/GAPW and post-SCF GTH SOC. The periodic extension is given
below, while a sparse three-dimensional solver is not provided.
This strong local index is
not a collection of weak or two-dimensional slice indices.
Agreement with a bulk invariant requires separate volume,
basis and scale convergence. The supplementary material
includes an explicit finite-box counterexample to automatic
identification with the bulk parity.

\subsection{Periodic positions and the torus construction}
A Cartesian coordinate truncated to a primitive cell is discontinuous
at the periodic seam. Using it in the open-boundary localizer is not
a periodic formulation. \tdkprev{In two dimensions we instead use analytic
periodic functions~\cite{Doll2025}.}
\tdkprev{Let $\bG_j$ be the reciprocal vectors of the analysis torus and
$\alpha_j=\bG_j\cdot(\br-\br_0)$ the phases relative to the probe
$\br_0$. The AO matrices of cosine and sine have entries
\begin{equation}
 (\mathsf C_j)_{\mu\nu}=\langle\phi_\mu|\cos\alpha_j|\phi_\nu\rangle,\qquad
 (\mathsf T_j)_{\mu\nu}=\langle\phi_\mu|\sin\alpha_j|\phi_\nu\rangle .
\end{equation}}
\tdkprev{With the same orientation as in Eq.~\eqref{eq:covariant-localizer},
the two-dimensional periodic localizer is
\begin{equation}
 L_{\mathrm{per}}=
 \begin{pmatrix}
 ES-H+\eta(2S-\mathsf C_1-\mathsf C_2)&\eta(\mathsf T_1-\ii \mathsf T_2)\\
 \eta(\mathsf T_1+\ii \mathsf T_2)&H-ES-\eta(2S-\mathsf C_1-\mathsf C_2)
 \end{pmatrix}.
 \label{eq:periodic-localizer}
\end{equation}
The metric remains $B=\operatorname{diag}(S,S)$. The positive energy
scale $\eta$ multiplies the dimensionless periodic construction of
Doll, Loring and Schulz-Baldes~\cite{Doll2025}. For a gapped periodic
finite-range lattice Hamiltonian, their Theorem~3 gives
$\tfrac12\Sig(L_{\mathrm{per}})=\operatorname{Ch}(\widehat P_E)$
when the torus size and $\eta$ satisfy the joint bounds of the theorem.}
The specific form of Eq.~\eqref{eq:periodic-localizer} relative to Eq.~\eqref{eq:clifford-localizer} can be understood by considering the effects of the sine and cosine terms. Near the probe position, the sine terms recover the linear coordinate dependence of the finite-system localizer, whereas the cosine correction is quadratic in the displacement. Away from the probe, the cosine correction acts as a position-dependent mass term that suppresses spurious contributions associated with additional zeros of the periodic sine coordinates. The periodic construction thus retains the local structure of the conventional spectral localizer without introducing a discontinuity at the boundary of the analysis torus.

The trigonometric operators are integrated directly, not evaluated
as matrix functions of finite projected Cartesian positions.
Projection need not preserve either exact unitarity of exponentials
or their commutativity. \tdkprev{Two steps connect the finite calculation to a continuum invariant.
First, if the embedded AO and continuum Fermi projections belong to
the same local algebra and differ in norm by less than one, their
Chern pairings agree. Second, the finite torus must recover the AO
pairing. This follows under the hypotheses of Ref.~\cite{Doll2025}
or by a gap-preserving deformation of the localizer to one covered
by that result. Accuracy of the Riesz projection alone does not
control the torus size, the scale $\eta$ or the localizer gap.}

Explicit analysis k-points describe the enlarged torus through its
complete mesh. Periodic exponentials shift between mesh sectors,
so their cross-k links must be retained.
A symmetry-reduced SCF can supply the potential, but scalar SCF
weights cannot replace the full torus operator.
\tdkprev{For three periodic directions, the corresponding chiral block is
\begin{equation}
 A_{3,\mathrm{per}}=I_2\otimes\left[H-ES-\eta\left(3S-\sum_{j=1}^3\mathsf C_j\right)\right]
 -\ii\eta\sum_{j=1}^3\sigma_j\otimes\mathsf T_j .
 \label{eq:periodic-three-dimensional-localizer}
\end{equation}
Here $\mathsf C_j$ and $\mathsf T_j$ use the same probe origin,} and $\eta>0$ has energy units. Replacing $A_3$ by
$A_{3,\mathrm{per}}$ in Eqs.~\eqref{eq:finite-three-dimensional-localizer}
and \eqref{eq:finite-three-dimensional-index} gives the Hermitian
metric pencil, real determinant sign and gap. In this orientation
the chiral block is an energy-scaled adjoint of the odd-dimensional
periodic construction of Ref.~\cite{Doll2025}. Taking the adjoint
preserves the sign of its real determinant.
The native three-dimensional path uses all three torus directions
with fully periodic cell and Poisson boundaries, fermionic time
reversal and the dense AII solver. Its finite-AO validation includes
skew cells, origin periodicity and GPW/GAPW comparisons. It is not
a sparse implementation or a bulk-convergence certificate.

Spectral flattening provides a separate way to examine the large
bandwidth-to-gap ratio of a DFT Hamiltonian. For positive $S$ and
$E$ in a resolved electronic gap, define
\begin{equation}
 \begin{aligned}
 F_E&=\Delta S\,\operatorname{sign}\!\left[S^{-1}(H-ES)\right]\\
 &=\Delta S^{1/2}\operatorname{sign}\!\left[S^{-1/2}(H-ES)S^{-1/2}\right]S^{1/2},
 \qquad \Delta>0 .
 \end{aligned}
 \label{eq:covariant-flattening}
\end{equation}
\tdkprev{This Hermitian AO matrix} retains the occupied projector
and replaces generalized band energies by $\pm\Delta$.
\tdkprev{In both two-dimensional localizers, the upper diagonal block
then contains $-F_E$ in place of $ES-H$.}
The dispersion-reduction argument for periodic localizers motivates
this control \cite{Doll2025}. It does not equate a flattened
finite-volume localizer with the original one: the localizer gap
can close during flattening even when the electronic gap stays open.
An exact sign is also generally longer ranged than $H$.
Consequently, the material tests in the supplementary material
are distinguished from a proof of the finite-range theorem's
hypotheses and from the native unflattened calculation.

\tdk{For finite systems we evaluate Eq.~\eqref{eq:covariant-flattening}
by distributed metric inversion and matrix-sign iterations with the
Distributed Block Compressed Sparse Row (DBCSR) library. We first
verify that the metric is positive definite and that $E$ lies in a
resolved electronic gap, using dense diagonalization or shifted
inertia counts. This electronic gap is distinct from the localizer
gap. At fixed $E$ we reuse the flattened Hamiltonian as the probe
moves or its scale changes. Neither the SCF Hamiltonian nor the
coordinate matrices change.}

For a translation-invariant periodic AO torus, the same sign can
instead be evaluated in complete primitive Bloch blocks.
\tdk{After verifying translation covariance of the Hamiltonian and metric,
we distribute the complete Bloch eigensystems over MPI ranks and form} $F_E(k)=\Delta S(k)C(k)\operatorname{sign}(\epsilon_k-E)
C(k)^\dagger S(k)$. \tdk{The metric bounds and electronic gap refer to the
union of the sampled spectra. Fourier transformation then gives a
single flattened Hamiltonian for the entire torus. This construction
retains all bands and avoids diagonalizing the full torus Hamiltonian.}

\subsection{Connection to the quadratic pseudospectrum}
For Hermitian operators $A_j$ and anticommuting Hermitian Clifford
matrices $\gamma_j$, squaring $L=\sum_jA_j\otimes\gamma_j$ gives
\begin{equation}
 L^2=\left(\sum_j A_j^2\right)\otimes I+
 \sum_{j<l}[A_j,A_l]\otimes\gamma_j\gamma_l .
 \label{eq:clifford-square}
\end{equation}
\tdkprev{For the same observables and weights, both approaches probe
localization in energy and position. The quadratic problem minimizes
the expectation of $\sum_j A_j^2$ over normalized physical states
and gives the energy and position residuals separately. Near-zero
modes of the spectral localizer probe both terms. The two gaps
coincide for commuting observables, whereas the commutator term can
shift the minimum when the observables do not commute.} In an AO
basis each projected product must include the metric or be evaluated
after orthonormalization.

\section{Quadratic pseudospectrum and localized approximate states}
\label{sec:quadratic}
The quadratic pseudospectrum asks for a normalized state that minimizes
the combined residual of incompatible observables \cite{Cerjan2023}.
For a query $(E,\bm x)$, set $A_0=H-ES$, $A_j=X_j-x_jS$,
$w_0=1$, and $w_j=\kappa$ for $j=1,2,3$. The AO problem is
\begin{equation}
 Qc=\lambda Sc,\qquad
 Q=\sum_{j=0}^3 w_j^2 A_j^\dagger S^{-1}A_j,\qquad c^\dagger Sc=1 .
 \label{eq:quadratic}
\end{equation}
The smallest eigenvalue defines the quadratic gap
$\sqrt{\lambda_{\min}}$, with units of energy.
Its eigenvector is a joint approximate state, and several low
eigenpairs can describe a localized subspace.
The separated residuals are
\begin{equation}
 \begin{split}
 \delta E^2&=(A_0c)^\dagger S^{-1}(A_0c),\\
 \delta x_j^2&=(A_jc)^\dagger S^{-1}(A_jc),\\
 \lambda&=\delta E^2+\kappa^2\sum_j\delta x_j^2 .
 \end{split}
 \label{eq:quadratic-residuals}
\end{equation}
Expectations $c^\dagger Hc$ and $c^\dagger X_jc$ distinguish bias from
spread around the query. These states need not be eigenstates of $H$.
Within degenerate minimizing spaces, projectors or subspace observables
must be compared instead of individual coefficients.

\tdkprev{The matrix $Q$ in Eq.~\eqref{eq:quadratic} is positive semidefinite.
Under the basis change in Eq.~\eqref{eq:basis-change} it transforms as
$Q'=T^\dagger QT$, leaving the generalized eigenvalues unchanged.
The factors of $S^{-1}$ in $Q$ are essential for this property.}
The position residual concerns the projected position.
$X_jS^{-1}X_j$ is not an independently integrated continuum
$\langle r_j^2\rangle$. Small bases can underestimate continuum
localization errors even when the eigenproblem is solved accurately.

The dense reference uses a complete orthonormalized space.
The iterative path applies $Q$ without forming it: multiply by
$A_j$, solve with $S$, multiply by $A_j^\dagger$, and accumulate.
This avoids fill-in from explicitly squaring sparse matrices.
A complex block Rayleigh--Ritz iteration, double metric
reorthogonalization, and thick restarts address clustered low states.
The residual
\[
 \|Qc-\lambda Sc\|_{S^{-1}}
 \leq\epsilon_{\mathrm{eig}}\max(1,|\lambda|)
\]
checks an eigenpair in atomic units, where
$\|u\|_{S^{-1}}=(u^\dagger S^{-1}u)^{1/2}$ and
$\epsilon_{\mathrm{eig}}$ is the requested residual tolerance.
It does not independently prove
that no lower state was missed.

\tdk{We factor $S$ once and reuse the factors at every iteration. The
trial vectors are not fully distributed. For isolated GPW and GAPW
systems, including those with post-SCF GTH SOC, the quadratic gap
measures joint localization rather than a topological index.}

\tdkprev{A single attractive site in a nearest-neighbor chain illustrates
this joint localization (Fig.~S1).} At the energy of its bound state the
quadratic gap at the defect is about eight times smaller than in
the pristine chain. The minimizing state has squared overlap 0.9995
with the analytic bound state. Its shorter tails reflect the position
penalty in Eq.~\eqref{eq:quadratic}.

\subsection{Periodic joint localization on an AO torus}
The periodic formulation replaces the unbounded position by paired
trigonometric coordinates on a Born--von Karman torus. \tdkprev{Let $h$ contain the direct-lattice vectors as columns.
For a $\Gamma$-centered $N_1\times N_2\times N_3$ mesh the torus
reciprocal vectors and length scales for periodic directions $j$ are
\begin{equation}
 \bG_j=\frac{2\pi}{N_j}(h^{-1})_{j,:},\qquad r_j=|\bG_j|^{-1}.
 \label{eq:quadratic-torus}
\end{equation}
We evaluate the cosine and sine matrices $\mathsf C_j$ and $\mathsf T_j$
of the periodic localizer with the probe at the origin. For a query
at $\br_0$, the two residual operators are
$\mathsf C_j-\cos(\bG_j\cdot\br_0)S$ and
$\mathsf T_j-\sin(\bG_j\cdot\br_0)S$. Denote their dimensionless
residual norms by $\delta\mathsf C_j$ and $\delta\mathsf T_j$.
Weighting both operators by $\kappa r_j$ in Eq.~\eqref{eq:quadratic} gives
\begin{equation}
 \lambda=\delta E^2+\kappa^2\sum_{j\ \mathrm{periodic}}\delta\ell_j^2,
 \qquad \delta\ell_j=r_j\sqrt{(\delta\mathsf C_j)^2+(\delta\mathsf T_j)^2}.
 \label{eq:quadratic-chord}
\end{equation}}
The length-valued chord residual is invariant under shifting the
query by a torus lattice vector. For skew cells this is a specified
reciprocal-coordinate metric, not an isotropic Cartesian variance.
Changing the primitive-lattice basis can change that metric.
\tdkprev{In a finite basis the coefficient map $S^{-1}(\mathsf C_j+\ii\mathsf T_j)$
need not be unitary in the $S$ metric. We use the projected matrices
without polar unitarization.}

\tdk{We construct the complete AO torus at the frozen SCF potential,
even when symmetry reduces the SCF mesh. Only periodic directions
enter the position residual. For He, a primitive-cell mesh and an
independently converged $\Gamma$-point supercell give quadratic gaps
that agree within $10^{-9}$ hartree (Supplementary Material, Sec.~S8).}

\subsection{\texorpdfstring{\tdk{Joint energy and translation residuals}}{Joint energy and translation residuals}}
Joint Hamiltonian/translation residuals provide a route to
momentum-resolved approximate states \cite{Bairnsfather2026}.
\tdkprev{For the AO matrix $T$ of a translation by $\mathbf a$ and the query
$z=\exp(\ii\bk\cdot\mathbf a)$, the generalized eigenproblem
$Q_{E,z}c=\lambda Sc$ uses
\begin{equation}
 Q_{E,z}=(H-ES)S^{-1}(H-ES)+\kappa_T^2(T-zS)^\dagger S^{-1}(T-zS),
 \label{eq:quadratic-translation}
\end{equation}
where $\kappa_T$ has units of energy.} \tdk{For $T=C_T+\ii D_T$ with
Hermitian $C_T$ and $D_T$ in an orthonormal basis, the normal product
contains $\ii[C_T,D_T]$. Squaring the two Hermitian residuals separately would omit
this term whenever $T$ is nonnormal.}

\tdk{For a periodic trimerized chain the joint spectrum agrees with the
independent Bloch calculation. On the open chain the truncated shift
is nonnormal, and omitting the commutator changes the spectrum
(Supplementary Material, Sec.~S8).}

\subsection{\texorpdfstring{\tdk{Translation outside the Gaussian basis}}{Translation outside the Gaussian basis}}
For isolated GPW/GAPW systems, analytic Gaussian integration evaluates
$T_{\bm a}=\Phi^\dagger U(\bm a)\Phi$, using
$U(\bm a)\psi(\bm r)=\psi(\bm r+\bm a)$ and shifted ket centers
$\bm R_B-\bm a$. Pairs are screened at their translated separation,
not restricted to the unshifted SCF overlap list. With
$S=\Phi^\dagger\Phi$ and $z_{\bm a}=e^{i\bm k\cdot\bm a}$,
the exact continuum translation normal Gram is
\begin{equation}
 N_{\bm a,z}=(1+|z|^2)S-\overline zT_{\bm a}-zT_{\bm a}^\dagger.
 \label{eq:translation-continuum-gram}
\end{equation}
Replacing the translation term in
Eq.~\eqref{eq:quadratic-translation} by
$\kappa_T^2\sum_{\bm a}N_{\bm a,z_{\bm a}}$ retains the part of
the translated wavefunction outside the AO span. For each normalized
state, the full and projected residuals obey
\begin{equation}
 \delta U_{\bm a}^2=\delta U_{\bm a,\mathrm{AO}}^2+\ell_{\bm a}^2,
 \qquad
 \ell_{\bm a}^2=c^\dagger(S-T_{\bm a}^\dagger S^{-1}T_{\bm a})c\geq0.
 \label{eq:translation-leakage}
\end{equation}
\tdk{The translation residual thus includes the part outside the AO span,
whereas the energy residual still refers to the projected Hamiltonian.
Even an accurate eigensolver cannot recover the missing component of
a projected translation. For a single normalized Gaussian, $\ell_{\bm a}$ reaches 0.87 at the displacement in Table~S12.
Independent calculations with shifted basis functions confirm the
decomposition for He, H$_2$ and Ne.}

\subsection{\texorpdfstring{\tdk{Translation symmetry and band unfolding}}{Translation symmetry and band unfolding}}
The same continuum normal Gram can be evaluated in a periodized
Gaussian basis on a Born--von--Karman torus. The analysis mesh
specifies all real-cell copies. Image-resolved Hamiltonians and
overlaps are lifted at the converged SCF potential. Translations
are evaluated by summing displaced Gaussian overlaps over torus
images, with reciprocal-plane bounds that also cover skew cells.
SCF symmetry reduction does not reduce this property space.
For an exact lattice translation represented by a cyclic AO
permutation $P$, $T=SP$ and the leakage in
Eq.~\eqref{eq:translation-leakage} vanishes. Arbitrary translations
generally leave the finite AO span and retain nonzero leakage.

\tdk{In a three-cell torus of crystalline silicon, the Hamiltonian and a
primitive translation share eigenstates. The Bloch energies and
translation phases therefore determine the joint spectrum directly.
Displacing one atom by $0.1$~\AA{} breaks this symmetry. We verify the resulting nonzero translation leakage
using independent overlaps with shifted Gaussian functions.}

The same Gaussian translation integrals also give unfolded spectral
weights by translation projection~\cite{Allen2013}. For the three-cell
example, the continuum translation $U$
satisfies $U^3=I$. Its three Fourier projectors have AO matrices
\begin{equation}
 W_q=\tfrac13\big(S+e^{-2\pi\ii q}T+e^{2\pi\ii q}T^\dagger\big),
 \qquad q=0,\pm\tfrac13 .
 \label{eq:unfolding-three}
\end{equation}
Here $q$ is the reduced momentum along the translation. We use
$U^2=U^\dagger$ before projection because $TS^{-1}T$ need not
represent $U^2$. The weight $c_n^\dagger W_q c_n$ of a normalized
supercell state is nonnegative, and the three weights sum to one.
\tdk{In pristine silicon, a fourfold level below the valence edge has no
weight at $q=0$. Displacing the atom splits this level and transfers
up to $4.1\%$ of the weight of an individual state to that sector
(Fig.~S2). The weights resolve a given energy eigenspace by momentum.
The quadratic gap instead measures how closely a state can satisfy
both a prescribed energy and a translation phase.}

\section{Numerical implementation and validation}
\label{sec:validation}
\subsection{Distributed assembly and factorization}
\tdk{We assemble the localizer from the AO Hamiltonian, overlap and
position matrices, including GTH SOC where specified. DBCSR distributes
the union of their sparsity patterns without dropping entries~\cite{Borstnik2014}.
We use dense LAPACK calculations as a reference. A complex Hermitian
matrix $A$ has the real symmetric representation}
\begin{equation}
 \mathcal R(A)=
 \begin{pmatrix}\Re A&-\Im A\\\Im A&\Re A\end{pmatrix}.
\end{equation}
\tdk{This representation doubles each eigenvalue multiplicity, so we
halve the inertia counts. We check positive definiteness of the
metric separately.}

\tdk{For sparse symmetric pencils we choose the block size and ordering
by estimating fill and update costs in natural and minimum-degree
order. The Schur complement is distributed over DBCSR blocks.
Shifts that preserve the sparsity pattern share a symbolic analysis,
but each numerical factorization selects its own pivots. With
symmetric pivoting~\cite{BunchParlett1971},}
\begin{equation}
 \Pi A\Pi^T=LDL^T,\qquad
 n_-(A)=\sum_\ell n_-(D_\ell),
\end{equation}
where $\Pi$ is a permutation matrix, $L$ is unit lower triangular and
$D_\ell$ is a $1\times1$ or $2\times2$ diagonal block. Both eigenvalues
of a coupled block enter the negative inertia $n_-$. If a diagonal
tile cannot supply a stable pivot, the solver can enlarge the pivot
region or revert to a global pivot search. It neither drops fill nor
perturbs pivots. Repeated solves with the same overlap metric reuse
the numerical factors. An unresolved factorization at zero shift
precludes an index, and an ambiguous trial shift cannot establish
a spectral crossing.

\tdk{In class AII, inertia counts at opposite shifts bound the localizer
gap but do not determine the index. For the two-dimensional index
we factor the real skew-symmetric matrix using oriented $2\times2$
pivots and track the parity of the permutations. The resulting
Pfaffian sign fixes the index relative to the reference orientation
in Eq.~\eqref{eq:pfaffian-index}.}

\subsection{Independent checks of operators and observables}
\tdk{Comparing solvers on identical matrices isolates numerical error.
Comparing primitive cells and independently converged supercells
also tests the construction of the electronic Hamiltonian. We use
the Perdew--Burke--Ernzerhof (PBE) functional unless stated otherwise.}

\tdkprev{Our previous study~\cite{KpointCompanion2026} demonstrated the
numerical equivalence of full and symmetry-reduced k-point meshes
for silicon and aluminum. Here, we extend this validation to operator
matrix elements, response functions and local topological indices
(Table~\ref{tab:operator-validation}).}
\begin{table}[htbp]
\centering\small
\renewcommand{\arraystretch}{1.15}
\begin{tabular}{p{0.29\linewidth}@{\hspace{1.5em}}p{0.60\linewidth}}
\toprule
\tdk{Observable} & \tdk{Comparison with SOC}\\
\midrule
\tdk{Conductivity in Ne} &
\tdk{A $3\times1\times2$ mesh and a six-cell $\Gamma$ supercell agree
to nine significant figures at a density cutoff of 2000~Ry.}\\
\tdk{Conductivity in diamond} &
\tdk{Reconstruction from three of eight points gives the full tensor
to a relative error below $3\times10^{-11}$.}\\
\tdk{Localizer in Ne} &
\tdk{The primitive mesh and the corresponding $\Gamma$ supercell give
$\nu=0$. Their gaps agree within $4.3\times10^{-10}$ hartree.}\\
\tdk{Quadratic states of Bi$_2$} &
\tdk{Dense and iterative solvers recover the same two Kramers pairs.
All four singular values of the subspace overlap differ from unity
by less than $10^{-10}$.}\\
\bottomrule
\end{tabular}
\caption{\tdk{Independent comparisons of response tensors, local indices and
subspaces. The tensor error is the largest absolute difference divided
by the largest absolute entry of the full tensor.}}
\label{tab:operator-validation}
\end{table}

\tdk{For stanene, \CPtwoK{} and Z2Pack give Wilson eigenvalues within
$8\times10^{-14}$ of each other on identical polar-unitary links.
This comparison isolates the Wilson product from the Gaussian
overlap integrals. The Ne example in Fig.~\ref{fig:topology}(a)
shows why agreement of the index alone is insufficient. Completing
a degenerate scalar multiplet stabilizes the Wilson spectrum even
though the parity remains unchanged (Supplementary Material, Sec.~S14).}

\subsection{Crystalline representations and exact integer analysis}
\tdk{We tested projective characters, antiunitary corepresentations and
band compatibility for all 530 Hall settings of the 230 ordinary
space groups, with and without spin and time reversal. The generated
Wyckoff families agree with independent coordinate tables~\cite{CrystallineEBRData}.
After identifying points in each symmetry star, the ranks and finite
quotient factors agree with the symmetry-indicator tables of
Po and coauthors~\cite{Po2017}. Aligning the Bloch phases and spin
conventions also brings all 8,907 irreps into agreement with the
tabulated characters~\cite{Iraola2022IrRep,IrrepTables310} within
the precision of those tables.}

\tdk{A different question is whether these characters determine the
underlying site representation. Of 5,641 named EBR columns, 378
admit multiple assignments at the specified site. In each case the
unitary characters coincide over the entire invariant reciprocal
tori, not just at the sampled points. Finer sampling of those
characters cannot distinguish the candidates (Supplementary Material,
Sec.~S5).}

\subsection{Periodic stanene and finite bismuth localizers}
\tdk{In stanene, inversion parities and Wilson loops both give $\nu=1$
[Fig.~\ref{fig:topology}(b)]. We use double- and triple-zeta valence
bases with polarization (DZVP and TZVP) from the University of Zurich.
The sampled indirect gaps are 73.7~meV with DZVP at 200~Ry and
76.6~meV with TZVP at 400~Ry. We compare this bulk index with the
two-dimensional local index $\nu_2$, denoted by $\nu$ in the figures.}

\begin{figure}[tbp]
 \centering
 \includegraphics[width=6.68in]{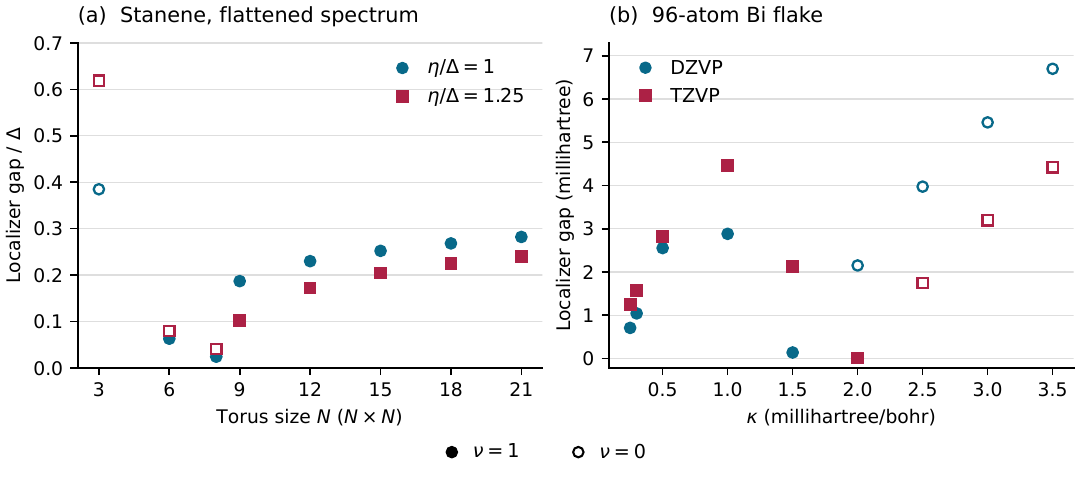}
 \caption{Localizer gaps and indices in two geometries. Filled and
 open symbols denote $\nu=1$ and $\nu=0$, respectively.
 (a) Stanene on an $N\times N$ torus after spectral flattening to
 $\pm\Delta$ with the DZVP basis. The colors distinguish two localizer
 scales. (b) Centroid of the 96-atom Bi flake at the neutral
 midpoint of each basis. The colors distinguish basis sets.}
 \label{fig:localizer-indices}
\end{figure}

\tdk{To vary the bandwidth at fixed occupied projector, we flatten the
complete spinor spectrum to $\pm\Delta$ and keep the Gaussian
coordinate matrices unchanged. The smallest torus in
Fig.~\ref{fig:localizer-indices}(a) has a large localizer gap yet
gives an index different from the bulk value at both scales. At $N=6$ and 8 only the
smaller scale recovers $\nu=1$. On the DZVP tori with
$N=12,15,18$ and 21, every scale tested gives $\nu=1$. The gap still grows
by about 5\% between $N=18$ and 21 at $\eta/\Delta=1$ (Table~S20).
The index has stabilized while the gap still depends on system size.}

\tdk{In a bare 96-atom Bi(111) flake~\cite{Li2021Bismuth}, the boundary
contains 27\% of the atoms but carries about 60\% of the weight of
each frontier pair. The neutral SOC gap increases from 17.9~meV in
DZVP to 21.9~meV in TZVP. At the centroid we put the probe energy
at the midpoint of each gap. The two bases give the same index at
eight of nine scales [Fig.~\ref{fig:localizer-indices}(b)]. At
$\kappa=0.002$ hartree/bohr, DZVP gives zero and TZVP gives one.
An independent reconstruction reproduces both indices at fixed
basis (Table~S32), separating the basis effect from solver error.}

\tdk{For the spatial scan in Fig.~\ref{fig:bi-map} we keep the DZVP
Hamiltonian, probe energy and scale fixed. Along the line through
the centroid, the calibrated Pfaffian sign in
Eq.~\eqref{eq:pfaffian-index} gives $\nu_2=1$ at $|x|=10.2$~\AA{}
and $\nu_2=0$ at $|x|=10.4$~\AA{} on both sides. By continuity,
the localizer gap must close within each interval. The gap map
alone would not locate a change of index.}

\tdk{The opposite pitfall arises when testing stability over a range of
energies, positions and scales. In a 30-atom flake the center and
all corners of one such region have index one, yet an interior
point has index zero. A positive lower bound on the gap throughout
a connected region, rather than agreement at selected points,
establishes constancy of the index (Supplementary Material, Sec.~S10).}

\subsection{\texorpdfstring{\tdk{Computational effort of the localizer calculation}}{Cost of the localizer calculation}}
\tdk{We compared the dense and DBCSR solvers on eight cores for stanene
without spectral flattening (Table~S9). The dense calculation used
one MPI rank with eight threads and DBCSR used eight single-threaded
ranks. Including assembly after SCF, the ratio of dense to DBCSR
wall time rose from 1.05 on the $7\times7$ torus to 1.56 on the
$10\times10$ torus. Both solvers found the same change of index
from one to zero between $N=9$ and 10. The two methods agree on the gaps to within
$10^{-10}$ hartree.}

\section{Implications for materials discovery}
\label{sec:applications}
\tdk{The choice of exchange--correlation functional can change a material's
topological classification. TopoHSE-DB compares TQC results for relaxed
nonmagnetic structures using PBE and the screened hybrid functional of
Heyd, Scuseria and Ernzerhof (2006 parametrization)~\cite{Mirhosseini2026TopoHSE}.}

\tdk{Brocai and coauthors~\cite{Brocai2026Discovery} used a learned
representation to generate crystals and select candidates for
hybrid-functional calculations. Of 1,033 candidates, 629 admitted
an unambiguous classification and 523 of these were topological.
An unresolved classification is not evidence for a trivial phase.}

\tdk{For a
candidate with an isolated group of bands, Wilson loops can probe
topology beyond the symmetry labels. Kubo calculations and localizers
then address how the material conducts and where its topological
character changes near a boundary or defect.}

\section{Conclusions}
\tdk{The nonorthogonal Gaussian basis of \CPtwoK{} provides a common
representation for Kubo transport, band topology and local probes.
Keeping the overlap metric in operator products and spectral problems
allows these calculations to use the same electronic Hamiltonian.}

\tdk{In TQC we use exact integer arithmetic to distinguish three cases.
The symmetry data can admit a nonnegative sum of atomic contributions,
require negative coefficients or admit no integer decomposition at all.
The symmetry-indicator groups agree with
published results for all 230 ordinary space groups. Yet distinct
site representations can have identical characters throughout the
invariant reciprocal tori. In such cases denser sampling cannot
resolve the ambiguity. Wilson loops provide information beyond
these symmetry data.}

\tdk{In stanene, inversion parities and Wilson loops agree on the
nontrivial phase. The periodic localizer recovers this result after
spectral flattening on sufficiently large tori. A large localizer
gap on a smaller torus protects the local index against small
symmetry-preserving perturbations but does not guarantee agreement
with the bulk invariant.}

\tdk{In the bismuth flake the spatial variation of the index is itself
the observable of interest. The Pfaffian changes sign near each edge
along a line through the center, locating two topological boundaries
without changing the Hamiltonian. This distinction between the
stability of a local index and its relation to the bulk is essential
when interpreting finite samples.}

\section*{Supplementary Material}
\tdk{The supplementary material details the models, numerical settings
and independent comparisons. It includes the bismuth and stanene
calculations, defect localization, momentum mixing in silicon and
the Hall response across a topological transition.}

\section*{Acknowledgments}
This work was funded by the Deutsche Forschungsgemeinschaft (German
Research Foundation) under project number 417590517, Collaborative
Research Centre 1415 ``Chemistry of Synthetic Two-Dimensional Materials'' \tdkprev{and under grant SCHU 1358/8-1}.
The authors gratefully acknowledge the computing time made available
to them on the high-performance computer Otus at the NHR Center
Paderborn Center for Parallel Computing (PC$^2$).
This center is jointly supported by the Federal Ministry of Research,
Technology and Space and the state governments participating in the
\href{https://www.nhr-verein.de/en/our-partners}{National High-Performance
Computing (NHR) joint funding program}.
This work was performed in part at the Center for Integrated Nanotechnologies, an Office of Science User Facility operated for the U.S.\ Department of Energy (DOE) Office of Science.
Sandia National Laboratories is a multimission laboratory managed and operated by National Technology \& Engineering Solutions of Sandia, LLC, a wholly owned subsidiary of Honeywell International, Inc., for the U.S.\ DOE's National Nuclear Security Administration under Contract No.\ DE-NA-0003525.
The views expressed in the article do not necessarily represent the views of the U.S.\ DOE or the United States Government.

\subsection*{Use of Artificial Intelligence}
The authors used Terok~\cite{Vyskocil2026Terok} in conjunction with
OpenAI's GPT-6.1 Sol to assist with software development, data analysis,
mathematical exposition, manuscript preparation and consistency checks.
The authors take full responsibility for the scientific content of this work.
    
\section*{Author Declarations}
\subsection*{Conflict of Interest}
The authors have no conflicts to disclose.

\subsection*{\texorpdfstring{\tdkprev{CRediT authorship contribution statement}}%
{CRediT authorship contribution statement}}
\noindent\tdkprev{\textbf{Thomas D. K\"uhne:} Conceptualization, Methodology,
Software, Investigation, Formal analysis, Validation, Visualization,
Resources, Funding acquisition, Project administration, Writing -- original
draft, Writing -- review \& editing.}

\noindent\tdkprev{\textbf{Alexander Cerjan:} Methodology, Software, Validation,
Writing -- review \& editing.}

\noindent\tdkprev{\textbf{Vladislav Efremkin:} Investigation, Formal analysis,
Validation, Data curation, Visualization, Writing -- review \& editing.}

\noindent\tdkprev{\textbf{Hermann Schulz-Baldes:} Methodology, Formal analysis,
Writing -- review \& editing.}

\noindent\tdkprev{\textbf{Emil Prodan:} Conceptualization, Methodology,
Software, Investigation, Formal analysis, Writing -- review \& editing.}

\section*{Data Availability}
The inputs, numerical results, figure data and independent analysis
programs are publicly available in the TopologicalCP2K
repository~\cite{TopologyData}. The repository links each section of
the supplementary material to the corresponding data and source
versions. The \CPtwoK{} implementation is available in the
TopologicalCP2K branch~\cite{TopologySource}.


\begin{thebibliography}{99}
\renewcommand{\bibliography}[1]{}
\setlength{\itemsep}{1pt}
\raggedright

\bibitem{Kuehne2020CP2K}
T. D. K\"uhne, M. Iannuzzi, M. Del Ben, V. V. Rybkin, P. Seewald,
F. Stein, T. Laino, R. Z. Khaliullin, O. Sch\"utt, F. Schiffmann,
D. Golze, J. Wilhelm, S. Chulkov, M. H. Bani-Hashemian, V. Weber,
U. Borstnik, M. Taillefumier, A. S. Jakobovits, A. Lazzaro, H. Pabst,
T. M\"uller, R. Schade, M. Guidon, S. Andermatt, N. Holmberg,
G. K. Schenter, A. Hehn, A. Bussy, F. Belleflamme, G. Tabacchi,
A. Gl\"o{\ss}, M. Lass, I. Bethune, C. J. Mundy, C. Plessl, M. Watkins,
J. VandeVondele, M. Krack and J. Hutter, CP2K: An electronic structure and
molecular dynamics software package -- Quickstep: Efficient and accurate
electronic structure calculations,
\emph{J. Chem. Phys.} \textbf{152}, 194103 (2020),
\href{https://doi.org/10.1063/5.0007045}{doi:10.1063/5.0007045}.

\bibitem{Iannuzzi2026}
M. Iannuzzi et al., The CP2K Program Package Made Simple,
\emph{J. Phys. Chem. B} \textbf{130}, 1237--1310 (2026),
\href{https://doi.org/10.1021/acs.jpcb.5c05851}{doi:10.1021/acs.jpcb.5c05851}.

\bibitem{Lippert1997}
G. Lippert, J. Hutter and M. Parrinello, A hybrid Gaussian and plane wave
density functional scheme, \emph{Mol. Phys.} \textbf{92}, 477--487 (1997),
\href{https://doi.org/10.1080/002689797170220}{doi:10.1080/002689797170220}.

\bibitem{Lippert1999}
G. Lippert, J. Hutter and M. Parrinello, The Gaussian and augmented-plane-wave
density functional method for \emph{ab initio} molecular dynamics simulations,
\emph{Theor. Chem. Acc.} \textbf{103}, 124--140 (1999),
\href{https://doi.org/10.1007/s002140050523}{doi:10.1007/s002140050523}.

\bibitem{Wilhelm2026}
J. Wilhelm et al., CP2K: An electronic structure and molecular dynamics
software package -- Dynamics, Transport, and Spectroscopic Response,
\href{https://arxiv.org/abs/2607.22916}{arXiv:2607.22916} (2026).

\bibitem{KuehneTransport2020}
T. D. K\"uhne, J. Heske, and E. Prodan,
Disordered crystals from first principles. II: Transport coefficients,
\emph{Ann. Phys.} \textbf{421}, 168290 (2020),
\href{https://doi.org/10.1016/j.aop.2020.168290}{doi:10.1016/j.aop.2020.168290}.

\bibitem{Bellissard1994}
J. Bellissard, A. van Elst, and H. Schulz-Baldes,
The noncommutative geometry of the quantum Hall effect,
\emph{J. Math. Phys.} \textbf{35}, 5373--5451 (1994),
\href{https://doi.org/10.1063/1.530758}{doi:10.1063/1.530758}.

\bibitem{SBB}
H. Schulz-Baldes and J. Bellissard, A kinetic theory for quantum transport in aperiodic media, \emph{J. Stat. Phys.} \textbf{91}, 991--1026 (1998),
\href{https://doi.org/10.1023/A:1023084017398}{doi:10.1023/A:1023084017398}.

\bibitem{ProdanSchulzBaldes2016}
E. Prodan and H. Schulz-Baldes,
\emph{Bulk and Boundary Invariants for Complex Topological Insulators:
From K-Theory to Physics} (Springer, Cham, 2016),
\href{https://doi.org/10.1007/978-3-319-29351-6}{doi:10.1007/978-3-319-29351-6}.

\bibitem{KpointCompanion2026}
J. V. Pototschnig, J. Kloppenburg, S. He, C. Zhou, S. Wang,
S. Azadi, H. Mirhosseini, J. Hutter, and T. D. K\"uhne,
Symmetry-reduced k-point sampling and Wannier analysis with localized
Gaussian orbitals, \href{https://arxiv.org/abs/2611.21801}{arXiv:2611.21801} (2026).

\bibitem{Bradlyn2017}
B. Bradlyn et al., Topological quantum chemistry,
\emph{Nature} \textbf{547}, 298--305 (2017).
\href{https://doi.org/10.1038/nature23268}{doi:10.1038/nature23268}.

\bibitem{Po2017}
H. C. Po, A. Vishwanath, and H. Watanabe, Symmetry-based indicators of
band topology in the 230 space groups,
\emph{Nat. Commun.} \textbf{8}, 50 (2017).
\href{https://doi.org/10.1038/s41467-017-00133-2}{doi:10.1038/s41467-017-00133-2}.

\bibitem{Soluyanov2011}
A. A. Soluyanov and D. Vanderbilt, Computing topological invariants without
inversion symmetry, \emph{Phys. Rev. B} \textbf{83}, 235401 (2011).
\href{https://doi.org/10.1103/PhysRevB.83.235401}{doi:10.1103/PhysRevB.83.235401}.

\bibitem{BiancoResta2011}
R. Bianco and R. Resta, Mapping topological order in coordinate space,
\emph{Phys. Rev. B} \textbf{84}, 241106(R) (2011),
\href{https://doi.org/10.1103/PhysRevB.84.241106}{doi:10.1103/PhysRevB.84.241106}.

\bibitem{BauMarrazzo2024}
N. Ba\`u and A. Marrazzo, Local Chern marker for periodic systems,
\emph{Phys. Rev. B} \textbf{109}, 014206 (2024),
\href{https://doi.org/10.1103/PhysRevB.109.014206}{doi:10.1103/PhysRevB.109.014206}.

\bibitem{CSB} A. Cerjan and H. Schulz-Baldes,
Detecting local topology with the spectral localizer,
\emph{ESAIM: Mathematical Modelling and Numerical Analysis} \textbf{60}, 2357--2383 (2026),
\tdkprev{\href{https://doi.org/10.1051/m2an/2026066}{doi:10.1051/m2an/2026066}.}

\bibitem{Doll2025}
N. Doll, T. Loring, and H. Schulz-Baldes,
Topological indices for periodic gapped Hamiltonians and fuzzy tori,
\emph{Math. Phys. Anal. Geom.} \textbf{28}, 13 (2025),
\href{https://doi.org/10.1007/s11040-025-09508-0}{doi:10.1007/s11040-025-09508-0}.

\bibitem{Cerjan2023}
A. Cerjan, T. A. Loring, and F. Vides,
Quadratic pseudospectrum for identifying localized states,
\emph{J. Math. Phys.} \textbf{64}, 023501 (2023),
\href{https://doi.org/10.1063/5.0098336}{doi:10.1063/5.0098336}.

\bibitem{Pizzi2020}
G. Pizzi et al., Wannier90 as a community code: new features and applications,
\emph{J. Phys.: Condens. Matter} \textbf{32}, 165902 (2020).
\href{https://doi.org/10.1088/1361-648X/ab51ff}{doi:10.1088/1361-648X/ab51ff}.

\bibitem{CorneanGardeJensen2021}
\tdkprev{H. Cornean, H. Garde and A. Jensen,
Norm resolvent convergence of discretized Fourier multipliers,
\emph{J. Fourier Anal. Appl.} \textbf{27}, 71 (2021),
\href{https://doi.org/10.1007/s00041-021-09876-5}{doi:10.1007/s00041-021-09876-5}.}

\bibitem{SchulzBaldesWavelets}
\tdkprev{H. Schulz-Baldes, Spectral localizer for unbounded topological
Hamiltonians, \href{https://arxiv.org/abs/2610.34138}{arXiv:2610.34138} (2026).}

\bibitem{Prodan2013}
E. Prodan, Quantum transport in disordered systems under magnetic fields:
A study based on operator algebras,
\emph{Appl. Math. Res. Express} \textbf{2013}, 176--255 (2013),
\href{https://doi.org/10.1093/amrx/abs017}{doi:10.1093/amrx/abs017}.

\bibitem{EsteveParedes2023}
J. J. Esteve-Paredes and J. J. Palacios,
A comprehensive study of the velocity, momentum and position matrix elements
for Bloch states using a local orbital basis,
\emph{SciPost Phys. Core} \textbf{6}, 002 (2023),
\href{https://doi.org/10.21468/SciPostPhysCore.6.1.002}{doi:10.21468/SciPostPhysCore.6.1.002}.

\bibitem{Gresch2017}
D. Gresch, G. Aut\`es, O. V. Yazyev, M. Troyer, D. Vanderbilt,
B. A. Bernevig, and A. A. Soluyanov, Z2Pack: Numerical implementation of
hybrid Wannier centers for identifying topological materials,
\emph{Phys. Rev. B} \textbf{95}, 075146 (2017).
\href{https://doi.org/10.1103/PhysRevB.95.075146}{doi:10.1103/PhysRevB.95.075146}.

\bibitem{Worlton1972}
T. G. Worlton and J. L. Warren, Group-theoretical analysis of lattice
vibrations, \emph{Comput. Phys. Commun.} \textbf{3}, 88--117 (1972),
\href{https://doi.org/10.1016/0010-4655(72)90058-6}{doi:10.1016/0010-4655(72)90058-6}.

\bibitem{Togo2024Spglib}
A. Togo, K. Shinohara and I. Tanaka, Spglib: a software library for
crystal symmetry search, \emph{Sci. Technol. Adv. Mater.: Methods}
\textbf{4}, 2384822 (2024),
\href{https://doi.org/10.1080/27660400.2024.2384822}{doi:10.1080/27660400.2024.2384822}.

\bibitem{Xu2013}
Y. Xu, B. Yan, H.-J. Zhang, J. Wang, G. Xu, P. Tang, W. Duan, and S.-C. Zhang,
Large-gap quantum spin Hall insulators in tin films,
\emph{Phys. Rev. Lett.} \textbf{111}, 136804 (2013).
\href{https://doi.org/10.1103/PhysRevLett.111.136804}{doi:10.1103/PhysRevLett.111.136804}.

\bibitem{Qi2006}
X.-L. Qi, Y.-S. Wu, and S.-C. Zhang,
Topological quantization of the spin Hall effect in two-dimensional paramagnetic semiconductors,
\emph{Phys. Rev. B} \textbf{74}, 085308 (2006),
\href{https://doi.org/10.1103/PhysRevB.74.085308}{doi:10.1103/PhysRevB.74.085308}.

\bibitem{FuKane2007}
L. Fu and C. L. Kane, Topological insulators with inversion symmetry,
\emph{Phys. Rev. B} \textbf{76}, 045302 (2007).
\href{https://doi.org/10.1103/PhysRevB.76.045302}{doi:10.1103/PhysRevB.76.045302}.

\bibitem{SpglibDefinitions}
SPGLIB developers, Definitions and conventions, SPGLIB documentation,
\url{https://spglib.readthedocs.io/en/stable/definition.html}
(accessed 24 September 2026).

\bibitem{SpgrepFormulation}
K. Shinohara, Space-group irreducible representations and spin representations,
SPGREP formulation documentation,
\url{https://spglib.github.io/spgrep/formulation/irreps/spacegroup_irreps.html}
(accessed 24 September 2026).

\bibitem{SpgrepCorepresentations}
K. Shinohara, Co-representation of magnetic point and space group,
SPGREP formulation documentation,
\url{https://spglib.github.io/spgrep/formulation/irreps/corep.html}
(accessed 24 September 2026).

\bibitem{CanoBradlyn2021}
J. Cano and B. Bradlyn, Band Representations and Topological Quantum Chemistry,
\emph{Annu. Rev. Condens. Matter Phys.} \textbf{12}, 225--246 (2021),
\href{https://doi.org/10.1146/annurev-conmatphys-041720-124134}{doi:10.1146/annurev-conmatphys-041720-124134}.

\bibitem{Cano2018}
J. Cano, B. Bradlyn, Z. Wang, L. Elcoro, M. G. Vergniory, C. Felser,
M. I. Aroyo and B. A. Bernevig,
Building blocks of topological quantum chemistry: Elementary band representations,
\emph{Phys. Rev. B} \textbf{97}, 035139 (2018),
\href{https://doi.org/10.1103/PhysRevB.97.035139}{doi:10.1103/PhysRevB.97.035139}.

\bibitem{BilbaoReciprocal}
Bilbao Crystallographic Server, Brillouin-zone databases: definitions
of reciprocal-space groups and wave-vector types,
\url{https://cryst.ehu.es/cryst/help/definitions_kvec.html}
(accessed 24 September 2026).

\bibitem{Fukui2005}
T. Fukui, Y. Hatsugai, and H. Suzuki, Chern numbers in discretized Brillouin
zone: Efficient method of computing (spin) Hall conductances,
\emph{J. Phys. Soc. Jpn.} \textbf{74}, 1674--1677 (2005).
\href{https://doi.org/10.1143/JPSJ.74.1674}{doi:10.1143/JPSJ.74.1674}.

\bibitem{MocholGrzelak2019}
M. Mochol-Grzelak, A. Dauphin, A. Celi, and M. Lewenstein, Efficient
algorithm to compute the second Chern number in four dimensional systems,
\emph{Quantum Sci. Technol.} \textbf{4}, 014009 (2019).
\href{https://doi.org/10.1088/2058-9565/aae93b}{doi:10.1088/2058-9565/aae93b}.

\bibitem{LoringSchulzBaldes2020}
T. A. Loring and H. Schulz-Baldes,
The spectral localizer for even index pairings,
\emph{J. Noncommut. Geom.} \textbf{14}, 1--23 (2020),
\href{https://doi.org/10.4171/JNCG/357}{doi:10.4171/JNCG/357}.

\bibitem{LoringSchulzBaldes2017}
T. A. Loring and H. Schulz-Baldes,
 Finite volume calculation of $K$-theory invariants,
\tdkprev{\emph{New York J. Math.} \textbf{23}, 1111--1140 (2017),
\href{https://nyjm.albany.edu/j/2017/23_1111.html}{journal article}.}

\bibitem{LSS} E. Lozano Viesca, J. Schober, and H. Schulz-Baldes, Chern numbers as half-signature of the spectral localizer, \emph{J. Math. Phys.} \textbf{60}, 072101 (2019),
\href{https://doi.org/10.1063/1.5094300}{doi:10.1063/1.5094300}.

\bibitem{Dixon2023}
K. Y. Dixon, T. A. Loring, and A. Cerjan,
Classifying topology in photonic heterostructures with gapless environments,
\emph{Phys. Rev. Lett.} \textbf{131}, 213801 (2023),
\href{https://doi.org/10.1103/PhysRevLett.131.213801}{doi:10.1103/PhysRevLett.131.213801}.

\bibitem{LapackLDL}
LAPACK developers, \texttt{ZHETRF} and \texttt{DSYTRF}:
pivoted Hermitian and symmetric factorizations,
\url{https://www.netlib.org/lapack/complex16/zhetrf.f},
\url{https://www.netlib.org/lapack/double/dsytrf.f}
(accessed 24 September 2026).

\bibitem{DollSchulzBaldes2021}
N. Doll and H. Schulz-Baldes,
Skew localizer and $\mathbb Z_2$-flows for real index pairings,
\emph{Adv. Math.} \textbf{392}, 108038 (2021),
\href{https://doi.org/10.1016/j.aim.2021.108038}{doi:10.1016/j.aim.2021.108038}.

\bibitem{Wong2026}
S. Wong, I. Yamazaki, C. Siefert, I. Duff, T. A. Loring, and A. Cerjan,
Efficient local classification of parity-based material topology,
\emph{Phys. Rev. B} \textbf{114}, 084201 (2026),
\href{https://doi.org/10.1103/6hj9-tgct}{doi:10.1103/6hj9-tgct}.

\bibitem{Loring2015}
T. A. Loring,
K-theory and pseudospectra for topological insulators,
\emph{Ann. Phys.} \textbf{356}, 383--416 (2015).
\href{https://doi.org/10.1016/j.aop.2015.02.031}{doi:10.1016/j.aop.2015.02.031}.

\bibitem{Bairnsfather2026}
C. A. Bairnsfather, R. M. Kaufmann, T. A. Loring, and A. Cerjan,
Band unfolding via the quadratic pseudospectrum,
\emph{Phys. Rev. B} \textbf{114}, 235108 (2026),
\href{https://doi.org/10.1103/83jh-vc9c}{doi:10.1103/83jh-vc9c}.

\bibitem{Allen2013}
P. B. Allen, T. Berlijn, D. A. Casavant, and J. M. Soler,
Recovering hidden Bloch character: Unfolding electrons, phonons, and slabs,
\emph{Phys. Rev. B} \textbf{87}, 085322 (2013),
\href{https://doi.org/10.1103/PhysRevB.87.085322}{doi:10.1103/PhysRevB.87.085322}.
Erratum, \href{https://doi.org/10.1103/PhysRevB.87.239904}{\textbf{87}, 239904 (2013)}.

\bibitem{Borstnik2014}
U. Borstnik, J. VandeVondele, V. Weber and J. Hutter, Sparse matrix
multiplication: The distributed block-compressed sparse row library,
\emph{Parallel Comput.} \textbf{40}, 47--58 (2014),
\href{https://doi.org/10.1016/j.parco.2014.03.012}{doi:10.1016/j.parco.2014.03.012}.

\bibitem{BunchParlett1971}
J. R. Bunch and B. N. Parlett,
Direct methods for solving symmetric indefinite systems of linear equations,
\emph{SIAM J. Numer. Anal.} \textbf{8}, 639--655 (1971).
\href{https://doi.org/10.1137/0708060}{doi:10.1137/0708060}.

\bibitem{CrystallineEBRData}
T. Christensen and contributors, Crystalline.jl: three-dimensional
elementary-band-representation data archived from the Bilbao Crystallographic Server,
\href{https://github.com/thchr/Crystalline.jl}{reference dataset}
(accessed 24 September 2026).

\bibitem{Iraola2022IrRep}
M. Iraola, J. L. Ma\~nes, B. Bradlyn, T. Neupert, M. G. Vergniory,
and S. S. Tsirkin, IrRep: Symmetry eigenvalues and irreducible
representations of ab initio band structures,
\emph{Comput. Phys. Commun.} \textbf{272}, 108226 (2022).
\href{https://doi.org/10.1016/j.cpc.2021.108226}{doi:10.1016/j.cpc.2021.108226}.

\bibitem{IrrepTables310}
IrRep developers, \texttt{irreptables} 3.1.0: tables of characters
for single and double space groups,
\url{https://pypi.org/project/irreptables/3.1.0/}
(accessed 24 September 2026).

\bibitem{Li2021Bismuth}
Q. Li, J. S. Smith, Y. Yin, C. Wang, M. V. Klymenko, J. H. Cole
and N. V. Medhekar, Localized Wannier function based tight-binding
models for two-dimensional allotropes of bismuth,
\emph{New J. Phys.} \textbf{23}, 063042 (2021),
\href{https://doi.org/10.1088/1367-2630/ac04c9}{doi:10.1088/1367-2630/ac04c9}.

\bibitem{Mirhosseini2026TopoHSE}
H. Mirhosseini, L. Elcoro, A. Kn\"upfer, and T. D. K\"uhne,
TopoHSE-DB: a topological materials database for generative and predictive models,
\emph{Mach. Learn.: Sci. Technol.} \textbf{7}, 040601 (2026),
\href{https://doi.org/10.1088/2632-2153/ae97d8}{doi:10.1088/2632-2153/ae97d8}.

\bibitem{Brocai2026Discovery}
L. Brocai, T. D. K\"uhne, A. Kn\"upfer, and H. Mirhosseini,
Generative-predictive models enable the discovery of topological materials,
\emph{npj Comput. Mater.} (2026),
\href{https://doi.org/10.1038/s41524-026-02407-0}{doi:10.1038/s41524-026-02407-0}.

\bibitem{Vyskocil2026Terok} J. Vysko\v{c}il, F. P\"oschel, and A. Kn\"upfer, Concepts for Securing Agentic AI Coding and the Terok Environment, arXiv:2608.22930 (2026), \href{https://doi.org/10.48550/arXiv.2608.22930}{doi:10.48550/arXiv.2608.22930}.

\bibitem{TopologyData}
T. D. K\"uhne, A. Cerjan, V. Efremkin, H. Schulz-Baldes, and E. Prodan,
Data and analysis programs for \emph{Electronic topology and transport in CP2K: \tdkprev{From topological quantum chemistry to spectral localizers}},
\url{https://github.com/DCM-Uni-Paderborn/TopologicalCP2K}.

\bibitem{TopologySource}
DCM-Uni-Paderborn, CP2K, TopologicalCP2K implementation,
\url{https://github.com/DCM-Uni-Paderborn/cp2k/tree/TopologicalCP2K}.

\end{thebibliography}
\end{document}


\maketitle
\tableofcontents
\clearpage
\section{Numerical conventions and reproducibility}

\noindent\tdkprev{We distinguish two sources of numerical differences. Independent
self-consistent field (SCF) calculations can yield slightly different
potentials. Comparing solvers on the same matrices isolates the numerical
error at fixed Hamiltonian. The
\href{https://github.com/DCM-Uni-Paderborn/TopologicalCP2K}{data repository}
provides the inputs, results and analysis scripts for each section.
Energies and lengths are in hartree and bohr unless stated otherwise.}

\tdkprev{The density-functional theory (DFT) calculations use Gaussian atomic
orbitals (AOs) in the Gaussian and plane-wave (GPW) or Gaussian and
augmented-plane-wave (GAPW) formulation. We use the Perdew--Burke--Ernzerhof
(PBE) functional unless specified otherwise. Where included, spin--orbit
coupling (SOC) enters through the matrix elements of the
Goedecker--Teter--Hutter (GTH) pseudopotentials after the scalar SCF
calculation. We compare double- and triple-zeta valence bases with
polarization (DZVP and TZVP), including molecularly optimized (MOLOPT)
bases from the University of Zurich (UZH).}

\tdkprev{We use the AO matrices $S$ for the overlap, $H$ for the Hamiltonian
and $X_a$ for position along direction $a$. For an AO matrix $A$,
$A^{\rm mix}=S^{-1}A$ acts on coefficients, whereas
$A^{\rm MO}=C^\dagger A C$ is its molecular-orbital representation.}
\tdkprev{For the electronic Hamiltonian, $C$ collects the complete set of
generalized eigenvectors, $C_{\rm occ}$ the occupied columns and
$C_{\rm sel}$ the columns of a specified band group.}
Generalized spectra, residuals and subspace comparisons retain $S$.

\tdkprev{For topological quantum chemistry (TQC), we compare irreducible
representations (irreps) of the calculated bands with those of atomic
orbitals. We use TRIM for time-reversal-invariant momenta and EBRs for
elementary band representations.}

\tdkprev{Dense calculations use the Linear Algebra Package (LAPACK). The
Distributed Block Compressed Sparse Row (DBCSR) library distributes the
sparse matrices over Message Passing Interface (MPI) ranks. Unless stated
otherwise, each rank uses one thread for the Basic Linear Algebra
Subprograms (BLAS).}

\section{Wilson loops and time-reversal indices}

\noindent\tdkprev{Figure~2 of the main text compares two sets of eight occupied spinors.
The hybrid Wannier charge centers (WCCs) exchange partners in stanene
($\nu=1$) but not in Ne ($\nu=0$). We obtain the WCCs from the phases
of the Wilson eigenvalues using directed overlaps of Gaussian orbitals.}

Both examples use PBE, the \texttt{DZVP-MOLOPT-GGA-GTH} basis from
\texttt{BASIS\_MOLOPT\_UZH}, SOC pseudopotentials from
\texttt{GTH\_SOC\_POTENTIALS}, a 200 Ry density cutoff and a 40 Ry relative
cutoff. The potential labels are \texttt{GTH-PBE-q8} for neon and
\texttt{GTH-PBE-q4} for tin. Complex orbitals and explicit full SCF meshes
are used. The neon reference contains one atom at fractional coordinate
$(1/2,1/2,1/2)$ in a cubic cell of side 5~\AA, with a $2\times2\times2$
SCF mesh and convergence threshold $10^{-9}$. The stanene cell has lattice
vectors $(4.674,0,0)$, \tdkprev{$(2.337,2.337\sqrt{3},0)$}, and $(0,0,20)$~\AA,
and two tin atoms at fractional positions $(1/3,1/3,0.5213)$ and
$(2/3,2/3,0.4787)$. It therefore has a buckling height of 0.852~\AA.
These fixed geometric parameters follow the pristine-stanene reference
reported by Zhang et al.\footnote{R.-w. Zhang et al., Room temperature
quantum spin Hall insulator in ethynyl-derivative functionalized stanene
films, \emph{Sci. Rep.} \textbf{6}, 18879 (2016),
\url{https://doi.org/10.1038/srep18879}.}
An $8\times8\times1$ SCF mesh and convergence threshold $10^{-8}$ are used
for stanene.

\tdkprev{For each transverse coordinate $s$, we traverse the loop
$\bk(s,t)=(t,s/2,0)$ in fractional reciprocal coordinates with
$0\leq s,t\leq1$ and close it with the reciprocal shift $(1,0,0)$.
At each refinement we double the number of points per loop and bisect
the transverse intervals. The final meshes contain five loops of eight
points for Ne and 193 loops of 192 points for stanene. The largest
changes in the WCCs in the last step are below $3\times10^{-4}$ in
reduced units. The smallest link singular values exceed 0.95.}

\tdkprev{Stanene includes all 26 scalar states before SOC diagonalization.
The five-state Ne calculation in the figure cuts a degenerate multiplet.
Section~\ref{sec:si-frozen-reproduction} examines the effect of completing
that multiplet.}

\tdkprev{For stanene, Z2Pack 2.2.1 gives the same parity for the raw overlaps
and their unitary polar factors. For identical polar factors, the
Wilson eigenvalues agree with \CPtwoK{} within $8\times10^{-14}$.
An adaptive Z2Pack calculation also gives $\nu=1$ on 15 transverse
lines. It chooses the sampling independently but uses the same Gaussian
overlaps. We therefore also check their normalization, reverse-link
adjoints and phases under an atomic image change.}

\section{Chern pairings and cross-geometry overlaps}
\label{sec:si-chern}
\noindent\tdkprev{The parameter mesh specifies which states to compare. The endpoint
identification specifies how to compare them (Table~\ref{tab:topology-routes}).
A displaced atom may return to a periodic image of a different atom in
the reference cell. Ignoring that permutation or its Bloch phase changes
the closed cycle.}

\begin{table}[htbp]
\centering\small
\caption{\tdkprev{Sampling domains and endpoint identifications for an isolated band group.}}
\label{tab:topology-routes}
\visualalt{Wilson loops cover half the torus for the time-reversal index and the
full torus for the Chern number. A translation pump also requires
matching the translated atoms.}
{
\begin{tabular}{@{}L{0.20\linewidth}L{0.32\linewidth}L{0.40\linewidth}@{}}
\toprule
Observable & Domain & Identification \\
\midrule
Wilson $\mathbb Z_2$ & Half of a reciprocal torus & Reciprocal shifts on each loop and time reversal at the two boundary loops \\
Wilson $C_1$ & Full reciprocal torus & Reciprocal shifts in both directions \\
Parity indices & Four or eight TRIM & Inversion about a specified center \\
Translation pump & Two or four cyclic parameters & Reciprocal shifts, atom permutations and lattice translations \\
\bottomrule
\end{tabular}}
\end{table}

\tdkprev{The link between parameter points $a$ and $b$ is
$C_{\rm sel}^\dagger(a)O_{ab}C_{\rm sel}(b)$, summed over both spinor
components when present. For the occupied manifold, $C_{\rm sel}=C_{\rm occ}$.} The cross-geometry AO matrix $O_{ab}$ retains the
moving contracted Gaussian centers, periodic images, and reciprocal
boundary phases. The cell, atom count and selected rank remain fixed
throughout the family. Endpoint checks use explicit atom permutations,
lattice translations, basis matching, and selected-subspace sewing.

Let $Q_\mu(x)$ be the polar-unitary selected-state overlap directed from
mesh vertex $x$ to $x+\hat\mu$. All boundary links include the specified
physical sewing. The oriented plaquette is
\begin{equation}
 P_{\mu\nu}(x)=Q_\mu(x)Q_\nu(x+\hat\mu)
 Q_\mu^\dagger(x+\hat\nu)Q_\nu^\dagger(x).
\end{equation}
With this link orientation, the two-parameter estimator is
\begin{equation}
 C_1^{\mathrm{mesh}}=-\frac{1}{2\pi}\sum_x
 \operatorname{Arg}\det P_{12}(x).
\end{equation}
Its sign matches the determinant Wilson-phase winding convention of the
main text. For four parameters, define the full principal matrix
logarithm $F_{\mu\nu}(x)=\log P_{\mu\nu}(x)$. Each $F_{\mu\nu}$ is
anti-Hermitian and already includes the plaquette area. The estimator is
\begin{equation}
 C_2^{\mathrm{mesh}}=-\frac{1}{4\pi^2}\sum_x
 \operatorname{Re}\operatorname{Tr}
 \left[F_{12}F_{34}-F_{13}F_{24}+F_{14}F_{23}\right](x).
 \label{eq:si-c2}
\end{equation}
The full matrices are needed for a non-Abelian occupied subspace.
Equation~\eqref{eq:si-c2} approximates the second Chern character pairing
and is not generally the second Chern class. Its finite-mesh value is
reported without integer rounding.

\tdkprev{Mesh refinement tests two distinct properties. The smallest singular
value of the overlap measures how reliably the polar factor can be
formed. The plaquette phases indicate whether the mesh resolves the
curvature. Neither diagnostic alone establishes a gap between samples.}

\tdkprev{For the translation of an atom through one lattice period we pair its
displacement with one reciprocal coordinate. The pairing changes by
less than $10^{-8}$ on doubling the coarsest mesh, even as the links
become better conditioned (Table~\ref{tab:physical-pumps}). The
separable four-parameter example uses the ordered coordinates
$(k_x,k_y,\phi_x,\phi_y)$, where the $\phi$'s are periodic displacements.
Its near-integer result reflects separability. For the occupied doublet of the
four-dimensional Dirac model at mass $-3$, the $8^4$ mesh gives
$C_2^{\mathrm{mesh}}=-0.7424$ rather than the limiting value $-1$.}

\begin{table}[htbp]
\centering\small
\caption{\tdkprev{Atomic translation pumps. The minimum singular value refers to the
link before polar decomposition. The maximum plaquette phase is in radians. Pairings are shown to three decimals.}}
\label{tab:physical-pumps}
\visualalt{Both pairings are minus one. Refining the two-dimensional mesh increases
the smallest link singular value and reduces the largest plaquette phase.}
{
\begin{tabular}{lrrr}
\toprule
Mesh & Pairing & Minimum singular value & Maximum phase \\
\midrule
$4\times4$ & $C_1=-1.000$ & 0.234 & 0.402 \\
$8\times8$ & $C_1=-1.000$ & 0.610 & 0.099 \\
$12\times12$ & $C_1=-1.000$ & 0.780 & 0.044 \\
$4^4$ & $C_2=-1.000$ & 0.234 & 0.402 \\
\bottomrule
\end{tabular}}
\end{table}

\section{Inversion representations and symmetry signatures}
\label{sec:si-inversion}
\noindent\tdkprev{We evaluate inversion at fixed SCF potential at the four TRIM in the
$k_z=0$ plane or at all eight TRIM in three dimensions. These points need
not lie on the SCF mesh. We specify the inversion center and include
all occupied spinors and enough empty states to check their separation.}

For an orbital of angular momentum $l$ on atom $a$, inversion about
$\mathbf c$ maps it to an identical Gaussian orbital on atom $b$ when
$2\mathbf c-\mathbf r_a=\mathbf r_b+\mathbf L$ with integer $\mathbf L$.
The coefficient multiplier is
$(-1)^l\exp(2\pi\mathrm{i}\mathbf k\cdot\mathbf L)$. \tdkprev{In the occupied frame, $C_{\rm occ}^\dagger S C_{\rm occ}=I$, inversion
is a Hermitian involution that commutes with the Hamiltonian. It also
commutes with spinful time reversal $\Theta=\mathrm{i}\sigma_y\mathcal K$,
where $\mathcal K$ denotes complex conjugation. Each Kramers pair thus
has a common parity.}

For $N$ occupied Kramers pairs and odd-parity pair counts $n^-_\kappa$ at
$\mathbf k=\kappa/2$, $\kappa\in\{0,1\}^d$, the parity index is
$\nu=\sum_\kappa n^-_\kappa\bmod2$. In three dimensions the weak indices
restrict this sum to $\kappa_i=1$, and the convention for the inversion
indicator is $z_4=\sum_\kappa n^-_\kappa\bmod4$.
The analytic inversion-subgroup EBRs are local even or odd Kramers pairs
at centers $\mathbf c+\mathbf a/2$ with $\mathbf a\in\{0,1\}^d$. Define
\begin{equation}
 d_{\mathbf a}=2^{-d}\sum_\kappa(-1)^{\mathbf a\cdot\kappa}
                     (N-2n^-_\kappa).
\end{equation}
An integer atomic-signature decomposition exists when all
$d_{\mathbf a}$ are integers and $N-\sum_{\mathbf a}d_{\mathbf a}$ is even.
A nonnegative decomposition additionally requires
$N\geq\sum_{\mathbf a}|d_{\mathbf a}|$. The implementation makes these
decisions with integer arithmetic. Atomic compatibility concerns the
symmetry signature, not a proof of trivial topology. Likewise, a
signed-only decomposition does not by itself establish fragile topology.

\tdkprev{With the settings of Section~S2, inversion and the Wilson loops give the
same $\mathbb Z_2$ index (Table~\ref{tab:inversion-checks}). In stanene,
halving the SCF sampling in each in-plane direction leaves every parity
count unchanged. The parity test probes only the TRIM. It cannot establish
spectral isolation throughout the Brillouin zone.}

\begin{table}[htbp]
\centering
\small
\caption{Parity counts for four occupied Kramers pairs.
The four columns refer to $(k_x,k_y)=(0,0),(1/2,0),(0,1/2),(1/2,1/2)$
at $k_z=0$. Coordinates of the chosen inversion center are fractional.}
\label{tab:inversion-checks}
\visualalt{Neon has three odd pairs at all four momenta. Stanene has one at the zone
center and two at each of the other points, giving a nontrivial index.}
\begin{tabular}{lccccccl}
\toprule
System & $\mathbf c$ & \multicolumn{4}{c}{$n^-_\kappa$} & $\nu$ & Atomic signature\\
\midrule
Neon & $(1/2,1/2,1/2)$ & 3 & 3 & 3 & 3 & 0 & Compatible\\
Stanene & $(0,0,0)$ & 1 & 2 & 2 & 2 & 1 & Obstructed\\
\bottomrule
\end{tabular}
\end{table}

\tdkprev{The difference between signed and nonnegative decompositions is already
visible for two occupied Kramers pairs. Of the 81 possible parity patterns
at four TRIM, 41 admit an integer decomposition but only 33 admit a
nonnegative one. Exhaustive enumeration gives the same decisions as the
analytic criterion at both four and eight TRIM.}

\section{Little-group representations and compatibility}
\label{sec:si-little-groups}
\subsection{\texorpdfstring{\tdkprev{Symmetry and band compatibility}}{Symmetry and band compatibility}}

\noindent\tdkprev{To test whether a band group can remain isolated, we restrict both endpoint
representations to the operations that fix each point of the segment.
A line joining $\Gamma$ to a reciprocal image of $\Gamma$ tests the
Bloch phase as well as the multiplicities. In particular, a screw can
exchange branches after one reciprocal period. A single branch then
fails the compatibility condition even when the pair satisfies it.}

\tdkprev{For each of the 530 Hall settings of the 230 ordinary space groups we
consider scalar and spinful representations, both with and without
time reversal. We use $\Gamma$, $(1/2,1/2,1/2)$, $(1/2,0,0)$,
$(1/3,1/3,0)$, $(0,0,1/4)$ and a generic point, connect each point to
$\Gamma$ and add the cycle to $(0,0,1)$. Table~\ref{tab:rep-coverage}
distinguishes the algebraic comparisons from the tests on electronic
states.}

\begin{table}[htbp]
\centering\small
\caption{\tdkprev{Independent checks of crystalline symmetry. A Hall setting fixes the
choice of crystallographic coordinates for a space group.}}
\label{tab:rep-coverage}
\visualalt{Site positions, characters and compatibility relations match the
reference data. In the screw test a single helium branch does not close
the cycle.}
{
\begin{tabular}{@{}L{0.24\linewidth}L{0.32\linewidth}L{0.36\linewidth}@{}}
\toprule
Quantity & Reference & Result \\
\midrule
Fixed sites & Tabulated Wyckoff coordinates in spglib & All 3,467 families match in dimension, multiplicity and position \\
Little-group characters & Single- and double-valued tables in \texttt{irreptables} 3.1.0 & All 8,907 irreps match after aligning the Bloch conventions \\
Band compatibility & Symmetry-indicator groups of \href{https://doi.org/10.1038/s41467-017-00133-2}{Po et al.} & Ranks and finite factors agree in all 2,120 variants \\
Screw monodromy & Gaussian He and Ne states & Complete branches close the cycle. A single He branch does not \\
\bottomrule
\end{tabular}}
\end{table}

\tdkprev{The magnetic comparison uses the operations of the 1,651 magnetic
space groups supplied by spglib 2.7. For the primitive-cell cases
supported by spgrep 0.7.0, the dimensions, Wigner types and characters
of the unitary restrictions agree. Both calculations start from the
same factor system. The comparison therefore tests the representations,
not the detection of magnetic order. The antiunitary sewing matrices
are checked separately through the semilinear multiplication law.}

\tdkprev{For He (GPW and all-electron GAPW), a sheared He cell and Ne with SOC,
we compare automatically generated segments with an explicit list of
the same points and reciprocal images. Both constructions give the same
endpoint restrictions and integer decompositions. The selected
eigenvalues agree within $3\times10^{-13}$~eV.}

\subsection{\texorpdfstring{\tdkprev{Atomic decompositions of symmetry signatures}}{Atomic decompositions of symmetry signatures}}

\noindent\tdkprev{Let $D$ collect the line restrictions and star identifications and let
$A$ contain the atomic signatures in the same representation basis.
For a saturated integer basis $K$ of $\ker_{\mathbb Z}D$, we solve
$KY=A$. The Smith factors of $Y$ describe the quotient of compatible
signatures by signed atomic sums. We verify $DK=0$ and $KY=A$ and
independently check the saturation of $K$ and the quotient factors
with arbitrary-precision integers. With inversion alone, equal-rank
constraints give $\mathbb Z_2$ in two dimensions and
$\mathbb Z_2^3\times\mathbb Z_4$ in three.}

\tdkprev{A partial graph can overestimate the number of independent bands.
For the refined He Wilson graph, identifying symmetry-related points
reduces the free rank of the quotient from 23 to four. These remaining
free directions reflect missing constraints. They are not four
independent bulk invariants. Conversely, satisfying all sampled
relations does not prove a global energy gap.}

\tdkprev{For the nonnegative problem we compare with exhaustive enumeration
for small matrices and with the inversion criterion in
Section~\ref{sec:si-inversion}. An interrupted search leaves membership
undetermined. A signed solution alone cannot settle the nonnegative
problem.}

\subsection{\texorpdfstring{\tdkprev{Site symmetry and the choice of spin representatives}}{Site symmetry and the choice of spin representatives}}
\label{sec:si-onsite-reference}
\noindent\tdkprev{We compare the generated site families with the parametrized
coordinates in Crystalline.jl, including their tangent spaces and
specializations. At a specialization the induced representation must
have the same band dimension and characters as its decomposition.
We compare characters at eight reciprocal points per relation. The exceptional space groups agree with
\href{https://doi.org/10.1103/PhysRevB.97.035139}{Cano et al.}
For spinful representations without time reversal, the reference data
contain 2,258 generators rather than the 2,263 quoted in that article.
We compare the entries at each site, not just the totals.}

\tdkprev{To compare with tabulated characters, let $P$ transform the conventional
cell to a primitive one. For a rotation $W$ and translation $\tau$
we use $P^{-1}WP$ and $P^{-1}\tau$. The wave vector transforms as
$\bk_{\rm native}=-P^T\bk_{\rm table}$ because the two Bloch conventions
have opposite signs. Omitting this sign changes characters at zone
boundaries. The largest character difference after conversion is
$1.21\times10^{-5}$, consistent with the precision of the printed tables.}

\tdkprev{For a change of spin axes represented by $V$, the matrix $U$ of a
unitary operation transforms as $VUV^\dagger$. The matrix part $B$ of
an antiunitary operation $B\mathcal K$ instead transforms as $VBV^T$,
where $\mathcal K$ is complex conjugation. We determine a single phase
per operation for the entire character table. Fitting each irrep
separately would obscure an inconsistent choice of spin lift.}

\begin{table}[htbp]
\centering\small
\caption{\tdkprev{Effect of the spin convention on the lowest Ne Kramers pair at
$\Gamma$. Only the multiplication law detects the inconsistent sign.}}
\label{tab:onsite-reference}
\visualalt{Shared spin lifts reduce the multiplication error to near machine
precision without changing the metric or subspace residuals.}
{
\begin{tabular}{lrr}
\toprule
Residual & Independent lifts & Shared lifts \\
\midrule
Metric & $1.2\times10^{-15}$ & $1.2\times10^{-15}$ \\
Subspace & $2.9\times10^{-7}$ & $2.9\times10^{-7}$ \\
Multiplication law & $2$ & $8.5\times10^{-14}$ \\
\bottomrule
\end{tabular}}
\end{table}

\tdkprev{Table~\ref{tab:onsite-reference} illustrates the sign ambiguity for
body-centered cubic Ne with conventional lattice constant 4.2~\AA.
We use PBE, UZH DZVP, a 1200~Ry grid and all 13 scalar states in the
SOC calculation. The sewing matrices and the multiplication table must
use the same spin representatives. Increasing the grid cutoff improves
subspace closure but cannot correct a relative sign.}

\subsection{\texorpdfstring{\tdkprev{Induction and indistinguishable characters}}{Induction and indistinguishable characters}}

\noindent\tdkprev{An independent orbit sum tests the induced representation at each
Wyckoff site. For a unitary operation we sum only over sites fixed
modulo a translation $\mathbf L$. Each term contains the onsite
character in the appropriate spin frame and the phase
$\exp(-2\pi i\bk\cdot\mathbf L)$. A site exchanged with another
site contributes zero to the trace. Table~\ref{tab:wyckoff-induction}
separates the precision of external data from the effect of a change
of coordinates.}

\begin{table}[htbp]
\centering\small
\caption{\tdkprev{Maximum character differences. The comparison with induced reference
characters is scaled by the band dimension. The tolerance for tabulated
data is $2\times10^{-4}$, compared with $10^{-9}$ for the internal construction.}}
\label{tab:wyckoff-induction}
\visualalt{The largest discrepancies occur for tabulated characters. Coordinate
changes and independent orbit sums agree to nearly machine precision.}
{
\begin{tabular}{@{}lr@{}}
\toprule
Comparison & Maximum difference \\
\midrule
Onsite characters in aligned frames & $3.2\times10^{-5}$ or less \\
Induced characters at 1,731 Wyckoff families & $1.1\times10^{-5}$ or less \\
Induced characters after a change of coordinates & $2.7\times10^{-14}$ or less \\
Orbit sums reconstructed from Gaussian calculations & $3.6\times10^{-14}$ or less \\
\bottomrule
\end{tabular}}
\end{table}

\tdkprev{Of 5,641 named EBR columns, 5,263 have a unique onsite match at the
specified Wyckoff position. For the other 378 we ask whether sampling
more points can distinguish the candidates. For example, orbitals of
equal parity at $(0,0,0)$ and $(1/2,0,0)$ have the same inversion
character at $\Gamma$ but opposite characters at $(1/2,0,0)$.}

\tdkprev{For a unitary operation with direct-space rotation $W$, the invariant
reciprocal torus is}
\begin{equation}
 K_W=\{\mathbf k\bmod\mathbb Z^3:
          (W^T-I)\mathbf k\in\mathbb Z^3\}.
\end{equation}
Its character lattice is $\mathbb Z^3/(W-I)\mathbb Z^3$.
Indeed, two integer shifts differing by $(W-I)\mathbf n$ give
identical Bloch phases on $K_W$. For the checked Smith factorization
$U(W-I)V=D$, each finite induction term
$c_j\exp(-2\pi i\mathbf k\cdot\mathbf L_j)$ is therefore collected
under the key $U\mathbf L_j$, modulo each nonzero Smith divisor.
Rows with zero divisor retain an unrestricted integer key.
The coefficients $c_j$ include the local character, the spin-lift
factor and, where required, conjugation by an antiunitary orbit
representative. Antiunitary operators themselves have no
basis-independent trace and are not assigned character functions.

\tdkprev{The characters of this quotient are linearly independent on $K_W$.
We can therefore compare the coefficients of their finite Fourier
sums on all components of the torus. This resolves the apparent
coincidences in He (Table~\ref{tab:character-classes}), but all 378
ambiguous EBR assignments retain equal unitary characters. No denser
sampling of these characters distinguishes them. Equality of traces
alone does not establish an isomorphism of the Bloch bundles.}

\begin{table}[htbp]
\centering\small
\caption{Distinct unitary character classes on the sampled points and on the full torus.}
\label{tab:character-classes}
\visualalt{The full torus distinguishes all helium columns. Some neon columns remain
indistinguishable.}
\begin{tabular}{lrrr}
\toprule
System & Columns & Sampled classes & Full-torus classes \\
\midrule
He, GPW & 125 & 18 & 125 \\
He, GAPW & 11 & 5 & 11 \\
Ne, SOC & 33 & 17 & 29 \\
Ne, shared spin lift & 26 & 23 & 23 \\
\bottomrule
\end{tabular}
\end{table}

\section{Bloch Kubo response and property symmetry}
\label{sec:si-kubo}
\noindent\tdkprev{For Ne with PBE and post-SCF SOC, a $3\times1\times2$ primitive-cell
mesh and a six-cell $\Gamma$ supercell give the same conductivity to
nine significant figures at 2000~Ry. A calculation with the local density
approximation (LDA) at 200~Ry differs between the two representations by
about 1.1\%. Since the functional and grid cutoff both change, this
comparison cannot isolate the effect of either one.}

\tdkprev{To test symmetry reduction we reconstruct the current matrix as well
as the eigenstates. We compare the largest absolute tensor difference
with the largest absolute entry of the full-grid tensor. For Bi$_2$
with SOC, six of the 27 points suffice to reproduce the tensor to
within $3\times10^{-15}$ in this measure. In diamond, both K290 and
spglib reduce the eight points to three and give a relative difference
below $3\times10^{-11}$. These comparisons hold the integration mesh
fixed and test the transformation of the response.}

\section{Localizer factorization and metric-gap comparisons}
\label{sec:si-solver-tests}
\noindent\tdkprev{The two-dimensional localizer $L$ has $ES-H$ in its upper diagonal
block. Reversing the diagonal signs gives $-ULU^\dagger$ with
$U=\sigma_z\otimes I$ in auxiliary-index-first order. Since $U$ commutes
with the metric, this reverses the generalized spectrum and the class-A
half-signature. The gap and the reference-calibrated class-AII index
are unchanged. We write $\nu$ for the local index $\nu_d$ at fixed
dimension $d$ and distinguish it from the bulk Wilson or parity index.}

\subsection{\texorpdfstring{\tdkprev{Gap resolution and basis invariance}}{Gap resolution and basis invariance}}

\noindent\tdkprev{We bracket the generalized gap by counting negative eigenvalues of
the shifted matrix pencil. A coupled pivot contributes both eigenvalue
signs. Realification doubles the counts. Pivot magnitudes do not
estimate the gap, and inertia alone does not determine the Pfaffian
sign. For the latter we retain the orientation of each skew pivot and
the parity of the permutation.}

\tdkprev{When the lower bound on the gap is zero we assign no index. In a model
with an exact gap of $5\times10^{-7}$, the interval contains the gap
and is narrower than $10^{-10}$ in model units. Reducing the gap to
$5\times10^{-13}$ leaves the index unresolved.}

\tdkprev{For H$_2$ (PBE/GPW, UZH DZVP, GTH-PBE-q1, 150/30~Ry), the dense
gaps lie within the sparse bounds for all combinations of two positions, two energies and
two probe scales. For Bi$_2$ with SOC and periodic Ne with GAPW and SOC,
the dense and sparse calculations agree on $\nu=0$. The gaps agree
within $4\times10^{-10}$ hartree across independent SCF calculations.}

\subsection{Periodic AO localizer on equivalent cells}
Ne is placed at $(3,3,3)$ \AA\ in a $6\times6\times6$ \AA\ cell
periodic in XZ. The PBE/GPW calculation uses
DZVP-MOLOPT-GGA-GTH-q8 from \texttt{BASIS\_MOLOPT\_UZH},
GTH-PBE-q8 SOC parameters, a single 2000 Ry grid, and an SCF
tolerance of $10^{-10}$. A full Gamma-centered $3\times1\times2$
SCF/property mesh is compared with a six-cell Gamma supercell
and property mesh $1\times1\times1$.
The query is $(2.25,3,4.125)$ \AA, $E=-0.1$ hartree and
$\eta=0.5$ hartree. Both spinor localizers have order 312 and
give $\nu=0$.

\tdkprev{The two Ne representations give gaps within $4.3\times10^{-10}$ hartree.
Here the two independently converged potentials also contribute to the
difference. In contrast, the basis change below holds the Hamiltonian
fixed.}

\subsection{\texorpdfstring{\tdkprev{Cost at fixed spectrum}}{Cost at fixed spectrum}}

We start from the Qi--Wu--Zhang model on an open $N\times N$
square. The onsite block is $-\sigma_z$ and the hopping blocks in
the positive lattice directions are $(\sigma_z-i\sigma_x)/2$ and
$(\sigma_z-i\sigma_y)/2$, with $\sigma_i$ the Pauli matrices.
We couple the model to its time reverse by an onsite spin-mixing
block with upper and lower off-diagonal entries $w$ and $-w$,
where $w=0.1+0.05i$. The localizer is centered on the lattice at
zero energy with $\kappa=0.25$ in model energy per lattice spacing.

A second representation transforms the two spin sectors by $F$
and $\overline F$, respectively. The only nonzero entries of $F$
are $F_{jj}=0.8+0.02(j\bmod 5)+0.1i$ for $j$ starting at one and
$F_{j,j+1}=0.02-0.01i$. Transforming all operators, including the
metric, by congruence preserves the generalized spectrum. It also
changes the fill, so the input density alone does not predict the
factorization time (Table~\ref{tab:si-z2-solvers}).

\begin{table}[htbp]
\centering\small
\caption{\tdkprev{Spin-mixed model. The stored fraction refers to the lower triangle
of the real symmetric pencil. Solver times in seconds exclude assembly.
The dense calculation uses one core and DBCSR uses eight.}}
\label{tab:si-z2-solvers}
\visualalt{In both bases the single-core dense solver is faster at size eight. The
eight-core DBCSR solver is faster at sizes twelve and sixteen.}
{
\begin{tabular}{rlrrr}
\toprule
$N$ & Basis & Stored (\%) & Dense (s) & DBCSR (s) \\
\midrule
8 & Orthonormal & 1.27 & 0.18 & 0.39 \\
  & Transformed & 4.14 & 0.18 & 0.42 \\
12 & Orthonormal & 0.58 & 2.17 & 0.97 \\
   & Transformed & 1.89 & 2.21 & 0.92 \\
16 & Orthonormal & 0.33 & 10.33 & 2.86 \\
   & Transformed & 1.08 & 10.54 & 2.03 \\
\bottomrule
\end{tabular}}
\end{table}

\tdkprev{All six calculations give $\nu=1$. At fixed $N$ the generalized gap
is invariant under the basis change, and the sparse intervals contain
the dense values to within $10^{-10}$ in model units. At $N=16$ the
transformed matrix has more initial entries, yet its Pfaffian takes
less time. The work depends on fill during elimination.}

\subsection{\texorpdfstring{\tdkprev{Stanene on eight cores}}{Stanene on eight cores}}

\noindent\tdkprev{For Table~\ref{tab:si-native-stanene-cost} we use a $2\times2\times1$
SCF mesh, PBE/GPW, UZH DZVP, 200/40~Ry cutoffs, an SCF tolerance of
$10^{-11}$ and GTH SOC. We probe the origin at $E=-0.1592$ and
$\eta=0.03$ hartree without spectral flattening. On separate AMD EPYC
sockets we compare one rank with eight threads (OpenBLAS for LAPACK,
OpenMP for the Pfaffians) with eight single-threaded DBCSR ranks.
We exchange the core sets and average the two wall times, each measured
by the slowest rank.}

\begin{table}[htbp]
\centering\small
\caption{\tdkprev{Stanene on $N\times N$ tori. Both solvers give the same index and
gaps within $10^{-10}$ hartree. Times include assembly after SCF.
The last column is the dense time divided by the DBCSR time.}}
\label{tab:si-native-stanene-cost}
\visualalt{At equal core counts the speed advantage of DBCSR grows with size. The
index changes from one to zero between sizes nine and ten.}
{
\begin{tabular}{rrrrrr}
\toprule
$N$ & $\nu$ & Gap ($10^{-4}$ hartree) & Dense (s) & DBCSR (s) & Ratio \\
\midrule
7 & 1 & 4.15 & 25.6 & 24.4 & 1.05 \\
8 & 1 & 2.80 & 54.0 & 45.9 & 1.18 \\
9 & 1 & 0.87 & 110.1 & 80.3 & 1.37 \\
10 & 0 & 5.02 & 210.8 & 135.2 & 1.56 \\
\bottomrule
\end{tabular}}
\end{table}

\tdkprev{The advantage at $N=7$ is small. At $N=10$ the metric and gap
calculation alone takes 103 of the 135 seconds with DBCSR. Both
solvers reproduce the change of index between $N=9$ and $N=10$.
Section~S9 examines the dependence on the probe scale and bandwidth.}

\section{Quadratic states and translation analysis}
\subsection{Bound state at an attractive site}

\begin{figure}[htbp]
\centering
\includegraphics[width=\linewidth]{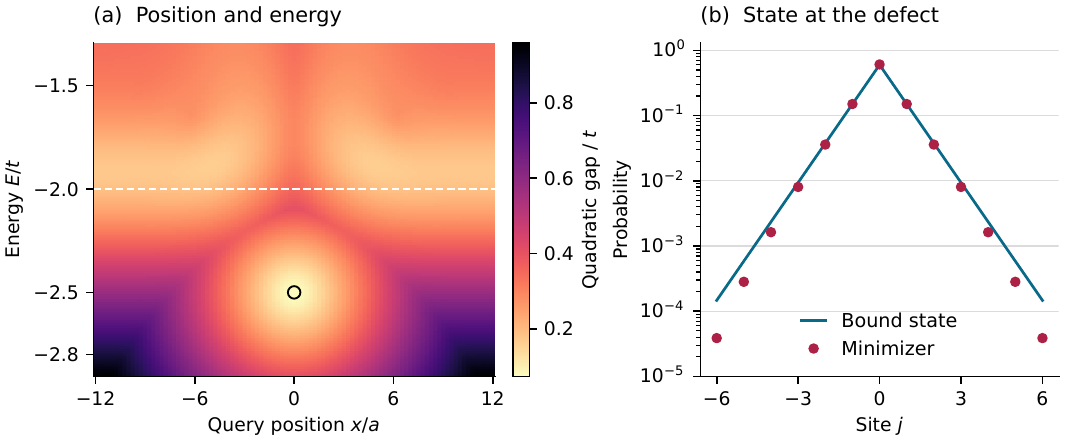}
\caption{Quadratic pseudospectrum of the chain with a single attractive
site. (a) The circle marks $(0,E_b)$ and the dashed line the lower
band edge of the infinite clean chain. (b) Site probabilities of the
analytic bound state and the quadratic minimizer at the circle.}
\label{fig:defect-state}
\visualalt{The gap map has a minimum at the defect near the bound-state energy. The
two probability profiles agree near the center, but the minimizing state
decays faster in the tails.}
\end{figure}

\noindent\tdkprev{An attractive potential $-1.5t$ at site zero binds a state below the band
of a chain with nearest-neighbor hopping $-t$ ($t>0$). On the infinite
chain the state is $\psi_j=\sqrt{3/5}\,2^{-|j|}$ and $E_b=-2.5t$.
We minimize the sum of the squared energy and position residuals on
an open chain with $j=-30,\ldots,30$, $X_{jj}=ja$ and $\kappa=0.08t/a$.
At the defect and at $E_b$, the quadratic gap falls from $0.58t$ in
the clean chain to $0.073t$ with the defect. The minimizer has squared
overlap 0.9995 with $\psi$ (Fig.~\ref{fig:defect-state}). The position
penalty slightly suppresses the tails, which explains why the minimum
remains positive even at the bound-state energy.}

\subsection{\texorpdfstring{\tdkprev{Degenerate states and periodic coordinates}}{Degenerate states and periodic coordinates}}
\label{sec:si-periodic-quadratic}
\noindent\tdkprev{For Bi$_2$ with SOC, each of the two lowest quadratic levels is a
Kramers pair. We therefore compare the four-dimensional spaces using
the singular values of $V_{\rm dense}^\dagger S V_{\rm iter}$, where
$V$ contains the four normalized quadratic states. All four singular
values differ from unity by less than $10^{-10}$ in the GPW and GAPW
comparisons. The individual vectors can rotate within each pair.
We use a bond length of 2.8~\AA, an isolated 8~\AA{} box, TZVP, a
150~Ry cutoff and a 32-vector trial space. The probe lies at the
midpoint with $E=-0.1$ hartree and $\kappa=0.1$ hartree/bohr.}

\tdkprev{In periodic directions we replace the Cartesian distance by the chord
distance on the torus. Table~\ref{tab:si-periodic-quadratic} compares
solvers at fixed potential. Table~\ref{tab:he-cell-equivalence} separates
this error from the difference between independently converged cells.
The latter is larger by several orders of magnitude, but remains below
$10^{-9}$ hartree. Symmetry reduction applies only to the SCF mesh.
The quadratic operator acts on the entire torus.}

\tdkprev{The atom occupies the center of a cubic 4.5~\AA{} cell. We use the LDA
in its Pad\'e parametrization, UZH DZVP,
GTH-PBE potentials, 300/40~Ry cutoffs and an SCF tolerance of $10^{-10}$.
The energy and scale are those of Bi$_2$, with the probe at
$(1.875,2,2.625)$~\AA. Rotating a skew cell together with the atom and
probe preserves both gaps within $1.1\times10^{-15}$ hartree.}

\begin{table}[htbp]
\centering\small
\caption{\tdkprev{Lowest quadratic gap on $\Gamma$-centered meshes. Dense and iterative
results for both low states agree within $5\times10^{-15}$ hartree.}}
\label{tab:si-periodic-quadratic}
\visualalt{The solvers agree for one, two and three periodic directions, including
the neon calculation with spin-orbit coupling.}
{
\begin{tabular}{llcr}
\toprule
System & Periodic axes & Mesh & Gap (hartree) \\
\midrule
He, GPW & $y$ & $1\times2\times1$ & 0.3586 \\
He, GAPW & $xy$ & $2\times1\times1$ & 0.3519 \\
He, GPW & $xyz$ & $2\times2\times1$ & 0.3858 \\
Ne, GPW with SOC & $xz$ & $2\times1\times1$ & 0.4067 \\
\bottomrule
\end{tabular}}
\end{table}

\begin{table}[htbp]
\centering\small
\caption{\tdkprev{He in the primitive cell on a $2\times2\times1$ mesh and in the
corresponding $\Gamma$ supercell. Differences are absolute and evaluated
before rounding. Only the total energy is divided by the number of cells.}}
\label{tab:he-cell-equivalence}
\visualalt{Both quadratic gaps and the energy per primitive cell change by less than
a billionth of a hartree in the supercell.}
{
\begin{tabular}{lrr}
\toprule
Quantity & Primitive value (hartree) & Difference (hartree) \\
\midrule
First quadratic gap & 0.38584 & $9.2\times10^{-10}$ \\
Second quadratic gap & 0.39199 & $9.3\times10^{-10}$ \\
SCF energy per cell & $-2.83220$ & $9.2\times10^{-10}$ \\
\bottomrule
\end{tabular}}
\end{table}

\subsection{\texorpdfstring{\tdkprev{Translations in an open system}}{Translations in an open system}}
\label{sec:si-translation-quadratic}
\noindent\tdkprev{A shift $T=C_T+iD_T$ with Hermitian parts $C_T,D_T$ need not be
normal. For $z=e^{ik}$ the product $(T-zI)^\dagger(T-zI)$ contains
$i[C_T,D_T]$ in addition to the two Hermitian residual squares.
In a periodic 18-site chain with repeating hoppings $(-0.8,-0.8,-1.2)t$,
the one-site shift is unitary. Its quadratic spectrum agrees with the
union of six three-site Bloch spectra. Cutting the closing bond and the
wraparound shift, and adding $0.17t$ at site 4, gives a nonnormal shift.
At $E=0.33t$, $k=0.73$ and $\kappa_T=1.3t$, omitting the commutator
changes an ordered quadratic eigenvalue by $0.086t^2$.}

\tdkprev{A complex, nonsingular basis change with metric $S=F^\dagger F$ preserves
the spectrum when we transform each operator by $A\mapsto F^\dagger A F$.
Restarted iteration with ten trial vectors reproduces the two-state
projector to $10^{-8}$ in maximum element norm. For a nonnormal
operator on six three-orbital blocks, distributed products with both
the operator and its adjoint agree with dense multiplication to machine
precision on up to four MPI ranks.}

\subsection{\texorpdfstring{\tdkprev{Translation beyond the Gaussian basis}}{Translation beyond the Gaussian basis}}
\label{sec:si-gaussian-translation}
\noindent\tdkprev{In a finite basis the translation $U(\bm a)\psi(\bm r)=\psi(\bm r+\bm a)$
can move part of a state outside the AO span. We evaluate
$T_{\mu\nu}=\langle\phi_\mu|U(\bm a)|\phi_\nu\rangle$ independently
as the overlap with ghost functions centered at $\bm R_B-\bm a$.
For $c^\dagger S c=1$ the squared norm lost on projection is}
\begin{equation}
 \tdkprev{\ell^2=c^\dagger(S-T^\dagger S^{-1}T)c.}
\end{equation}
\tdkprev{This term accounts for the difference between the full squared
translation residual and its projection. For a normalized $s$ Gaussian
of exponent $\alpha$, $T=\exp(-\alpha|\bm a|^2/2)$ gives an analytic
reference. Table~\ref{tab:gaussian-translation} shows that a well-converged eigenpair can still lose substantial weight on projection.}

\tdkprev{For the isolated systems we use a 7~\AA{} box, 150/30~Ry cutoffs,
$E=-0.1$ hartree, $\kappa_T=0.3$ hartree, $\bm a=(0.63,-0.37,0.21)$~\AA{}
and $\bm k=(0.31,-0.22,0.18)$ bohr$^{-1}$. The target phase is
$z=\exp(i\bm k\cdot\bm a)$. The H$_2$ bond length is 0.74~\AA.}

\begin{table}[htbp]
\centering\small
\caption{\tdkprev{Translation out of the AO span. The last column gives the largest
absolute eigenvalue difference from the ghost-basis calculation across
both solvers.}}
\label{tab:gaussian-translation}
\visualalt{A single Gaussian gives the largest loss of norm. Even in this case the
eigenvalues agree with the independent ghost-basis calculation.}
{
\begin{tabular}{lrr}
\toprule
System & Maximum $\ell$ & $|\Delta\lambda|$ (hartree$^2$) \\
\midrule
He, one $s$ Gaussian ($\alpha=0.7$ bohr$^{-2}$) & 0.87 & $2.3\times10^{-16}$ \\
He, TZVP & 0.57 & $6.1\times10^{-12}$ \\
H$_2$, TZVP & 0.57 & $3.0\times10^{-13}$ \\
Ne, TZVP with GAPW & 0.48 & $9.1\times10^{-13}$ \\
\bottomrule
\end{tabular}}
\end{table}

\subsection{\texorpdfstring{\tdkprev{Periodicity and translation phases}}{Periodicity and translation phases}}
\label{sec:si-torus-translation}
\noindent\tdkprev{For a torus with lattice matrix $h_N=h\operatorname{diag}(N_1,N_2,N_3)$,
we sum overlaps at relative displacements
$\bm R_B+\bm R_j-\bm R_A-\bm R_i+h_N\bm n-\bm a$ over periodic images
$\bm n$. Here $i,j$ label cell copies. Adding a torus vector to $\bm a$
leaves $T$ unchanged, but preserves the target phase only for a
commensurate $\bm k$. A primitive lattice translation gives $T=SP$,
where $P$ cyclically permutes the cell copies. It leaves no weight
outside the AO span.}

\tdkprev{For He we compare a $3\times1\times1$ primitive mesh with a three-cell
$\Gamma$ calculation using ghost overlaps (Table~\ref{tab:torus-translation}).
Both use LDA, UZH TZVP and 300/40~Ry cutoffs. The cubic cell has side
4.5~\AA{} and the skew cell has vectors $(4.5,0,0)$, $(0.7,4.8,0)$ and
$(0.3,0.4,5.1)$~\AA. We retain the isolated-system energy and scale,
with $\bm a=(0.7,-0.3,0.4)$~\AA{} and $\bm k=(0.21,0.10,-0.31)$ bohr$^{-1}$.
A rigid rotation of the cell and both vectors preserves the gaps to
$2.3\times10^{-11}$ hartree.}

\begin{table}[htbp]
\centering\small
\caption{\tdkprev{Maximum differences for periodic He. The eigenvalues compare two
constructions of the operator at fixed potential. The gaps compare two
independent SCF calculations.}}
\label{tab:torus-translation}
\visualalt{For cubic and skew cells the two operator constructions agree to machine
precision. Independent calculations give gaps within a ten-billionth of a
hartree.}
{
\begin{tabular}{lrr}
\toprule
Cell & $|\Delta\lambda|$ (hartree$^2$) & $|\Delta g|$ (hartree) \\
\midrule
Cubic, GPW & $2.2\times10^{-16}$ & $2.2\times10^{-11}$ \\
Skew, GPW & $1.7\times10^{-16}$ & $9.7\times10^{-11}$ \\
Skew, GAPW & $7.8\times10^{-16}$ & $2.0\times10^{-11}$ \\
\bottomrule
\end{tabular}}
\end{table}

\subsection{\texorpdfstring{\tdkprev{Breaking a primitive translation in silicon}}{Breaking a primitive translation in silicon}}
\label{sec:si-silicon-translation}
\noindent\tdkprev{In diamond Si, let $h$ contain the primitive lattice vectors
$(a/2)(0,1,1)$ and its cyclic permutations, with $a=5.43$~\AA.
The two atoms lie at $(a/8)(1,1,1)$ and $(3a/8)(1,1,1)$.
For a translation by the first vector, each Bloch state at reduced
momentum $q=0,\pm1/3$ acquires the phase $e^{2\pi i q}$.
The ordinary band energies $\epsilon_n(q)$ thus predict the quadratic
spectrum at reduced query momentum $k$ along the first reciprocal vector,}
\begin{equation}
 \lambda_n(q;E,k)=(\epsilon_n(q)-E)^2
             +4\kappa_T^2\sin^2[\pi(q-k)].
 \label{eq:si-silicon-bloch-quadratic}
\end{equation}
\tdkprev{We use PBE/GPW, UZH TZVP, GTH-PBE-q4, 400/40~Ry cutoffs and an
unreduced $3\times1\times1$ mesh. We compare the three lowest levels
at 35 pairs $(E,k)$ spanning $-0.5$ to $0.5$ hartree and the first
Brillouin zone, with $\kappa_T=0.3$ hartree. The six-atom $\Gamma$
supercell gives an independent reference. Its gaps agree with the
primitive calculation within $6\times10^{-12}$ hartree.}

\tdkprev{Convergence of the density alone does not ensure Hermiticity. For
nonlocal projector screening at $10^{-8}$ the relative Hermiticity
defect of $H$ is $4.1\times10^{-8}$. Tightening only orbital and
real-space screening to $10^{-12}$ does not suffice. With those
thresholds and \texttt{EPS\_PPNL} set to $10^{-14}$ the defect falls
below $5\times10^{-14}$ (Table~\ref{tab:silicon-translation}).}

\begin{table}[htbp]
\centering\small
\caption{\tdkprev{Si quadratic eigenvalues compared with Eq.~\eqref{eq:si-silicon-bloch-quadratic}.
The band energies are rounded to eight decimals in eV. The residual is
evaluated directly on each computed state. Both columns give maxima in
hartree$^2$.}}
\label{tab:silicon-translation}
\visualalt{Both solvers match the band prediction equally well despite the larger
residual of the iterative solver.}
{
\begin{tabular}{lrr}
\toprule
Solver & Difference from band prediction & Eigenpair residual \\
\midrule
Dense & $1.2\times10^{-10}$ & $7.2\times10^{-14}$ \\
Iterative & $1.2\times10^{-10}$ & $9.9\times10^{-11}$ \\
\bottomrule
\end{tabular}}
\end{table}

\begin{figure}[htbp]
\centering
\includegraphics[width=\linewidth]{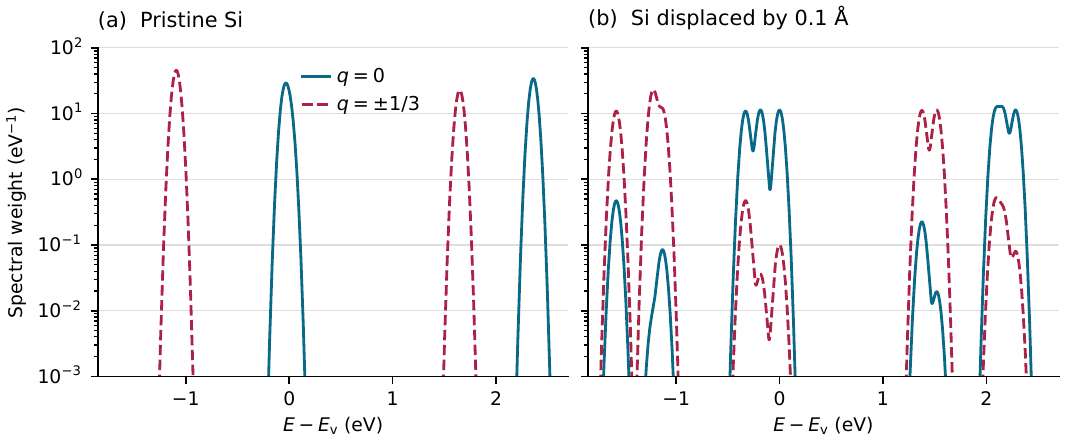}
\caption{Unfolded spectra for (a) pristine Si and (b) the same cell
after displacing one atom by 0.1~\AA. The solid curve gives the
$q=0$ weight and the dashed curve sums both $q=\pm1/3$ sectors.
Energies are relative to the highest occupied level $E_{\rm v}$
of each cell. The vertical scale is logarithmic.}
\label{fig:si-unfold}
\visualalt{In pristine silicon a peak below the valence edge appears only at nonzero
momentum. Displacing one atom splits the peak and adds weaker peaks at
zero momentum.}
\end{figure}

\tdkprev{Displacing one atom by 0.1~\AA{} along $x$ breaks the primitive
translation. We replace $SP$ by the ghost overlap $T$ of the displaced
structure. With its own $H$ and $S$ and $z=e^{2\pi i k}$ the full
quadratic form is}
\begin{equation}
 Q=(H-ES)S^{-1}(H-ES)
       +\kappa_T^2(2S-z^*T-zT^\dagger).
\end{equation}
\tdkprev{The norm lost on translation now reaches 0.068 and the largest gap
change is 0.013 hartree. We resolve the effect in momentum space by
assigning to each $S$-normalized electronic eigenstate $c_n$ the weight}
\begin{equation}
 w_{nq}=\tfrac13\left[1+2\operatorname{Re}
 \left(e^{-2\pi i q}c_n^\dagger T c_n\right)\right],
 \qquad q=0,\pm\tfrac13 .
\end{equation}
\tdkprev{The adjoint represents the projection of the inverse translation,
not the inverse of the projected operator. We sum the weights of levels within
$10^{-8}$ hartree of one another before Gaussian broadening (standard
deviation 0.035~eV). The fourfold level 1.09~eV below the valence edge
in pristine Si carries no $q=0$ weight. After displacement the four
split levels acquire up to 4.1\% each in that sector
(Fig.~\ref{fig:si-unfold}).}

\subsection{\texorpdfstring{\tdkprev{Density fields in the frozen potential}}{Density fields in the frozen potential}}
\label{sec:si-frozen-density}
\noindent\tdkprev{Reconstructing the potential from the smooth density alone omits the
GAPW onsite contributions. The Tao--Perdew--Staroverov--Scuseria (TPSS)
functional also requires the kinetic-energy density. The
\texttt{GAPW\_XC} formulation uses a separate soft exchange--correlation
density. To isolate their effect we diagonalize the original $\Gamma$
matrices of two He atoms in a periodic 5~\AA{} cube (UZH TZVP, 300~Ry)
and compare all twelve levels with a band calculation at the same
$\Gamma$ point. Retaining all required fields reduces the discrepancy
to the rounding precision of the band energies
(Table~\ref{tab:frozen-density}).}

\begin{table}[htbp]
\centering\small
\caption{\tdkprev{Largest change in a He eigenvalue on reconstructing the potential
(hartree). The incomplete reconstruction omits the kinetic-energy or
separate soft density where required.}}
\label{tab:frozen-density}
\visualalt{Omitting density components shifts the helium levels in four of the five
cases. Restoring all fields reduces the discrepancies to the same small
scale.}
{
\begin{tabular}{lrr}
\toprule
Method & Incomplete fields & All fields \\
\midrule
GPW, PBE & $1.6\times10^{-10}$ & $1.6\times10^{-10}$ \\
GPW, TPSS & $4.2\times10^{-3}$ & $1.8\times10^{-10}$ \\
GAPW, TPSS & $8.5\times10^{-3}$ & $1.6\times10^{-10}$ \\
\texttt{GAPW\_XC}, PBE & $1.1\times10^{-2}$ & $1.8\times10^{-10}$ \\
\texttt{GAPW\_XC}, TPSS & $1.6\times10^{-2}$ & $1.4\times10^{-10}$ \\
\bottomrule
\end{tabular}}
\end{table}

\section{Stanene band topology and periodic localizers}

\subsection{\texorpdfstring{\tdkprev{Band topology and finite-volume effects}}{Band topology and finite-volume effects}}
\label{sec:si-stanene-localizer}
\noindent\tdkprev{For the geometry of Section~S2 we impose periodicity only in the plane,
use the two-dimensional Poisson solver and leave 20~\AA{} along the
open axis. The $8\times8\times1$ SCF mesh and the $N\times N$ torus
serve different purposes. The former determines the potential, the
latter the extent of the localizer. We include all scalar states in
the SOC diagonalization. The eight occupied spinors give Wilson index
one for both DZVP (200~Ry) and TZVP (400~Ry). The respective sampled
indirect gaps are 73.7 and 76.6~meV. We use 193 loops of 192 points,
including reciprocal-boundary sewing.}

\tdkprev{The localizer, in contrast, acts on all spinor bands. At the origin we
choose $E=-0.1592$ hartree for DZVP and $-0.16050731$ hartree for TZVP.
Both energies lie in the sampled gaps. On the $4\times4$ DZVP torus,
changing $\eta$ by only 0.005 hartree in either direction from 0.030
changes the Pfaffian index (Table~\ref{tab:si-stanene-localizer}).
Agreement with the Wilson index at a single scale therefore does not
identify a stable bulk regime.}

\begin{table}[htbp]
\centering\small
\caption{\tdkprev{Stanene with the physical band energies. Each entry gives the local
index $\nu$ followed by the gap in millihartree. A dash denotes an
unsampled scale.}}
\label{tab:si-stanene-localizer}
\visualalt{Only the four-by-four DZVP torus at the intermediate scale has index one.
Both neighboring scales give zero.}
{
\begin{tabular}{lrrrr}
\toprule
Basis & $N$ & $\eta=0.025$ & $0.030$ & $0.035$ (hartree) \\
\midrule
DZVP & 3 & -- & $0,\ 0.626$ & -- \\
     & 4 & $0,\ 0.203$ & $1,\ 0.061$ & $0,\ 1.340$ \\
     & 5 & -- & $0,\ 0.752$ & -- \\
     & 6 & -- & $0,\ 1.810$ & -- \\
TZVP & 4 & -- & $0,\ 0.068$ & -- \\
\bottomrule
\end{tabular}}
\end{table}

\tdkprev{To distinguish finite-size effects from errors in the SOC matrix,
we reconstruct the localizer at $N=3$ from the complete Bloch frames
$S_{\bk}^{1/2}C_{\bk}$ and the original neighbor overlaps. In the same
orthonormal basis the reconstructed and direct AO localizers agree
entrywise within $2\times10^{-12}$ hartree. Both give $\nu=0$.}

\subsection{\texorpdfstring{\tdkprev{Spectral flattening at fixed occupied projector}}{Spectral flattening at fixed occupied projector}}
\label{sec:si-stanene-flattening}
\noindent\tdkprev{We replace each $\epsilon_{n\bk}-E$ by
$\Delta\operatorname{sign}(\epsilon_{n\bk}-E)$ with $\Delta=1$ hartree.
This preserves the occupied projector and time-reversal symmetry.
We retain the projected coordinate operators without replacing them by
unitary factors. The resulting localizer gap measures stability against
perturbations of the flattened operator, not the electronic band gap.}

\tdkprev{On the three larger DZVP tori in Table~\ref{tab:si-stanene-flattening},
$\eta/\Delta=0.75$ and 1 both give $\nu=1$. At 1.25 the result still
depends on size. At $N=3$ and $\eta/\Delta=0.5$, interpolating linearly
between the physical and flattened spectra changes $\nu$ from zero to
one. The finite localizer must close its gap along this interpolation
even though the electronic gap stays open.}

\begin{table}[htbp]
\centering\small
\caption{\tdkprev{Pfaffian indices after flattening, with all 52 (DZVP) or 68 (TZVP)
spinor bands retained. Columns give $\eta/\Delta$. Dashes denote
unsampled scales.}}
\label{tab:si-stanene-flattening}
\visualalt{At unit relative scale the index is one from size six onward. At a
relative scale of 1.25 the first value of one occurs at size nine.}
{
\begin{tabular}{lrrrrr}
\toprule
Basis & $N$ & 0.50 & 0.75 & 1.00 & 1.25 \\
\midrule
DZVP & 3 & 1 & -- & 0 & 0 \\
     & 6 & 1 & 1 & 1 & 0 \\
     & 8 & -- & 1 & 1 & 0 \\
     & 9 & -- & 1 & 1 & 1 \\
TZVP & 6 & -- & 1 & 1 & -- \\
\bottomrule
\end{tabular}}
\end{table}

\tdkprev{Let $\Phi$ collect the AOs on the torus, with $S=\Phi^\dagger\Phi$,
and let $\mathbf G_1$ and $\mathbf G_2$ be its reciprocal basis vectors.
In the orthonormalized AO basis the projected phase operators are
\[
 U_j=S^{-1/2}\Phi^\dagger\exp(-\mathrm i\mathbf G_j\cdot\mathbf r)\Phi S^{-1/2},
 \qquad j=1,2.
\]
The unitarity and commutation defects decrease with torus size but can
grow with the basis at fixed $N$ (Table~\ref{tab:coordinate-defects}).
The norms include high-energy AO states.}

\begin{table}[htbp]
\centering\small
\caption{\tdkprev{Operator norms for the projected coordinates of stanene.}}
\label{tab:coordinate-defects}
\visualalt{Both defects decrease with torus size. At a given size both are larger
with TZVP than with DZVP.}
{
\begin{tabular}{lrrr}
\toprule
Basis & $N$ & $\max_j\|U_j^\dagger U_j-I\|_2$ & $\|[U_1,U_2]\|_2$ \\
\midrule
DZVP & 3 & 0.472 & 0.317 \\
     & 6 & 0.167 & 0.091 \\
     & 12 & 0.047 & 0.024 \\
     & 21 & 0.016 & 0.008 \\
TZVP & 6 & 0.255 & 0.167 \\
     & 12 & 0.085 & 0.049 \\
\bottomrule
\end{tabular}}
\end{table}

\subsection{\texorpdfstring{\tdkprev{Metric and volume dependence}}{Metric and volume dependence}}
\label{sec:si-native-flattening}
\noindent\tdkprev{For $C^\dagger S C=I$, the covariant flattened Hamiltonian is
$F_E=\Delta SC\operatorname{sign}(\epsilon-E)C^\dagger S$.
We compare this spectral construction with a Newton--Schulz iteration
for the matrix sign in the AO metric. The two constructions give the
same indices, including the scale dependence at $N=3$
(Table~\ref{tab:si-native-flattening}). Translation symmetry also
allows us to evaluate the sign in each complete Bloch frame before
transforming back to the real-cell basis.}

\begin{table}[htbp]
\centering\small
\caption{\tdkprev{Maximum absolute localizer-gap differences between the iterative and
spectral matrix signs. The molecular comparison includes GPW, GAPW
and all-electron GAPW.}}
\label{tab:si-native-flattening}
\visualalt{Spectral and iterative flattening give gaps within three trillionths of a
hartree for both stanene and molecular hydrogen.}
{
\begin{tabular}{lr}
\toprule
System & Gap difference (hartree) \\
\midrule
Stanene, DZVP, $N=3$ & $5.7\times10^{-13}$ \\
Stanene, DZVP, $N=6$ & $2.0\times10^{-14}$ \\
Stanene, TZVP, $N=6$ & $2.1\times10^{-13}$ \\
H$_2$ & $2.9\times10^{-12}$ \\
\bottomrule
\end{tabular}}
\end{table}

\subsection{\texorpdfstring{\tdkprev{Gap estimates on larger tori}}{Gap estimates on larger tori}}
\label{sec:si-stanene-large-torus}
\noindent\tdkprev{For larger tori we work directly with the full band matrices exported
by \CPtwoK{}. In this representation the flattened Hamiltonian is
diagonal and each coordinate exponential connects adjacent mesh points.
Pairing $\bk$ and $-\bk$ into sine and cosine modes preserves the
real-space time-reversal convention. A sparse skew factorization gives
the Pfaffian sign. Shift-invert Arnoldi iteration estimates the gap,
with residuals below $10^{-8}$ hartree. These estimates are independent
of the DBCSR inertia bounds in Section~\ref{sec:si-solver-tests}.}

\tdkprev{For DZVP we use $E=-0.1592$ hartree at $N=12,15,18$ and the midpoint
of the sampled gap at $N=21$. For TZVP at $N=12$ we use
$E=-0.16050731$ hartree.
Every sampled index in Table~\ref{tab:si-stanene-large-torus} agrees
with the Wilson result. The gap itself still increases by 5.2\% from
$N=18$ to $N=21$ at unit relative scale. Thus the index stabilizes
before the size dependence of the gap becomes negligible.}

\begin{table}[htbp]
\centering\small
\caption{\tdkprev{Gaps of the flattened stanene localizer in units of $\Delta$.
Columns give $\eta/\Delta$.}}
\label{tab:si-stanene-large-torus}
\visualalt{At a fixed relative scale the gap grows with torus size. At a fixed size
the gap decreases as the scale increases.}
{
\begin{tabular}{lrrrrr}
\toprule
Basis & $N$ & 0.75 & 1.00 & 1.25 & 1.50 \\
\midrule
DZVP & 12 & 0.291 & 0.230 & 0.172 & 0.113 \\
     & 15 & 0.307 & 0.252 & 0.205 & 0.161 \\
     & 18 & 0.320 & 0.268 & 0.225 & 0.188 \\
     & 21 & 0.332 & 0.282 & 0.240 & -- \\
TZVP & 12 & 0.293 & 0.232 & 0.174 & 0.115 \\
\bottomrule
\end{tabular}}
\end{table}

\subsection{\texorpdfstring{\tdkprev{Basis and sampling at fixed volume}}{Basis and sampling at fixed volume}}
\label{sec:si-stanene-separated}
\noindent\tdkprev{At $N=12$ we vary the basis, grid and SCF mesh separately, placing $E$
at the midpoint of each sampled gap. Moving $E$ within the same gap
leaves the flattened operator unchanged. At $\eta/\Delta=1$ the basis
change at 400~Ry shifts the localizer gap by $1.9\times10^{-3}$ hartree.
The changes between successive cutoffs at fixed DZVP are below
$5\times10^{-7}$ hartree. All variations give $\nu=1$ at $\eta/\Delta=0.75,1,1.25$
(Table~\ref{tab:si-stanene-separated}).}

\tdkprev{The Wilson calculation requires a separate sampling check. With TZVP,
600~Ry and a $12\times12$ SCF mesh, the two coarsest Wilson surfaces
give even parity. Refinement to 193 loops of 192 points recovers the
odd parity and a sampled electronic gap of 76.5~meV.}

\begin{table}[htbp]
\centering\small
\caption{\tdkprev{Changes in the flattened gap at $N=12$ and $\eta/\Delta=1$. Each row
varies one parameter. The cell height changes at fixed buckling.}}
\label{tab:si-stanene-separated}
\visualalt{Changing the basis shifts the gap most, followed by refining the
self-consistent mesh.}
{
\begin{tabular}{llr}
\toprule
Parameter & Change & $|\Delta\mu|$ (hartree) \\
\midrule
Basis at 400~Ry & DZVP to TZVP & $1.9\times10^{-3}$ \\
Cutoff, DZVP & 200 to 400~Ry & $4.4\times10^{-7}$ \\
SCF mesh, TZVP at 600~Ry & $8^2$ to $12^2$ & $7.3\times10^{-5}$ \\
Relative cutoff, TZVP at 600~Ry & 40 to 60~Ry & $1.2\times10^{-9}$ \\
Cell height, TZVP at 600~Ry & 20 to 25~\AA{} & $2.2\times10^{-8}$ \\
\bottomrule
\end{tabular}}
\end{table}

\section{Finite bismuth models and stability regions}

\subsection{\texorpdfstring{\tdkprev{Boundary states and the neutral gap}}{Boundary states and the neutral gap}}
\label{sec:si-bismuth-finite}
\noindent\tdkprev{We cut unrelaxed flakes from a Bi(111) bilayer with lattice constant
4.33~\AA{} and sublattice height difference 1.74~\AA{} following
\href{https://doi.org/10.1088/1367-2630/ac04c9}{Li et al.,
\emph{New J. Phys.} \textbf{23}, 063042 (2021)}. For the periodic layer,
PBE with UZH DZVP, GTH SOC and 400/40~Ry cutoffs gives a sampled indirect
gap of 0.403~eV. We use an $8\times8\times1$ SCF mesh, periodicity only
in the plane and a cell height of 20~\AA. The Wilson surface of the ten
occupied spinors gives index one on 97 loops of 96 points.}

\tdkprev{For the isolated flakes we retain the same electronic settings, use the
Martyna--Tuckerman Poisson solver and add 20~\AA{} to each Cartesian
extent. We include all scalar states in the SOC calculation. The
temperature $T$ sets the Fermi--Dirac smearing of the scalar SCF density.
We identify boundary atoms by fewer than three neighbors within 3.3~\AA.
For a complete frontier multiplet $\mathcal B$ the mean L\"owdin weight
on atom $A$ is}
\begin{equation}
 w_A(\mathcal B)=\frac{1}{|\mathcal B|}
 \sum_{n\in\mathcal B}\sum_{\sigma,\,\mu\in A}
 |(S^{1/2}C_\sigma)_{\mu n}|^2.
\end{equation}
\tdkprev{Here $C_\sigma$ is the spin-$\sigma$ block of the spinor frame. Averaging
over the pair removes the freedom to rotate degenerate states. The
populations still depend on the AO basis.}

\tdkprev{The $3\times3$ patch has two singly coordinated corner atoms. Removing
them without relaxing the other sites increases the neutral gap by a
factor of 28 at 300~K. The frontier states nevertheless retain most of
their weight on the boundary (Table~\ref{tab:bi-neutral}). With the same
corner removal on the $4\times4$ and $5\times5$ patches the gap decreases
again. The gap of the finite flake is therefore particularly sensitive
to the termination.}

\begin{table}[htbp]
\centering\small
\caption{\tdkprev{Neutral SOC gap and boundary weights of the highest occupied and lowest
empty Kramers pairs. The third column gives the fraction of atoms at
the boundary. All flakes use DZVP.}}
\label{tab:bi-neutral}
\visualalt{Removing two corner atoms widens the gap sharply. The frontier states
retain most of their weight on the boundary.}
{
\begin{tabular}{rrrrrr}
\toprule
Atoms & $T$ (K) & Boundary (\%) & Gap (meV) & Occupied (\%) & Empty (\%) \\
\midrule
18 & 300 & 56 & 7.7 & 72 & 80 \\
18 & 30 & 56 & 2.2 & 73 & 80 \\
16 & 300 & 63 & 219.6 & 83 & 80 \\
30 & 300 & 47 & 72.1 & 81 & 71 \\
48 & 300 & 38 & 37.9 & 65 & 64 \\
\bottomrule
\end{tabular}}
\end{table}

\subsection{\texorpdfstring{\tdkprev{Comparing physical subspaces}}{Comparing physical subspaces}}

\noindent\tdkprev{At the same 16 atomic positions, changing from DZVP to TZVP increases
the gap from 220 to 232~meV. To compare the states, we integrate the
rectangular overlap $S^{\rm DT}_{ab}=\langle\phi_a^{\rm D}|\phi_b^{\rm T}\rangle$
between the two Gaussian bases. Let $C_{\rm D}$ and $C_{\rm T}$ contain
the selected spinors normalized in their respective metrics. The
principal-angle cosines are the singular values of}
\begin{equation}
 M=C_{\rm D}^{\dagger}\operatorname{diag}(S^{\rm DT},S^{\rm DT})C_{\rm T}.
\end{equation}
\tdkprev{For the 80 occupied states the mean squared singular value is 99.69\%,
but the projector distance $\sqrt{1-\sigma_{\min}^2(M)}$ is 0.105.
The two bases agree on the central index at the neutral midpoint for
$\kappa=0.003$ hartree/bohr. Shifting the probe down by a quarter of
each gap changes the index only in TZVP. A large mean overlap can
therefore coexist with a change in a local index.}

\tdkprev{For the 48-atom flake we instead vary the smearing at fixed basis.
With $S_s=\operatorname{diag}(S,S)$ we reconstruct the spinor Hamiltonian
$H_T=S_s C_T\operatorname{diag}(\epsilon_T)C_T^\dagger S_s$ and align
each spectrum at its neutral midpoint $E_{0,T}$. The change in the
orthonormal representation is}
\begin{equation}
 D_{12}=S_s^{-1/2}\left[H_{T_2}-H_{T_1}
 -(E_{0,T_2}-E_{0,T_1})S_s\right]S_s^{-1/2}.
\end{equation}
\tdkprev{The shift multiplies $S_s$, not the AO identity. From 300 to 100~K,
$\|D_{12}\|=8.7\times10^{-4}$ hartree, larger than the smallest central
localizer gap. The stability of the index therefore requires a separate
evaluation at each temperature (Table~\ref{tab:bi48-temperature}).}

\begin{table}[htbp]
\centering\small
\caption{\tdkprev{Localizer gaps in millihartree at the centroid of the 48-atom flake.
The probe energy follows the neutral midpoint at each temperature.}}
\label{tab:bi48-temperature}
\visualalt{Cooling changes the gaps but leaves all three indices unchanged. Only the
largest scale gives index zero.}
{
\begin{tabular}{rrrr}
\toprule
$\kappa$ (hartree/bohr) & 300 K & 100 K & $\nu$ at both temperatures \\
\midrule
0.0003 & 0.200 & 0.172 & 1 \\
0.0015 & 3.204 & 3.185 & 1 \\
0.0030 & 3.584 & 3.589 & 0 \\
\bottomrule
\end{tabular}}
\end{table}

\subsection{\texorpdfstring{\tdkprev{Stability under simultaneous changes of energy, position and scale}}{Stability under simultaneous changes of energy, position and scale}}
\label{sec:si-bismuth-regions}
\noindent\tdkprev{In the orthonormal representation, the localizer for
$p=(E,\kappa,x,y)$ is
\begin{equation}
 L(p)=\begin{pmatrix}
 EI-H & \kappa Z(x,y)\\
 \kappa Z(x,y)^\dagger & H-EI
 \end{pmatrix},\qquad
 Z(x,y)=X-xI-i(Y-yI).
\end{equation}}
Consider a closed parameter box with center $p_c$, half-widths
$(r_E,r_\kappa,r_x,r_y)$ and positive scale upper bound
$\kappa_+$. Its off-diagonal perturbation is
$D=\delta\kappa Z(x_c,y_c)-\kappa(\delta x-i\delta y)I$.
The scalar diagonal and off-diagonal perturbations anticommute,
so squaring the Hermitian perturbation gives
\begin{equation}
 \|L(p)-L(p_c)\|
 =\sqrt{\delta E^2+\|D\|^2}
 \leq\sqrt{r_E^2+
 \left[r_\kappa R_c+\kappa_+\sqrt{r_x^2+r_y^2}\right]^2}
 \equiv b_c .
\end{equation}
\tdkprev{Here $R_c$ bounds $\|Z(x_c,y_c)\|$. For a reference point $(x_0,y_0)$
we can use $R_c=\|Z(x_0,y_0)\|+\sqrt{(x_c-x_0)^2+(y_c-y_0)^2}$.
The localizer gap then satisfies $\mu(p)\geq\mu(p_c)-b_c$. We subdivide
until the lower bound on every subregion exceeds $10^{-10}$ hartree.
A positive bound prevents a change of index throughout the connected
region. A Pfaffian evaluation at one point fixes its value.}

\tdkprev{For Table~\ref{tab:bi-regions} the energy varies by up to 2\% of the
neutral gap about its midpoint. Each coordinate varies by up to
0.05~\AA{} about the centroid. For $0.003\leq\kappa\leq0.0035$ hartree/bohr, the 16-atom flake has index one in both
bases, whereas the two larger flakes have index zero. For 48 atoms the
three regions retain their indices when evaluated separately at 100~K.}

\begin{table}[htbp]
\centering\small
\caption{\tdkprev{Regions of constant local index in Bi at 300~K. Each interval in
$\kappa$ applies throughout the stated energy and position ranges.
Only the listed intervals are covered.}}
\label{tab:bi-regions}
\visualalt{Over the highest scale interval common to all three flakes, only the
sixteen-atom flake retains index one.}
{
\begin{tabular}{lrr}
\toprule
Flake & $\nu=1$ & $\nu=0$ \\
& \multicolumn{2}{c}{$\kappa$ in $10^{-3}$ hartree/bohr} \\
\midrule
16 atoms, DZVP and TZVP & $[3,3.5]$ & -- \\
30 atoms, DZVP & $[0.25,0.40]$, $[1.5,2.5]$ & $[3,3.5]$ \\
48 atoms, DZVP & $[0.25,0.30]$, $[1.5,2.0]$ & $[3,3.5]$ \\
\bottomrule
\end{tabular}}
\end{table}

\tdkprev{Sampling only the corners and the center can miss a change of index.
For the 30-atom flake, widening the scale interval to $[0.0003,0.0025]$
hartree/bohr gives $\nu=1$ at all 16 corners and the center. Yet at
the centroid, neutral midpoint and $\kappa=0.0008$ hartree/bohr the
index is zero and the localizer is gapped. Thus the two nontrivial
intervals in the table cannot be joined.}

\section{Wilson and TRIM eigenframe reconstruction}
\label{sec:si-property-symmetry}
\noindent\tdkprev{Symmetry-related spinors can differ by a unitary rotation within the
occupied space. At each point $i$ we compare the directly diagonalized
and reconstructed frames through the sewing matrix}
\begin{equation}
 \tdkprev{G_i=(C_{{\rm occ},i}^{\rm full})^\dagger S_i C_{{\rm occ},i}^{\rm rec}.}
\end{equation}
\tdkprev{We compare $C_{{\rm occ},i}^{\rm rec}$ with $C_{{\rm occ},i}^{\rm full}G_i$
in the physical metric and every directed link $M_{ij}^{\rm rec}$ with
$G_i^\dagger M_{ij}^{\rm full}G_j$, including reciprocal boundary shifts.
We compare Wilson centers modulo one, allowing for permutations.}

\tdkprev{For stanene we use a $\Gamma$-centered $2\times2\times1$ SCF mesh,
400/100~Ry cutoffs and all 26 scalar orbitals. Two representatives
suffice for the four TRIM. On a coarse 144-point Wilson surface the
links agree to within $2.2\times10^{-13}$, although the Wilson sampling
has not converged. At 193 loops of 192 points each, both K290 and
spglib recover index one using 12,481 instead of 37,056 eigensystems
(Table~\ref{tab:stanene-reconstruction}). For this small basis the
extra transformations and operator checks outweigh the savings in
diagonalization. All directed links still enter the Wilson product.}

\begin{table}[htbp]
\centering\small
\caption{\tdkprev{Largest differences from full diagonalization on the refined stanene
surface. The centers and link singular values are dimensionless.}}
\label{tab:stanene-reconstruction}
\visualalt{Both symmetry implementations reproduce the Wilson centers and link
singular values to within one trillionth.}
{
\begin{tabular}{lrr}
\toprule
Quantity & K290 & spglib \\
\midrule
Occupied energy (eV) & $8.5\times10^{-13}$ & $2.1\times10^{-12}$ \\
Wilson center & $2.2\times10^{-13}$ & $2.1\times10^{-13}$ \\
Link singular value & $4.9\times10^{-13}$ & $4.3\times10^{-13}$ \\
\bottomrule
\end{tabular}}
\end{table}

\tdkprev{The frozen potential must respect the symmetry used for reconstruction.
A shifted $4\times4\times1$ SCF mesh with 200/40~Ry cutoffs splits
nominally equivalent M-point energies by about $10^{-3}$ hartree.
The reconstructed frame is still orthonormal to $10^{-13}$, yet fails
the projected Hamiltonian equation. This is why a metric check alone
cannot establish equivalence.}

\tdkprev{Distributing the representative frames and directed links over MPI
groups preserves their order, including for non-TRIM loops with unequal
orbit sizes. For the two-site Ne example the reconstructed frames also
give the same TQC signature and compatibility relations on all 82
segments. Here all 56 points are independent, so the comparison tests
symmetry assignments without reducing the number of eigensystems.}

\section{Antisymmetric Kubo charge response}
\label{sec:si-kubo-hall}
\noindent\tdkprev{The charge Hall response keeps the imaginary part of the current
products. To fix its sign relative to the Chern number we use the
half-filled two-band model}
\begin{equation}
 H(\bk)=\sin k_x\,\sigma_x+\sin k_y\,\sigma_y+
 (m+\cos k_x+\cos k_y)\sigma_z
 \label{eq:si-hall-model}
\end{equation}
\tdkprev{Here $m$ is the mass, $\sigma_j$ act on the two orbitals and the
hopping energy and lattice spacing are unity. For eigenvalues $\pm r$
the Berry curvature of the lower band is
$\Omega_-=(\cos k_x+\cos k_y+m\cos k_x\cos k_y)/(2r^3)$.
At chemical potential zero, temperature $T$ and dissipation energy
$\Gamma$, summing over an $N\times N$ mesh gives}
\begin{equation}
 \frac{\sigma^A_{xy}}{e^2/h}
 =-\frac{2\pi}{N^2}\sum_{\bk}
 \Omega_-(\bk)\,\frac{4r^2}{4r^2+\Gamma^2}
 \tanh\!\left(\frac{r}{2k_BT}\right).
\end{equation}
\tdkprev{The minus sign follows from the current and field order used in the
main text. The response on the two plateaus thus has the opposite sign
to $C_1$ (Table~\ref{tab:hall-phase}). Changing to a nonorthogonal,
$\bk$-dependent basis leaves it unchanged when the overlap and connection
terms are transformed with the Hamiltonian.}

\begin{table}[!htb]
\centering\small
\caption{\tdkprev{Hall response at $N=48$, $k_BT=0.01$ and $\Gamma=0.001$.
The last column measures the deviation from the insulating limit.}}
\label{tab:hall-phase}
\visualalt{The two nontrivial phases deviate equally from Hall quantization. The
trivial phase has an even smaller residual.}
{
\begin{tabular}{rrr}
\toprule
$m$ & $C_1$ & $|\sigma^A_{xy}/(e^2/h)+C_1|$ \\
\midrule
$-1$ & $+1$ & $2.3\times10^{-7}$ \\
$+1$ & $-1$ & $2.3\times10^{-7}$ \\
$+3$ & 0 & $9.7\times10^{-9}$ \\
\bottomrule
\end{tabular}}
\end{table}

\begin{figure}[!htb]
\centering
\includegraphics[width=\linewidth]{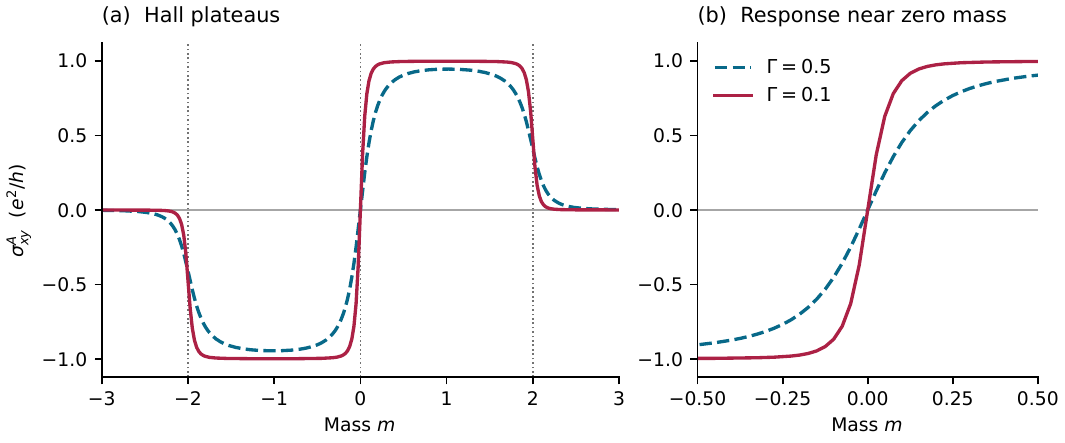}
\caption{Antisymmetric charge response of the half-filled lattice
model. (a) Dotted lines mark the gap closings at $m=-2,0,2$.
(b) The same response near $m=0$ at the two relaxation scales.
The curves show the $768\times768$ results.}
\label{fig:hall-mass}
\visualalt{As the mass increases the Hall response passes from zero through negative
and positive plateaus and back to zero. The enlarged view near zero mass
shows a gentler reversal for stronger dissipation.}
\end{figure}

\tdkprev{Increasing $\Gamma$ suppresses the response most strongly where the band
separation is small. This rounds the sign reversal at $m=0$ in
Fig.~\ref{fig:hall-mass}. We use $k_BT=0.05$ and shift both mesh
coordinates by half a step to avoid the band touchings. Doubling $N$
from 384 to 768 changes the response by less than $2\times10^{-10}e^2/h$.}

\section{Finite-window real-space Chern comparison}
\label{sec:si-real-space-chern}
\noindent\tdkprev{The same lattice Hamiltonian distinguishes a local bulk marker from
the trace over a finite sample. For an open $9\times9$ square we sum
both orbital contributions at each site and average over the central
$3\times3$ sites. The area is nine squared lattice spacings, independent
of the number of orbitals. We compare this marker with the Wilson
winding on a $32\times32$ mesh, taking loops along increasing $k_x$
and advancing in $k_y$.}

\tdkprev{For the commuting lattice coordinates the site marker is $4\pi$ times
the imaginary part of the site trace of $PXPYP$, with $P$ the occupied
projector. The boundary cancels the interior in the total trace
(Table~\ref{tab:chern-window} and Fig.~3 of the main text). This
cancellation need not hold for projected continuum positions.}

\begin{table}[htbp]
\centering\small
\caption{\tdkprev{Open lattice. The central marker approaches the Wilson winding in sign
and magnitude, while the whole-sample sum vanishes to numerical precision.}}
\label{tab:chern-window}
\visualalt{The central markers follow the positive, negative and zero Wilson
windings. The sum over the entire sample vanishes in all three cases.}
{
\begin{tabular}{rrrr}
\toprule
$m$ & Wilson $C_1$ & Central $C_w$ & Whole-sample sum \\
\midrule
$-1$ & $+1$ & $+0.9985$ & 0 \\
$+1$ & $-1$ & $-0.9985$ & 0 \\
$+3$ & 0 & $-0.00035$ & 0 \\
\bottomrule
\end{tabular}}
\end{table}

\tdkprev{For a finite Gaussian basis we integrate the physical window directly
rather than assigning orbitals to a region. In the ordered plane
$(r_1,r_2)$, with center $c_a$ and widths $\sigma_a>0$, we use}
\begin{equation}
 w(\mathbf r)=\exp\!\left[-\sum_{a=1}^2
       \frac{(r_a-c_a)^2}{2\sigma_a^2}\right],\qquad
 A_w=2\pi\sigma_1\sigma_2.
\end{equation}
\tdkprev{The window is constant along the normal. Interchanging the two axes
and their widths preserves the window and reverses the marker.
A common rescaling of the lengths and the corresponding area leaves
it unchanged.}

\subsection{Periodic dual-state marker}

\noindent\tdkprev{On a torus we integrate both signs of
$\exp(\mathrm{i}\mathbf b_j\cdot\mathbf r)$ for the two reciprocal
vectors and form the symmetric derivative with the metric-dual occupied
states. The AO window is the periodized Gaussian. Even for a reduced
SCF mesh, the marker uses the complete torus at the frozen potential.}

\tdkprev{For the periodic $9\times9$ lattice we take $w_{xy}=\exp[-(d_x^2+d_y^2)/8]$
with minimum-image offsets $d_x,d_y$ and area $\sum_{xy}w_{xy}$ in
lattice units. Translational invariance makes a uniform window equivalent.
The dual overlaps are well conditioned, so the deviations from integer
values in Table~\ref{tab:periodic-marker} resolve the finite-torus error.
For the periodic localizer we place the probe at the origin and use
$E=0$ and $\eta=1$ in model energy units. For all three masses the
Wilson winding equals the periodic localizer half-signature, $C_1=\nu_A=\tfrac12\operatorname{Sig}(L_{\rm per})$.
A pair of time-reversed copies has zero charge marker even when spin
mixing is present.}

\begin{table}[htbp]
\centering\small
\caption{\tdkprev{Periodic lattice. The smallest overlap singular value measures how
well the dual states are determined.}}
\label{tab:periodic-marker}
\visualalt{The periodic markers are close to plus one, minus one and zero. The
smallest overlap singular value stays above 0.93 in all three phases.}
{
\begin{tabular}{rrrr}
\toprule
$m$ & $C_1$ & Periodic marker & Smallest singular value \\
\midrule
$-1$ & $+1$ & $+0.9965$ & 0.940 \\
$+1$ & $-1$ & $-0.9949$ & 0.940 \\
$+3$ & 0 & $-0.000013$ & 0.960 \\
\bottomrule
\end{tabular}}
\end{table}

\section{\texorpdfstring{\tdkprev{Degenerate multiplets in the scalar reference}}{Degenerate multiplets in the scalar reference}}
\label{sec:si-frozen-reproduction}
\noindent\tdkprev{The Ne example in Fig.~2 of the main text illustrates why the parity
alone cannot establish convergence of a Wilson spectrum. At $\Gamma$,
scalar states five through seven form a degenerate virtual triplet.
Keeping only five scalar states selects an arbitrary direction within
this triplet for the subsequent SOC calculation. A change in the
numerical basis of the triplet then changes the Wilson eigenvalues,
even though the index remains zero.}

\tdkprev{Retaining seven states includes the complete triplet. Repeating the
calculation with a different thread count then changes the Wilson
eigenvalues by less than $6\times10^{-15}$ in chord distance on the unit
circle. The same stability holds with all 13 scalar states. Both choices
retain eight occupied spinors. Completing the multiplet removes the
arbitrary choice of direction, whereas enlarging the scalar space can
still change the SOC approximation.}

\section{Three-dimensional class AII localizers}
\label{sec:si-finite-three-dimensional}
An open $3\times3\times3$ Wilson--Dirac cube has two orbital
and two physical-spin components per site. Its periodic parent is
\begin{equation}
 H_D(\bm k)=I_s\otimes\tau_z
       \left(m+\sum_{j=1}^3\cos k_j\right)
       +\sum_{j=1}^3 s_j\otimes\tau_x\sin k_j ,
\end{equation}
where $s_j$ and $\tau_j$ are the physical-spin and orbital
Pauli matrices, respectively, and $I_s$ is the spin identity.

\tdkprev{In units of the hopping and lattice spacing we probe the center at
$E=0$ and $\kappa=0.5$. The masses $m=0,2,4$ give strong local indices
$0,1,0$, respectively. These agree with the strong parity obtained
from the signs of $m+\sum_j\cos k_j$ at the eight TRIM. The weak phase
at $m=0$ has zero strong index. At $m=2$, reducing $\kappa$ to 0.3
also gives zero. The finite localizer closes its gap near
$\kappa=0.414$ while the electronic Hamiltonian remains fixed.}

\subsection{Periodic three-dimensional extension}

\noindent\tdkprev{With $\mathsf C_j$ and $\mathsf T_j$ denoting the AO cosine and sine
integrals relative to the probe position, the periodic chiral block in
auxiliary-index-first order reads
\begin{equation}
 A_{3,\mathrm{per}}=I_2\otimes
 \left[H-ES-\eta\left(3S-\sum_{j=1}^3\mathsf C_j\right)\right]
 -\mathrm{i}\eta\sum_{j=1}^3\sigma_j\otimes \mathsf T_j .
 \label{eq:si-periodic-chiral}
\end{equation}}
Here $\sigma_j$ are auxiliary Pauli matrices and $\eta$ is an
energy scale. The Hermitian doubling has metric
$\operatorname{diag}(I_2\otimes S,I_2\otimes S)$.

\tdkprev{With the Wilson--Dirac spectrum flattened to unit magnitude,
$E=0$ and $\eta=1$, the strong phase at $m=-2$ gives local index zero
for periodic cubes of sides 3, 4 and 6. Only the largest cube studied,
of side 8, recovers index one with a localizer gap of 0.148. The choice
of volume matters even for a spectrally flat Hamiltonian.}

\tdkprev{For Ne with UZH DZVP and GTH SOC we compare the generalized gap with
the smallest singular value of the orthonormalized chiral block. We
obtain its determinant phase independently of the real factorization.
The periodic cell has vectors $(6,0,0)$, $(1.2,6,0)$ and $(0.8,0.4,6)$~\AA.
We use a $\Gamma$-centered $2\times2\times2$ mesh, 200/40~Ry cutoffs,
$E=-0.1$ hartree, $\eta=0.5$ hartree and origin $(1.2,2.3,3.1)$~\AA.
The independent reconstruction reproduces the gaps in
Table~\ref{tab:3d-neon} to within $4\times10^{-15}$ hartree.}

\begin{table}[htbp]
\centering\small
\caption{\tdkprev{Three-dimensional periodic Ne. Flattening changes the gap without
changing the zero strong index.}}
\label{tab:3d-neon}
\visualalt{The two unflattened Hamiltonians give similar gaps. Flattening reduces
the gap without changing the index.}
{
\begin{tabular}{lr}
\toprule
Hamiltonian & Localizer gap (hartree) \\
\midrule
GPW & 0.37706 \\
GAPW & 0.37722 \\
GPW, flattened to $\pm1$ hartree & 0.31322 \\
\bottomrule
\end{tabular}}
\end{table}

\clearpage
\section{\texorpdfstring{\tdkprev{Spatial resolution and basis dependence in a 96-atom Bi flake}}{Spatial resolution and basis dependence in a 96-atom Bi flake}}
\label{sec:si-bismuth96}
\noindent\tdkprev{The $7\times7$ patch with its two singly coordinated corners removed
contains the 48-atom flake of Section~S10 as a concentric subset. We
keep the geometry of the common sites and the 300~K electronic settings
fixed. In DZVP the neutral SOC gap decreases from 37.9 to 17.9~meV.
The boundary accounts for only 27\% of the 96 atoms but carries about
60\% of the weight of each frontier pair.}

\tdkprev{At fixed size, changing to TZVP increases the neutral gap to 21.9~meV.
The two bases agree on the local index at eight of nine sampled scales.
The exception occurs at the smallest sampled TZVP localizer gap
(Table~\ref{tab:bi96-bases}). We use the midpoint of each electronic
gap, so that the comparison follows the same filling.}

\begin{table}[htbp]
\centering\small
\caption{\tdkprev{Centroid of the 96-atom flake. Selected scales bracket the change of
index in each basis. Localizer gaps are in millihartree.}}
\label{tab:bi96-bases}
\visualalt{As the scale increases the index drops to zero earlier for DZVP than for
TZVP. In each basis the smallest sampled gap precedes the change of
index.}
{
\begin{tabular}{rrrrr}
\toprule
& \multicolumn{2}{c}{DZVP} & \multicolumn{2}{c}{TZVP} \\
\cmidrule(lr){2-3}\cmidrule(l){4-5}
$\kappa$ (hartree/bohr) & Gap & $\nu$ & Gap & $\nu$ \\
\midrule
0.0003 & 1.041 & 1 & 1.563 & 1 \\
0.0010 & 2.882 & 1 & 4.469 & 1 \\
0.0015 & 0.137 & 1 & 2.128 & 1 \\
0.0020 & 2.150 & 0 & 0.011 & 1 \\
0.0025 & 3.975 & 0 & 1.742 & 0 \\
0.0030 & 5.461 & 0 & 3.196 & 0 \\
\bottomrule
\end{tabular}}
\end{table}

\tdkprev{For DZVP the bound in Section~\ref{sec:si-bismuth-regions} extends two
of the 48-atom results to the larger flake. The index remains one for
$0.00025\leq\kappa\leq0.00030$ and zero for $0.003\leq\kappa\leq0.0035$
hartree/bohr over the same relative energy and position ranges. The
intermediate interval does not transfer. Its two endpoints have
opposite indices.}

\subsection{Spatial dependence of the localizer gap}

\noindent\tdkprev{For Fig.~1(a) of the main text we keep all 2496 DZVP spinors, set $E$
halfway between levels 480 and 481 and use $\kappa=0.001$ hartree/bohr.
The $31\times21$ grid spans $[-22.5,22.5]\times[-15,15]$~\AA{} relative
to the centroid, with no imposed spatial symmetry. We first express the localizer in the
orthonormalized AO basis, $\widetilde L=B^{-1/2}LB^{-1/2}$, where $B$
is the localizer metric. With the unitary $Q$ of the main text, the
matrix $\widetilde A=\mathrm i Q^\dagger\widetilde L Q$ is real and
skew-symmetric. We factor it once at each position. A Krylov iteration
using these factors gives $\mu^{-2}$ as the largest eigenvalue of
$\widetilde A^{-\mathsf T}\widetilde A^{-1}$. Direct diagonalization at the centroid, the
sampled minimum and two other positions agrees to machine precision.}

\tdkprev{The gap map alone does not determine the index. Along the central line
we also evaluate calibrated Pfaffian signs, refining the spacing to
0.2~\AA{} for $9\leq|x|\leq12$~\AA. Opposite signs at two gapped points
imply at least one localizer gap closing between them.}

\subsection{\texorpdfstring{\tdkprev{Comparing the same orbitals in two flakes}}{Comparing the same orbitals in two flakes}}

\noindent\tdkprev{Let $\mathcal I$ select the same Gaussian spinor functions in the 48-
and 96-atom flakes. For the full spinor metric $S$, the complete frame
$C$ and the SOC energies $\epsilon$, define}
\begin{align}
 U_{\mathcal I}&=S_{\mathcal I\mathcal I}^{-1/2}
                    S_{\mathcal I,:}C,\\
 H_{\mathcal I}&=U_{\mathcal I}\operatorname{diag}(\epsilon)
                    U_{\mathcal I}^{\dagger},\\
 P_{\mathcal I}&=U_{\mathcal I,\mathrm{occ}}
                    U_{\mathcal I,\mathrm{occ}}^{\dagger}.
\end{align}
\tdkprev{We retain the lowest $5N$ spinors of a neutral $N$-atom flake in the
occupied block. The compression $P_{\mathcal I}$ of the spectral
projector is a positive contraction, not generally a projector. We
compare the larger flake with the smaller one by taking differences
$\Delta H$ and $\Delta P$ in this common basis. For dimension $d$,
subtracting $\delta I$ with $\delta=\operatorname{tr}(\Delta H)/d$
removes a uniform energy shift. Both differences are substantially
smaller on the central atoms but remain finite
(Table~\ref{tab:shared-bi}).}

\begin{table}[htbp]
\centering\small
\caption{\tdkprev{Spectral norms of the differences between the two flakes in shared
DZVP spaces. Hamiltonian differences are in hartree.}}
\label{tab:shared-bi}
\visualalt{Restricting the comparison to the central atoms reduces both the
Hamiltonian and projector differences. A uniform energy shift does not
remove the remaining discrepancy.}
{
\begin{tabular}{lrr}
\toprule
Quantity & Shared 48 atoms & Central 16 atoms \\
\midrule
$\|\Delta H\|$ & 0.258 & 0.00389 \\
$\|\Delta H-\delta I\|$ & 0.243 & 0.00432 \\
$\|\Delta P\|$ & 0.802 & 0.196 \\
\bottomrule
\end{tabular}}
\end{table}

\subsection{\texorpdfstring{\tdkprev{Basis effects at the change of index}}{Basis effects at the change of index}}
\label{sec:si-bismuth96-basis}
\noindent\tdkprev{Using the rectangular overlap of Section~S10, the mean retained weight
of the 480 occupied spinors is 99.70\%, yet the projector distance is
0.151. Even after aligning the energy zeros, the projected Hamiltonians
differ by 0.0020 hartree in spectral norm. This is much larger than the
TZVP localizer gap at $\kappa=0.002$ hartree/bohr.}

\tdkprev{To assess the numerical uncertainty at this scale, we compare the
AO calculation with independent reconstruction from the complete SOC
spectrum. Before the Pfaffian factorization we bound the perturbation
from replacing $A$ by $(A-A^{\mathsf T})/2$ in the overlap metric.
The index is accepted only if the gap exceeds this bound. Both methods
recover the same index within each basis, including at the scale where
the two bases disagree (Table~\ref{tab:native96}).}

\begin{table}[htbp]
\centering\small
\caption{\tdkprev{Independent reconstruction at $\kappa=0.002$ hartree/bohr. The last
column compares the two methods at fixed basis.}}
\label{tab:native96}
\visualalt{Both representations give index zero for DZVP and one for TZVP. The
difference follows the basis choice.}
{
\begin{tabular}{lrrr}
\toprule
Basis & AO index & Reconstructed index & Gap difference (hartree) \\
\midrule
DZVP & 0 & 0 & $2.2\times10^{-11}$ \\
TZVP & 1 & 1 & $1.3\times10^{-11}$ \\
\bottomrule
\end{tabular}}
\end{table}